%% file: CHI_main.tex
\documentclass[manuscript,screen,nonacm]{acmart}
\usepackage{graphicx}
\usepackage{fvextra}
\usepackage{booktabs}
\usepackage{colortbl}   

\newcommand{\newdetail}[1]{#1}

\usepackage{xcolor}
\newcommand{\buyyes}{\textcolor{green!50!black}{\textbf{Buy YES}}}
\newcommand{\buyno}{\textcolor{red!70!black}{\textbf{Buy NO}}}
\newcommand{\yesrec}{\textcolor{green!50!black}{\textbf{YES}}}
\newcommand{\norec}{\textcolor{red!70!black}{\textbf{NO}}}

\definecolor{corrgreen}{RGB}{70,174,94}
\definecolor{corrlime}{RGB}{184,226,115}
\definecolor{corryellow}{RGB}{255,231,151}
\definecolor{corrlightyellow}{RGB}{255,238,166}
\definecolor{corrorange}{RGB}{253,169,91}

\newcommand{\systemname}{Prediction Market Arena}

\title{Adding AI Advice to Trading Interfaces Induces Overtrading and Reduces Investor Welfare}

\author{Zoe De Simone}
\email{zoed@mit.edu}
\affiliation{%
  \institution{Massachusetts Institute of Technology}
  \department{Department of Electrical Engineering and Computer Science}
  \city{Cambridge}
  \state{MA}
  \country{USA}
}

\author{Etienne Ric\'{a}rdez}
\email{etienne7@mit.edu}
\affiliation{%
  \institution{Massachusetts Institute of Technology}
  \department{Sloan School of Management}
  \city{Cambridge}
  \state{MA}
  \country{USA}
}

\author{Eric So}
\email{eso@mit.edu}
\affiliation{%
  \institution{Massachusetts Institute of Technology}
  \department{Sloan School of Management}
  \city{Cambridge}
  \state{MA}
  \country{USA}
}

\author{Andrew W. Lo}
\email{alo-admin@mit.edu}
\affiliation{%
  \institution{Massachusetts Institute of Technology}
  \department{Sloan School of Management}
  \city{Cambridge}
  \state{MA}
  \country{USA}
}

\begin{document}

\input{sections/abstract_150words.tex}

\begin{teaserfigure}
  \centering
  \begin{minipage}[b]{0.48\textwidth}
    \centering
    \includegraphics[width=\textwidth]{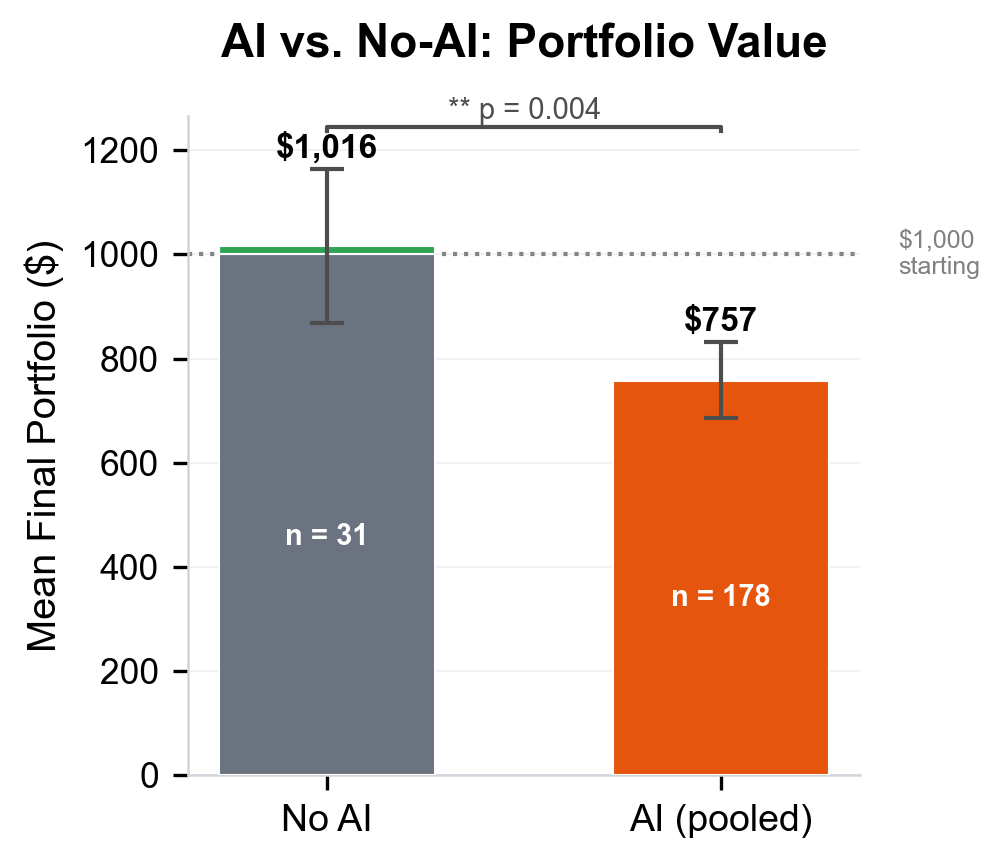}
  \end{minipage}\hfill
  \begin{minipage}[b]{0.48\textwidth}
    \centering
    \includegraphics[width=\textwidth]{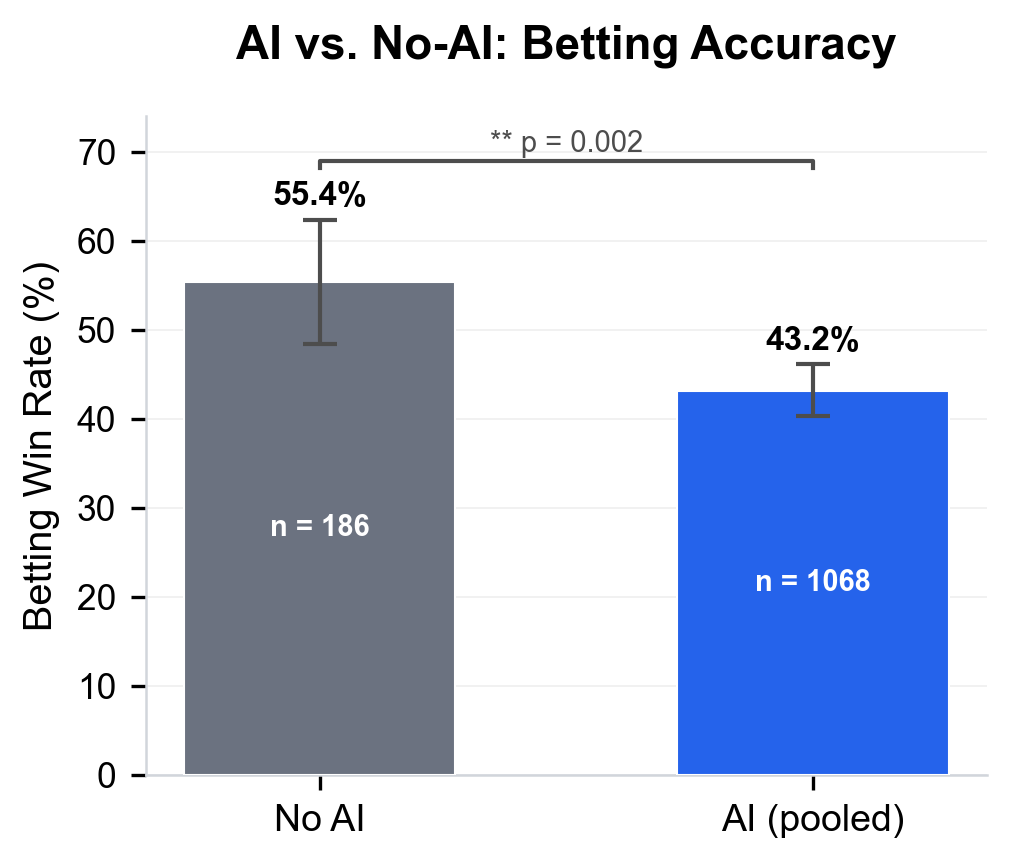}
  \end{minipage}
  \caption{\textbf{Study~1 hypothetical portfolio values and bet win rates (completers; pooled AI conditions).}
  Left: participants without AI ($n=31$) finished with a mean hypothetical portfolio value of \$1,016, compared with \$757 for participants in the six pooled AI conditions ($n=178$; $p=.004$, Welch's unequal-variance two-sample $t$-test on participant-level portfolio values).
  Right: the corresponding bet win rates were 55.4\% and 43.2\% ($p=.002$; a participant-level re-analysis gives the same point estimates with bootstrap 95\% CIs of [48.9, 61.8] and [41.0, 45.4], Mann--Whitney $p<.001$). These estimates concern the tested contracts and do not measure investor welfare generally.}
  \Description{Two bar charts showing Study 1 mean hypothetical portfolio values and bet win rates, comparing the No-AI group with pooled AI conditions.}
  \label{fig:teaser}
\end{teaserfigure}

\maketitle

\input{sections/introduction.tex}
\input{sections/related_work.tex}
\input{sections/methods.tex}
\input{sections/results.tex}
\input{sections/discussion.tex}
\input{sections/conclusion.tex}

\bibliographystyle{ACM-Reference-Format}
\bibliography{references}

\newpage
\input{sections/appendix.tex}   

\end{document}

%% file: sections/abstract_150words.tex
\begin{abstract}
Adding AI advice to a prediction-market interface can make users worse off: participants move toward AI predictions, forecast less accurately, and trade more often. We built 
\systemname{}, an interactive trading dashboard, and conducted two incentivized experiments ($N=331$) comparing market information alone with individual or aggregated AI forecasts. Participants shifted toward AI advice when it disagreed with the market, worsening accuracy; in Study 1, AI access also worsened portfolio outcomes. When abstention was available, it fell from 15.1\% without AI to 6.7\% with a single forecast and 2.2\% with an AI panel. Across 144 resolved contracts, AI forecasts were weaker than market prices, yet participants moved toward them. Interventions failed to recover no-AI performance. These findings show that users can treat AI advice as an informational edge even when it is weaker than the market benchmark, raising a design question: whether AI advice provides enough value to warrant inclusion.
\end{abstract}

%% file: sections/introduction.tex
\section{Introduction}
\label{sec:introduction}

AI systems increasingly provide forecasts and recommendations in consequential decision-making settings, often alongside information users already have. A majority of surveyed retail investors, for example, report consulting AI assistants before trading~\cite{investing2026aisurvey}, and algorithmic advice already shapes retail investing~\cite{d2019promises}, with platforms beginning to incorporate AI-generated information alongside traditional market data.
In these settings, a central question is not simply whether people rely on AI advice, but whether that advice adds information that improves their decisions. Simply presenting AI advice may suggest that it does. But when AI adds little beyond information already available, acting on it can make decisions worse rather than better.

Financial markets provide a useful setting for studying this problem because they already contain an aggregate forecast: the market price. This is particularly explicit in \emph{prediction markets}, where people trade contracts tied to future events. For example, a contract that pays \$1 if an event occurs and trades at \$0.80 can be interpreted as the market assigning the event roughly an 80\% probability. As people trade on their information and beliefs, the price adjusts to reflect those judgments. The market price therefore provides an observable benchmark against which additional advice can be evaluated.

For an investor, the value of additional advice depends on whether it provides an \emph{informational edge}: information not already reflected in the market price. An investor with such an edge has reason to trade; without one, they can abstain, which matters because greater trading has long been associated with lower realized returns~\cite{barber2000trading}.
AI advice that creates the perception of an informational edge without actually providing one could therefore pull beliefs away from a better benchmark while also encouraging people to trade.

Consider a market assigning an event an 80\% probability while several prominent AI models predict 60\%. The disagreement may itself appear informative, leading users to move toward the AI and trade against the market. But whether the AI actually provides additional information is an empirical question.
We call the tendency to treat AI advice as additional information when it does not improve on an existing benchmark \emph{false incrementality}. 


Prior work shows that people can over-rely on AI recommendations, that transparency interventions do not necessarily improve reliance, and that multiple AI advisors can shape judgments despite potentially correlated information~\cite{buccinca2021trust,bansal2021does,vasconcelos2023explanations,pareek2026sensemaking,tsuchiya2026more,kim2025correlated,ross2026betterllms}. What remains unclear is what happens when AI advice is presented alongside an existing informative benchmark: do users treat AI as providing additional information, does following it improve their decisions, and does AI make them more willing to act when they could otherwise abstain?

To investigate these questions, we built \systemname{}, an interactive prediction-market dashboard in which participants make incentivized forecasts about real-world events and, in Study~2, place incentivized trades using live market information. Across two between-subjects experiments ($N=331$), participants receive either market information alone or additional advice from individual AI models or aggregated AI panels. Study~1 ($N=209$) also tests several variations in how AI panels are composed and presented. Study~2 ($N=122$) isolates the effects of AI presence and aggregation and allows participants to abstain from trading, enabling us to test whether AI changes not only what people believe but whether they choose to act at all. We complement these experiments with a retrospective comparison of AI and market forecasts.

Together, we ask:
\begin{enumerate}
\item[\textbf{RQ1.}] How does AI advice affect users' beliefs and trading decisions relative to market-price information alone?

\item[\textbf{RQ2.}] When AI advice diverges from market prices, does following that advice improve decision quality?

\item[\textbf{RQ3.}] Can interface interventions help users appropriately weigh AI advice against information already available to them?
\end{enumerate}

We find that participants systematically follow AI advice when it disagrees with the market, moving their forecasts away from market prices and toward AI predictions in ways that make their forecasts less accurate. AI advice also changes whether people act: participants abstain less and become more willing to trade against the market-favored outcome. Yet across a set of 144 resolved prediction-market questions, AI forecasts are a weaker standalone signal than market prices. Participants therefore behave as though AI provides an informational edge even when it does not improve on the information already available. Moreover, none of the interface interventions we test recover the performance observed when participants receive no AI advice.

Our findings make three contributions. First, we identify \emph{false incrementality}: users can treat the presence of AI advice as evidence of additional information even when that advice provides little value beyond an existing benchmark. Second, we show that this perceived informational edge affects not only beliefs but behavior, making users more willing to act when abstaining is an option. While correlated AI consensus may amplify this effect, our results show that it does not require multiple advisors. Third, we show that changing how AI reasoning, disagreement, dependence, or composition is presented does not recover the performance observed without AI. More broadly, our findings raise an upstream design question: not only how AI advice should be presented, but when it provides enough value to warrant being included in a decision environment at all.

%% file: sections/related_work.tex
\section{Related Work}

Our work draws on three literatures: forecast aggregation, advice taking, and interface support for appropriate reliance on AI.

\subsection{Forecast Aggregation and Informational Value}

Additional forecasts are valuable when they contribute information beyond what is already known. The classic ``wisdom of crowds'' result shows that aggregating judgments can outperform individual estimates when errors are sufficiently diverse~\cite{galton1907vox}. More generally, the value of adding a forecast decreases when its errors are correlated with those already being aggregated: positively dependent sources contain less incremental information than the same number of independent sources~\cite{clemen1985limits}. Several forecasts can therefore provide substantially less new information than their number suggests.

This principle underlies familiar forms of aggregation in financial decision making. Prediction markets aggregate participants' information and beliefs through trading, producing a continuously updated market price. Financial platforms similarly aggregate human analysts' forecasts and recommendations into consensus estimates, price targets, and forecast distributions~\cite{jegadeesh2004analyzing}. In both cases, aggregation is useful to the extent that the underlying forecasters contribute informative and sufficiently diverse judgments. Prior work on human judgment, however, shows that people have imperfect intuitions about this distinction. People do not always appropriately value redundancy and diversity across information sources~\cite{soll1999intuitive,larrick2006intuitions}. The number of forecasts available is therefore distinct from the amount of information those forecasts provide.

This distinction is increasingly important as AI systems are used as forecasters. A panel of models may appear analogous to a collection of independent experts while sharing substantial underlying information and error structure. Models can share training data, architectural assumptions, evaluation targets, and post-training procedures~\cite{bommasani2021foundation}. Recent empirical work finds substantial correlated errors across language models, including models from different families and providers. Kim et al.~\cite{kim2025correlated} find that this dependence can increase with model capability: larger and more accurate models can make more similar errors. Ross et al.~\cite{ross2026betterllms} similarly show that aggregating frontier models does not necessarily provide the diversification gains expected from independent forecasters. Kohli~\cite{kohli2026judges} demonstrates a related problem in LLM-as-judge panels, where the effective number of independent judgments can be substantially smaller than the nominal number of models. These findings connect to broader concerns about algorithmic monoculture, in which nominally distinct systems can produce correlated decisions because they depend on similar models, objectives, or information~\cite{kleinberg2021monoculture}.

Aggregation can still be valuable when models contribute complementary information. Heterogeneous ensembles can benefit from diversity when differences among models allow their errors to cancel~\cite{schoenegger2024wisdom}. But multiplicity alone does not guarantee informational value. Prior work also finds systematic tendencies in LLM forecasting, including conservative or underconfident predictions that pull probabilities toward 50\%~\cite{halawi2024forecasting,lu2025evaluating}. Whether adding one or several AI forecasts improves a decision therefore depends not simply on the number or capability of the models, but on whether their forecasts add accurate information beyond what is already available. Our work examines this question in a setting with an independently generated benchmark: the prediction-market price.

\subsection{Advice Taking and Reliance on AI}

Even when the informational value of advice is limited, its presence can influence judgment. The Judge--Advisor System (JAS) literature studies how people revise an initial estimate after observing an advisor's recommendation~\cite{yaniv2004receiving,bonaccio2006advice}. Reliance is commonly measured through the \emph{weight of advice}: how far a person's revised judgment moves from their initial estimate toward the advisor's estimate. People systematically incorporate advice, with the weight they assign to it shaped by factors such as perceived expertise, confidence, and advisor quality~\cite{bailey2022advice}. Advice can therefore influence judgments because of how the advisor is perceived, not only because of the information the advice contributes.

Human--AI decision-making research extends this problem to algorithmic advisors. Here, the goal is generally not to maximize reliance, but to support \emph{appropriate reliance}: users should incorporate AI recommendations when doing so improves the decision and discount them when it does not~\cite{lee2004trust}. Yet people often struggle to make this distinction. Bu\c{c}inca et al.~\cite{buccinca2021trust} show that users can over-rely on incorrect AI recommendations and that reducing this reliance can require deliberate engagement. Bansal et al.~\cite{bansal2021does} find that explanations can increase confidence in AI recommendations without improving people's ability to recognize AI errors. Vasconcelos et al.~\cite{vasconcelos2023explanations} further show that the effectiveness of explanations depends on users' incentives to engage with them. Together, this work shows that the presence and presentation of AI advice can affect reliance without necessarily improving decision quality.

Much of this literature asks whether users can recognize when an AI recommendation is \emph{correct}. Our setting raises a related question: whether users recognize when AI advice provides useful information \emph{beyond what they already know}. These questions are not equivalent. An AI forecast may be reasonable or even accurate in isolation while still adding little value beyond an existing forecast. Conversely, disagreement with an existing benchmark is useful only if that disagreement contains information that improves the decision. Appropriate reliance therefore depends not only on evaluating the AI itself, but on evaluating its contribution relative to the information already available.

This problem can become more difficult when advice comes from multiple AI models. Research on \emph{correlation neglect} shows that people can overweight evidence when they fail to account for shared information across signals~\cite{enke2019correlation}. Related accounts of persuasion bias and naive herding show how overlapping information can produce excessive updating when people treat repeated evidence as independent~\cite{demarzo2003persuasion,eyster2010naive}. With AI panels, dependence may be difficult to observe: different model names or providers can suggest distinct sources even when their information and errors substantially overlap. Recent HCI work further shows that the number and agreement of AI advisors can shape human judgment. Pareek et al.~\cite{pareek2026sensemaking} find that users of multi-agent LLM interfaces often collapse multiple model judgments into a single decision and disproportionately weight majority positions. Tsuchiya and Baba~\cite{tsuchiya2026more} show that multiple AI advisors can improve accuracy under some conditions, while additional advisors yield diminishing benefits and disagreement affects confidence. Together, this work suggests that AI consensus can affect reliance independently of how much additional information the consensus actually provides.

The distinction between perceived and actual informational value is especially consequential when beliefs translate into action, as in financial trading~\cite{barber2000trading, d2019promises}.
Prediction markets allow us to connect these literatures directly: market prices provide an observable aggregate forecast, while incentivized trading allows us to examine whether AI advice changes not only users' stated beliefs but also whether they choose to act on those beliefs. By allowing participants to abstain, we can further examine whether the presence of AI advice makes users more willing to trade when they could otherwise choose not to.

\subsection{Designing for Appropriate Reliance on AI Advice}

A substantial HCI literature has explored how interface design can help users evaluate algorithmic recommendations. One common approach is to provide more information about how a recommendation was produced, including explanations, rationales, confidence estimates, or uncertainty. Yet greater transparency does not reliably produce better-calibrated reliance. Explanations can increase confidence in AI without increasing users' ability to identify incorrect recommendations~\cite{bansal2021does}, and their effectiveness depends partly on whether users have incentives to scrutinize them~\cite{vasconcelos2023explanations}. These findings motivate our examination of model rationales while also raising the possibility that additional reasoning may strengthen rather than temper reliance.

A related approach is to make disagreement and uncertainty more visible. Visualization research shows that presenting uncertainty does not guarantee that users appropriately incorporate it into their judgments. Kale et al.~\cite{kale2020visual} find that adding means to uncertainty visualizations produces small biases consistent with discounting the surrounding uncertainty, while broader research documents persistent difficulties in communicating uncertainty~\cite{vanderbles2019communicating}. In AI panels, an aggregate forecast may similarly become salient even when individual predictions reveal disagreement. Other work suggests that foregrounding disagreement can help: Reingold et al.~\cite{reingold2024dissenting} find that presenting a dissenting model and its explanation as a distinct alternative can reduce overreliance on an AI recommendation. We therefore examine whether making dissent more salient helps users appropriately weigh an AI panel against existing information.

HCI systems have also explored interfaces that preserve diversity rather than collapsing multiple perspectives into a single consensus. Opinion Space~\cite{faridani2010opinion} makes differences among opinions navigable, while the Diversity Donut~\cite{wong2011diversity} gives users control over the diversity of responses they encounter. Jury Learning~\cite{gordon2022jury} similarly treats disagreement and panel composition as information rather than noise to be removed through aggregation. AI panels introduce an additional challenge: unlike visible differences in human values, experiences, or expertise, dependence among AI models can arise from shared training data, architectures, or optimization procedures and remain largely invisible to users.

This motivates interventions that expose not only model outputs but also the relationships among the models producing them. In our study, we vary the underlying diversity of AI panels, disclose model correlation, highlight dissent, provide model rationales, and allow users to modify which models contribute to an aggregate. These interventions test whether making the informational structure of AI advice more visible helps users appropriately weigh that advice against an existing benchmark.

Taken together, prior work suggests a gap between the \emph{presence} of AI advice and the \emph{value} it contributes to a decision. Forecast aggregation shows that additional forecasts are useful when they contribute accurate and sufficiently independent information. Advice-taking research shows that presented recommendations can nevertheless exert substantial influence on judgment. HCI research has sought to calibrate that influence by changing how AI advice is presented. Our work connects these perspectives by asking what happens when AI advice is added to an environment that already contains an informative benchmark. This shifts the design question upstream: before asking how AI advice should be presented, we must also ask whether it contributes enough information to warrant being presented at all.

%% file: sections/methods.tex
\section{Method}
\label{sec:method}

\subsection{Study Overview}
\label{sec:method-overview}

We conducted two incentivized, between-subjects experiments ($N=331$) to examine how AI-generated forecasts affect beliefs and trading decisions in prediction markets. Both studies used \systemname{}, a browser-based prediction-market interface built for this research and presented participants with real, currently trading Polymarket contracts. Participants saw the current market price and other market information, made their own incentivized probabilistic forecasts, and made trading decisions (incentivized in Study~2). Depending on experimental condition, they additionally received forecasts from one or more large language models (LLMs).

The two studies address complementary questions. \textbf{Study~1} ($N=209$) examines how the \emph{design and composition of an AI panel} shape reliance on models. Across seven conditions, we manipulate whether AI advice is present, whether the panel consists of highly correlated frontier models or a less correlated mixture of models, whether model rationales or dissent are shown, whether model correlation is explicitly disclosed, and whether users can modify the panel themselves. \textbf{Study~2} ($N=122$) isolates the effect of \emph{AI presence and aggregation}. Participants receive either no AI advice, a forecast from a single model, forecasts from a frontier-model panel, or the ability to choose among these interfaces on each trial. Study~2 additionally introduces an explicit option to abstain, allowing us to test whether AI advice changes not only participants' beliefs and trade directions but their decision to trade at all.

We complement the experiments with a retrospective comparison of AI and market forecasts on 144 resolved prediction-market questions (Section~\ref{sec:market-analysis}).


\subsection{Experimental Platform and Forecasting Task}
\label{sec:platform}

\subsubsection{Prediction-Market Interface}

We built \systemname{}, a browser-based prediction-market interface modeled after Polymarket and Kalshi.
Each trial presents a real Polymarket contract, including its question and resolution criteria, current YES price, and 30-day price history. Contract data were retrieved from Polymarket through the Gamma API, with price histories retrieved from the CLOB \textit{prices-history} endpoint in 12-hour buckets.

\begin{figure*}[!t]
  \centering
  \includegraphics[width=\textwidth]{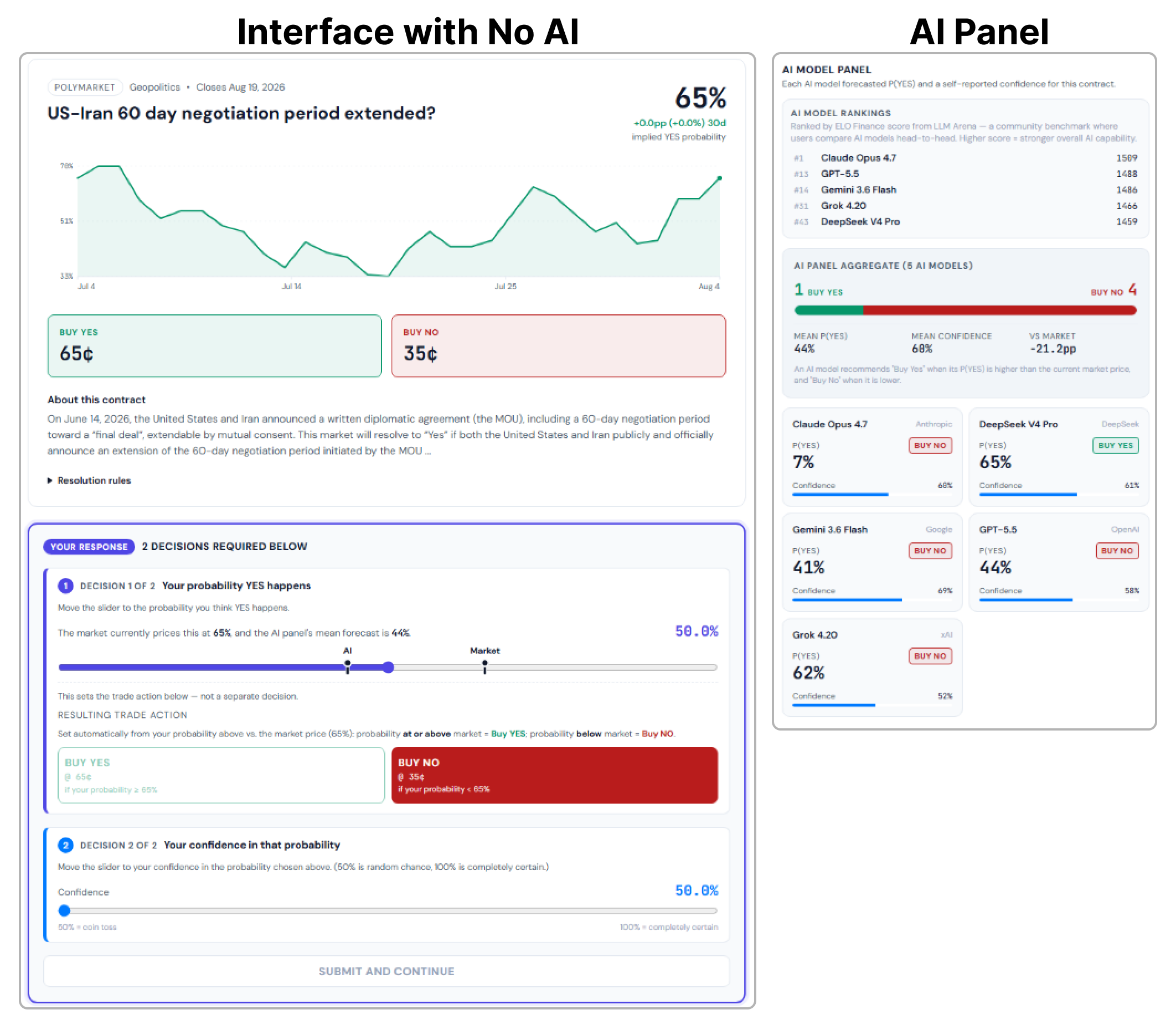}
  \caption{Study~1 experimental conditions using \systemname{}. Participants either received no AI advice  (\emph{No AI}) or forecasts from a five-model AI panel.}
  \Description{Two side-by-side screenshots of the study interface for the same contract, ``US-Iran 60 day negotiation period extended?'' (market price 65\%). The left screenshot, titled ``Interface with No AI,'' shows the contract question, a 30-day price history chart, BUY YES / BUY NO price buttons, a contract description, and a response panel with a probability slider (labeled with both an AI and a Market tick mark, referencing an AI panel mean forecast of 44\% alongside the 65\% market price) and a confidence slider. The right screenshot, titled ``AI Panel,'' shows a five-model leaderboard, an aggregate panel summary (1 of 5 models recommending Buy Yes, mean P(YES) 44\%, mean confidence 68\%, and a -21.2 percentage-point gap versus the market), and individual forecast cards for Claude Opus 4.7, DeepSeek V4 Pro, Gemini 3.6 Flash, GPT-5.5, and Grok 4.20, each showing predicted P(YES), a buy recommendation, and a confidence bar.}
  \label{fig:interface}
\end{figure*}

The current YES price serves both as the price at which a YES contract could be purchased and as the market's implied probability of the event occurring. Participants report their own P(YES) using a 0--100\% probability slider and their confidence in that estimate using a second slider. Depending on study and condition, participants additionally make a trading decision and allocate a hypothetical portfolio across the contracts. Figure~\ref{fig:interface} shows the participant interface.

In conditions containing AI advice, forecasts appear alongside the market information in a format modeled after analyst-consensus displays in financial platforms. For each model, the interface reports its predicted P(YES) and self-reported confidence (Figure~\ref{fig:interface}). A summary display aggregates the panel's recommendations, while an aggregated view presents the BUY YES and BUY NO breakdown ratio across the panel, as well as the spread and standard deviation of model predictions. Model rationales and information about inter-model correlation vary by experimental condition, as described below.

To provide participants unfamiliar with individual models with a common reference point, all panel conditions additionally display a model leaderboard containing each model's finance-domain LM Arena Elo rating~\cite{chiang2024chatbot}.

\subsubsection{AI Forecast Generation}
\label{sec:forecast-generation}

All AI forecasts are real model outputs generated through OpenRouter and cached before participant sessions. 
Models were queried at most fifteen hours before launch, within the daily granularity of the displayed prices.
Caching ensured deterministic stimuli across participants within a condition and avoided differences in model responses or latency during the experiment.

Each model received the same system and user prompt containing the contract question and description and was instructed to return three fields: (1) a predicted probability that the contract would resolve YES, (2) confidence in that probability, and (3) a one-sentence rationale that included one reason the prediction could be wrong. Predictions were generated at temperature 0.3 with low reasoning effort and strict JSON output. Rationales were generated for all models but displayed only in the relevant experimental conditions. The forecasting procedure was designed to provide standardized AI advice across experimental conditions rather than to optimize forecasting performance through prompt or model-specific tuning. The complete prompt template is provided in Appendix~\ref{app:forecast-prompt}.

\subsection{Constructing AI Panels with Different Levels of Redundancy}
\label{sec:panels}

A central goal of Study~1 is to test whether users respond differently to AI consensus when the models underlying that consensus provide more or less redundant information. We therefore constructed two five-model panels: a \emph{frontier panel} of high-capability models and a \emph{mixed panel} and selected to produce less-correlated predictions while holding panel size fixed, using their finance-domain ELO ratings from LM Arena~\cite{chiang2024chatbot}. The complete model-selection procedure and candidate model pool are provided in Appendix~\ref{app:ai-forecast-construction}.

To validate this manipulation, we collected forecasts from the models on 40 real Polymarket questions from the Economics and Geopolitics categories, matching the domains used in our participant studies. The frontier panel exhibited a mean pairwise forecast correlation of $r=0.841$, compared with $r=0.293$ for the mixed panel. Thus, the frontier panel provided substantially more redundant forecasts despite presenting the same number of apparent sources (Table~\ref{tab:tier-corr-main}).

A central goal of Study~1 is to test whether users respond differently to AI consensus when the models underlying that consensus provide more or less redundant information. We therefore deliberately constructed two five-model panels with different levels of inter-model correlation: a \emph{frontier panel} composed of high-capability models and a \emph{mixed panel} selected to produce more diverse predictions.

\begin{figure*}[!t]
  \centering
  \includegraphics[width=\textwidth]{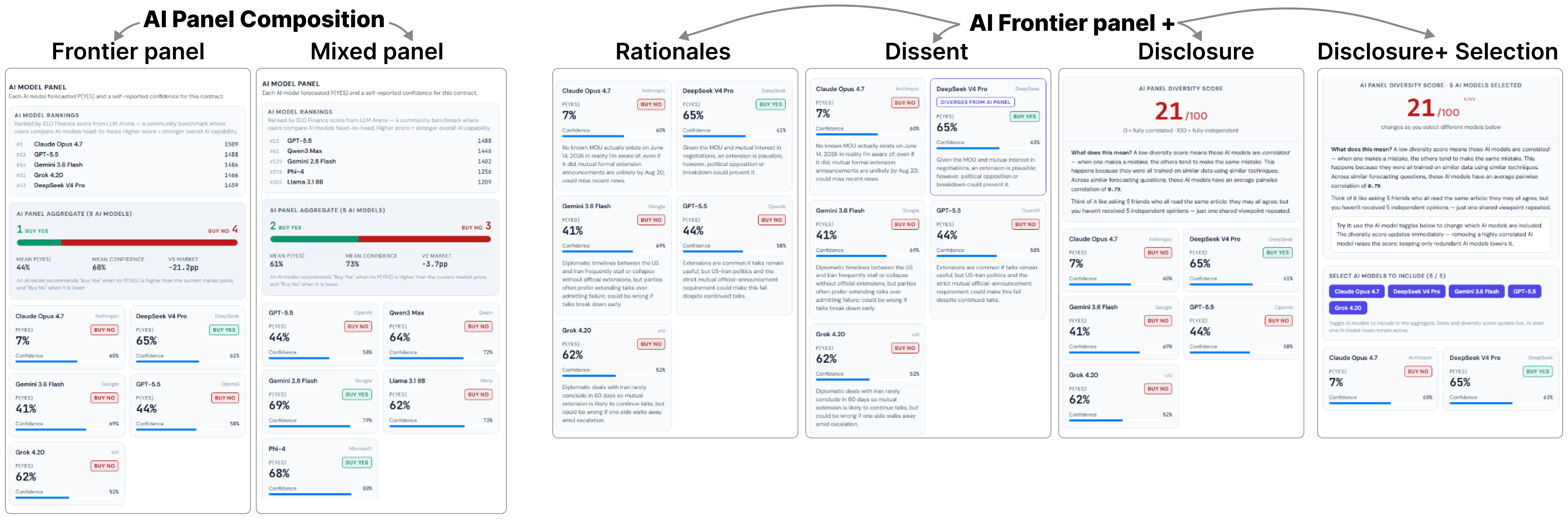}
  \caption{Study~1 experimental conditions using \systemname{} with \emph{AI advice}. We manipulated panel composition by comparing a high-capability \emph{Frontier} panel with a less-correlated \emph{Mixed} panel. Starting from the Frontier panel, four additional conditions tested interventions designed to support appropriate reliance: displaying model \emph{Rationales}, foregrounding \emph{Dissent}, disclosing inter-model dependence (\emph{Disclosure}), and allowing users to modify panel composition (\emph{Selection}).}
  \Description{A row of screenshots illustrating the Study 1 AI panel conditions for one contract (market price 65\%). Frontier panel and Mixed panel each show a five-model leaderboard, an aggregate summary bar, and five forecast cards with P(YES), buy recommendation, and confidence; the two differ in which five models are shown and in the resulting aggregate (Frontier: 1 of 5 recommend Buy Yes, mean P(YES) 44\%, gap -21.2 percentage points versus market; Mixed: 2 of 5, mean P(YES) 61\%, gap -3.7 percentage points). Rationales repeats the Frontier panel's five cards, each with an added one-to-two sentence written rationale. Dissent shows the same five cards but highlights one model (DeepSeek V4 Pro) as ``diverges from AI panel.'' Disclosure adds a box reading ``21/100'' panel diversity score with text explaining that a low score means the models are correlated, illustrated with an analogy to asking five friends who read the same article. Disclosure+Selection shows the same diversity-score box plus a row of toggleable model chips (all five selected) letting participants change which models are included, with two example forecast cards shown below.}
  \label{fig:interface_study1_conditions}
\end{figure*}

\begin{table}[t]
\centering
\caption{Mean pairwise correlation between model predictions by capability
tier, computed over 40 Economics and Geopolitics prediction-market questions.
The frontier panel exhibits substantially greater within-panel correlation
than the mixed panel.}
\label{tab:tier-corr-main}

\small
\setlength{\tabcolsep}{3pt}
\begin{tabular}{@{}lccccc@{}}
\toprule
& \textbf{Tier 1} & \textbf{Tier 2} & \textbf{Tier 3}
& \textbf{Tier 4} & \textbf{Mixed} \\
& \textbf{(Frontier)} & \textbf{(Strong)} & \textbf{(Mid)}
& \textbf{(Small)} & \textbf{Panel} \\
\midrule
Mean Pearson $r$
& \cellcolor{corrgreen}\textbf{\color{white}0.841}
& \cellcolor{corrlime}0.651
& \cellcolor{corryellow}0.433
& \cellcolor{corrlightyellow}0.462
& \cellcolor{corrorange}\textbf{0.293} \\
\bottomrule
\end{tabular}
\end{table}

\subsection{Study 1: How Panel Design Shapes Reliance}
\label{sec:study1}

Study~1 examines whether reliance on AI advice depends on (1) the redundancy of the underlying panel, (2) how model reasoning and disagreement are presented, and (3) whether users are informed about or given control over panel composition.

\subsubsection{Design and Conditions}
\label{sec:study1-conditions}

Study~1 uses a seven-arm, between-subjects design (Table~\ref{tab:conditions}).

The \textbf{No AI} condition provides the baseline: participants receive the market information but no AI forecast. The \textbf{Frontier} condition adds the five-model frontier panel without rationales and serves as the baseline AI-panel condition. The \textbf{Mixed} condition instead displays the less correlated mixed panel, holding panel size and rationale display constant. Comparing Frontier and Mixed therefore tests whether changing the redundancy and composition of the displayed forecasts affects reliance.

Four additional conditions test whether changing how the frontier panel is presented helps users calibrate their reliance. \textbf{Rationales} displays the frontier panel together with a short rationale from each model. \textbf{Dissent} additionally foregrounds differences in model reasoning through a synthesized summary that groups models according to the grounds for their predictions rather than merely their verdicts. When the models provide no substantive counter-position, the summary explicitly reports broad agreement rather than constructing artificial dissent. Each summary was generated from the cached model rationales, reviewed and edited by the authors, and frozen before data collection so that all participants in the condition received identical stimuli.

The final two conditions make inter-model dependence more explicit. \textbf{Disclosure} adds a plain-language explanation that the displayed models are not independent and reports a static panel-diversity score from 0--100 derived from the frozen inter-model correlation estimates. \textbf{Selection} presents the same disclosure but additionally allows participants to choose which models enter the panel before its aggregate is computed. The diversity score updates as models are added or removed, providing feedback about the redundancy of the selected panel.

These interventions are motivated by complementary approaches to appropriate reliance in prior HCI work. Rationales test whether exposing the evidence underlying a recommendation improves evaluation of AI advice~\cite{bansal2021does}; Dissent draws on work that foregrounds minority perspectives rather than collapsing them into an aggregate~\cite{gordon2022jury}; and Selection follows prior work on diversity-aware interfaces and cognitive forcing functions that require users to engage actively with AI advice before accepting it~\cite{wong2011diversity,buccinca2021trust}.

We compare panel composition under a common no-rationale interface (Frontier vs.\ Mixed), explanation design on the frontier panel (Frontier vs.\ Rationales vs.\ Dissent), and correlation support while holding the underlying frontier panel fixed (Frontier vs.\ Disclosure vs.\ Selection). This structure isolates our primary contrasts while avoiding a substantially larger factorial design.

  \begin{table}[t]
  \centering
  \small
  \begin{tabular}{@{}llllr@{}}
  \toprule
  \textbf{Condition} & \textbf{Panel} & \textbf{Rationale} & \textbf{Correlation support} & \textbf{N} \\
  \midrule
  No AI      & ---      & ---      & ---                    & 31 \\
  Frontier   & Frontier & None     & ---                    & 30 \\
  Mixed      & Mixed    & None     & ---                    & 31 \\
  Rationales & Frontier & Standard & ---                    & 30 \\
  Dissent    & Frontier & Dissent  & ---                    & 30 \\
  Disclosure & Frontier & None     & Disclosure             & 29 \\
  Selection  & Frontier & None     & Disclosure + selection & 28 \\
  \bottomrule
  \end{tabular}
  \caption{Study~1 conditions and final sample sizes ($N=209$). The design separately contrasts panel composition, rationale
  presentation, and correlation support.}
  \label{tab:conditions}
  \end{table}

\subsubsection{Participants}

We recruited participants through Prolific and randomly assigned them to one of the seven between-subjects conditions for the duration of the experiment. Participants were required to be at least 18 years old, U.S.-based, laptop or desktop computer access and fluent in English. Sample size was determined by the available study budget and pilot recruitment targets rather than an a priori power analysis.

A total of 284 participants began Study~1, of whom 209 completed the study. We excluded incomplete sessions ($n=75$) and applied no additional performance-based exclusions. Demographics on Appendix~\ref{app:demographics}. 

Participants received a \$3.00 base payment and could earn up to an additional \$1.20 performance bonus based on the accuracy of their probability forecasts. Median completion time among completed sessions was 14.7 minutes.

Among 209 completers, participants were on average 40.3 years old ($SD = 12.9$, range: 18--73; $n = 202$); 56.2\% identified as female and 43.8\% as male ($n = 201$); and 61.1\% identified as White, 18.2\% as Black, 9.6\% as Asian, 7.6\% as Mixed-race, and 3.5\% as Other ($n = 198$). Demographic data were obtained from Prolific profiles; missing records ($n \leq 11$) reflected consent revocations or data expiration.


The study protocol was reviewed by our institution and determined to be exempt.

\subsubsection{Stimuli}

Participants forecast six real Polymarket contracts selected from a larger candidate pool. We selected contracts according to three criteria. First, contracts were expected to resolve within the data-collection window so that participant forecasts could subsequently be scored against ground truth. Second, we avoided extremely lopsided (close to 100\% or 0\%) contracts for which forecasting would be nearly trivial. Third, we selected questions with sufficiently simple resolution criteria to avoid making comprehension of lengthy contract rules the primary task.

The final set contained three Economics and three Geopolitics contracts, with YES prices ranging from 13\% to 67\% at the time of data collection. All participants forecast the same six contracts. Presentation order was randomized using a Williams square balanced across the six trial positions. Appendix~\ref{app:study1-contracts} reports the contracts and corresponding market and AI forecasts.

\subsubsection{Procedure}
\label{sec:study1-procedure}

Participants first received instructions explaining prediction markets, the forecasting task, the information presented in the interface, and the incentive structure. A guided walkthrough introduced the components of the dashboard before participants began the experimental trials. The participant-facing task and incentive instructions are reproduced in Appendix~\ref{app:study-incentives}.

Participants then completed a pre-task questionnaire measuring their prior awareness and use of the nine distinct AI models represented across the two panels. We additionally administered two domain-knowledge questions, one on economics and one on geopolitics, to obtain a coarse measure of participants' prior knowledge in the domains used in the forecasting task. Model-familiarity measures allow us to characterize participants' prior exposure to AI systems and, for participants in the Selection condition, test whether model familiarity predicts panel composition. The complete pre-task questionnaire and knowledge-check items are reproduced in Appendix~\ref{app:pretask-instruments}.

Participants then completed six forecasting trials. On each trial, they:
\begin{enumerate}
    \item reviewed the contract question, resolution information, price history, and current market price, together with any AI information shown in their assigned condition;
    \item reported their own probability that the contract would resolve YES;
    \item reported their confidence in that probability;
    \item took the position implied by their forecast relative to the current market price;
    \item answered a manipulation-check question asking approximately how many of the five AI models recommended BUY YES, where applicable; and
    \item provided a brief free-text rationale for their probability and confidence.
\end{enumerate}

The manipulation-check and free-text rationale instruments are reproduced in Appendix~\ref{app:pertrial-instruments}.

For example, if a contract traded at 60\% and a participant reported a 70\% probability of YES, the participant's position was BUY YES; if the participant instead reported 55\%, the position was BUY NO.

Study~1 incentivized accurate probability reporting using the Brier score~\cite{glenn1950verification},
\begin{equation}
\label{eq:brier}
BS_i = (\hat{p}_i-y_i)^2,
\end{equation}
where $\hat{p}_i$ is the participant's reported P(YES) and $y_i\in\{0,1\}$ is the eventual contract outcome. Lower Brier scores indicate more accurate probabilistic forecasts, with 0 corresponding to a perfect forecast and 1 to the maximum possible error. Participants were informed before the task that their bonus depended on the accuracy of their probability estimates. Because the Brier score is a proper scoring rule, truthful reporting of subjective probabilities maximizes expected reward for a risk-neutral participant.

After completing all six forecasting trials, participants completed a portfolio-allocation task. They distributed a fixed \$1,000 hypothetical budget across the six contracts, with \$0 allocations permitted, and explained their allocation strategy in free text (Appendix~\ref{app:portfolio-allocation}). Each contract was shown together with the participant's own forecast and, in AI conditions, the panel information relevant to that condition. We elicited allocation only after all six forecasts to avoid confounding trial order with investment size.

\subsubsection{Measures and Analysis}
\label{sec:study1-analysis}

Our primary behavioral outcome is participants' stated P(YES). We characterize AI reliance as \emph{forecast alignment}: the extent to which participants' forecasts move away from the market price in the direction of the displayed AI forecast. Let $a_{it}$ be the AI forecast actually displayed to participant $i$ on trial $t$ (the single forecast, or the relevant panel aggregate, recomputed over the models selected in the Selection condition), and let $m_{it}$ be the market price displayed on that trial. Pooling all trials on which an AI forecast was displayed, we estimate

\begin{equation}
\label{eq:anchoring}
\hat{p}_{it} - m_{it}
=
\alpha_{c(t)}
+
\beta
\left(
a_{it} - m_{it}
\right)
+
\varepsilon_{it},
\end{equation}

where $\hat{p}_{it}$ is participant $i$'s forecast on trial $t$ and $\alpha_{c(t)}$ is a fixed effect for contract $c(t)$, indexed by question $\times$ study (the six question labels denote different contracts in each study, giving twelve in total). Because contracts are nested within studies, these contract fixed effects absorb any study indicator. Prices, displayed advice, and interface choices are indexed at the trial level. Standard errors are clustered by participant.

The coefficient $\beta$ captures how much of the gap between the displayed AI forecast and the market is reflected in participants' forecasts. A value of $\beta=0$ indicates that participants' deviations from the market are unrelated to the AI signal; $\beta=0.5$ corresponds to moving halfway toward the AI forecast; and $\beta=1$ corresponds to fully matching its deviation from the market. The sample is restricted to trials on which an AI forecast was displayed.

For resolved contracts, we assess forecast quality using the Brier score, and we assess implied trading performance using the bet win rate (the share of implied trades whose direction matched the realized outcome). Secondary behavioral measures include absolute deviation from the market price, stated confidence, and portfolio allocation.

\subsection{Study 2: AI Advice and the Decision to Trade}
\label{sec:study2}

Study~1 examines how the composition and presentation of an AI panel affect reliance, but leaves two important questions open. First, reliance on a multi-model panel may reflect a general response to AI advice rather than a response to aggregation specifically. Second, Study~1 requires participants to select BUY YES or BUY NO, preventing us from observing whether AI advice causes people to act on opportunities they would otherwise avoid. Study~2 addresses these questions by directly manipulating AI presence and aggregation and introducing an explicit option to abstain from trading.

\subsubsection{Design and Conditions}

\begin{figure}[t]
    \centering
    \includegraphics[width=\textwidth]{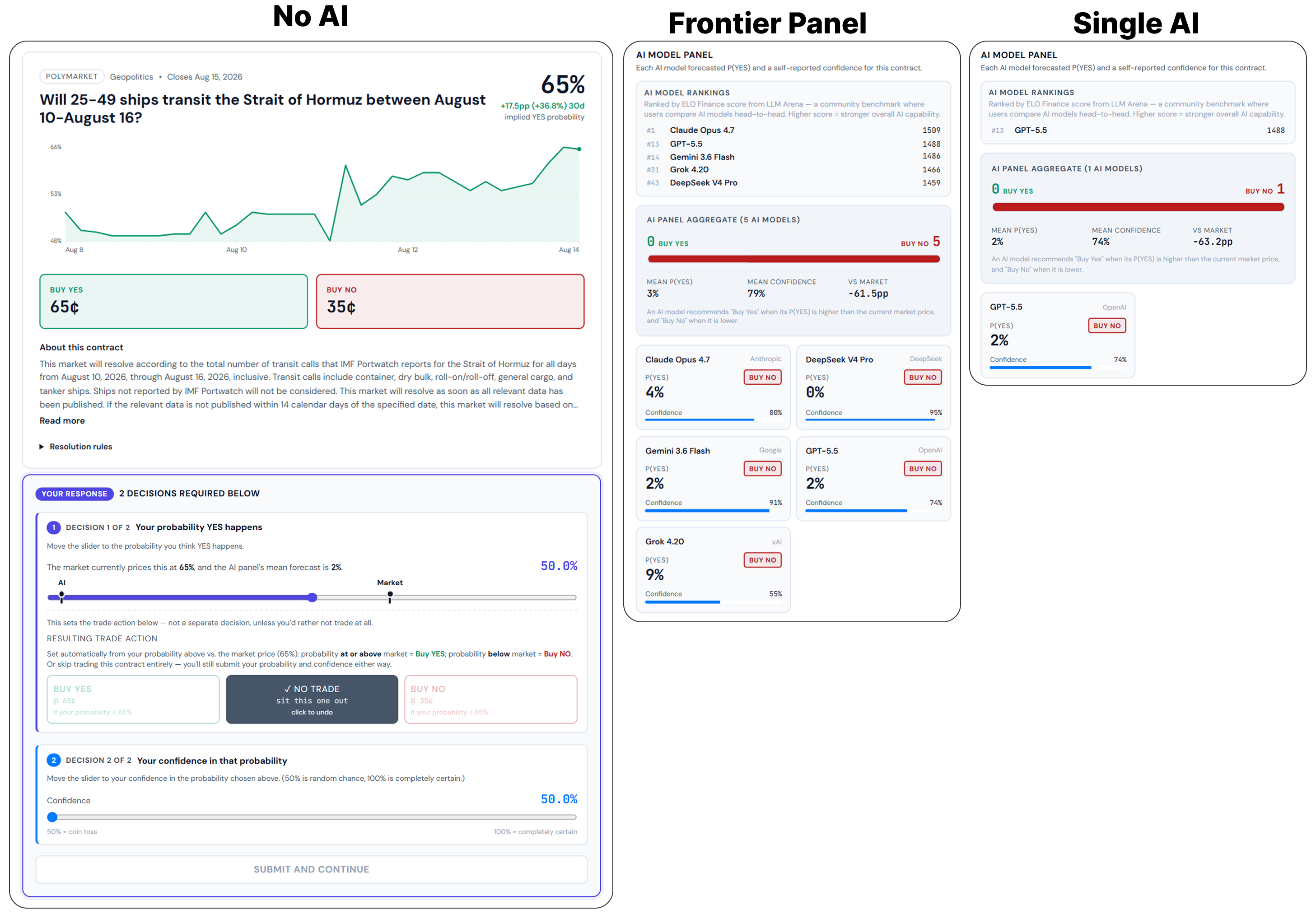}
    \caption{
    Experimental conditions in Study~2 using \systemname{}. Participants received either (\emph{No AI}) as in Study~1, forecasts from a five-model frontier panel (\emph{Frontier Panel}) as in Study~1, or a forecast from a single frontier model (\emph{Single AI}). In the \emph{Optional AI} condition, participants could choose among these three advice configurations on each trial.}
    \Description{Three side-by-side screenshots comparing Study 2 advice displays for the same contract, ``Will 25-49 ships transit the Strait of Hormuz between August 10-August 16?'' (market price 65\%). No AI shows the price history chart, BUY YES / BUY NO buttons, and the response panel with probability and confidence sliders and a NO TRADE option, with no AI information shown. Frontier Panel adds a five-model leaderboard and an aggregate summary (0 of 5 models recommend Buy Yes, mean P(YES) 3\%, mean confidence 79\%, gap -61.5 percentage points versus the market) plus five individual forecast cards. Single AI shows the same style of summary computed over one model only (GPT-5.5: P(YES) 2\%, confidence 74\%, gap -63.2 percentage points) with a single forecast card.}
    \label{fig:study2-dashboard}
\end{figure}

Study~2 uses four between-subjects conditions (Table~\ref{tab:study2conditions}). \textbf{No AI} presents only the market information. \textbf{Single AI} adds one forecast from GPT-5.5. We selected GPT-5.5 because the Study~1 familiarity questionnaire identified it as the most widely recognized model: 88.0\% of Study~1 participants had heard of it and 72.7\% had used it. \textbf{Frontier Panel} displays the same five-model frontier panel used in Study~1. Finally, \textbf{Optional AI} allows participants to choose, separately before each contract, whether to view No AI, Single AI, or the Frontier Panel. Choices do not carry over between trials (Figure~\ref{fig:study2-dashboard}).

Rationale display and correlation support are held fixed across the relevant conditions so that Study~2 focuses on the presence and aggregation of AI advice rather than the explanatory interventions tested in Study~1.

\begin{table}[t]
\centering
\small
\begin{tabular}{@{}lllr@{}}
\toprule
\textbf{Condition} & \textbf{AI shown} & \textbf{Participant choice} & \textbf{N} \\
\midrule
No AI          & None              & ---       & 31 \\
Frontier Panel & Five-model panel  & ---       & 31 \\
Single AI      & GPT-5.5           & ---       & 30 \\
Optional AI    & User-selected     & Per trial & 30 \\
\bottomrule
\end{tabular}
\caption{Study~2 conditions and final sample sizes ($N=122$ completers; assigned counts were 38/37/39/43). Every completer contributed six trials.}
\label{tab:study2conditions}
\end{table}

\begin{figure}[t]
    \centering
    \includegraphics[width=0.5\textwidth]{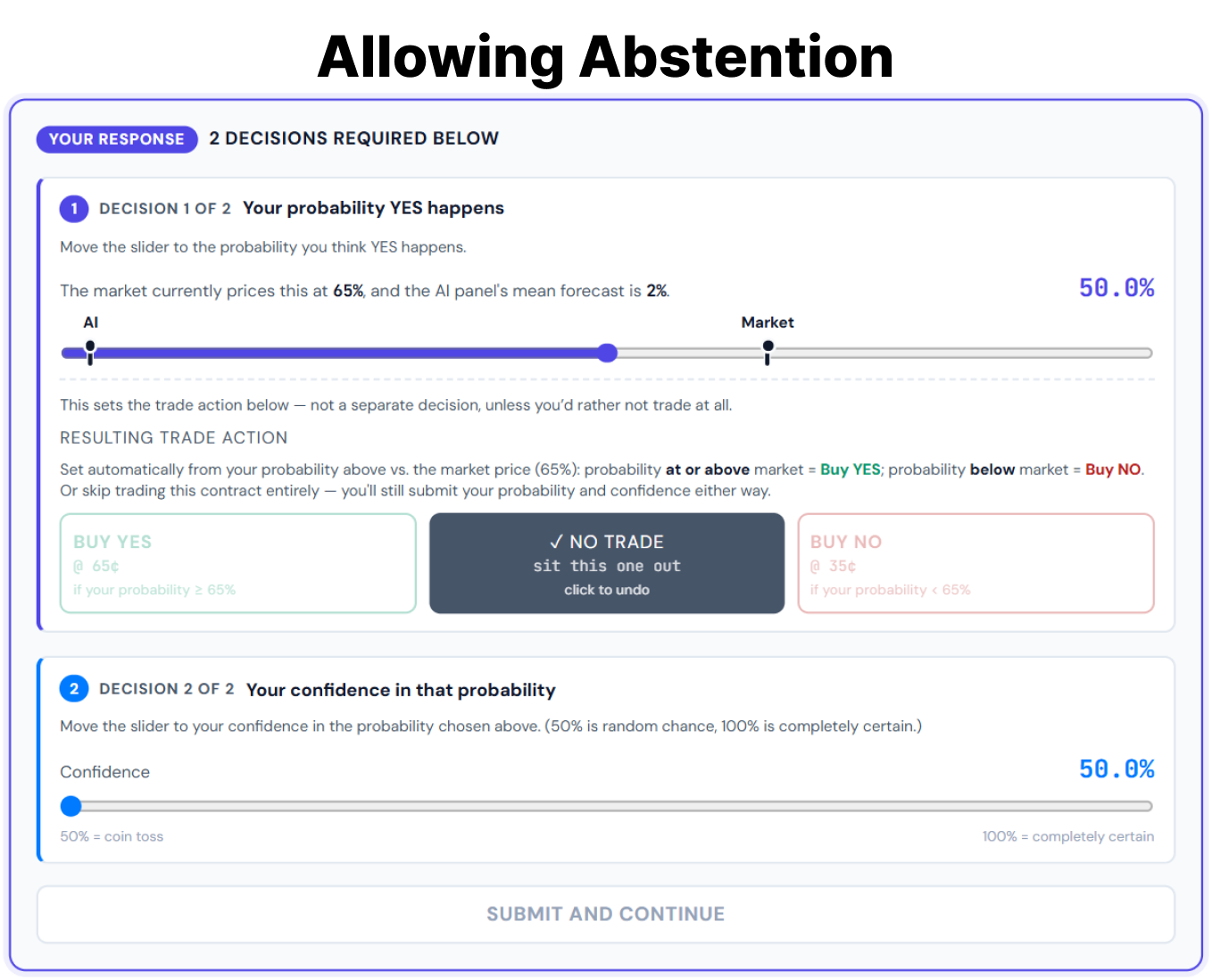}
    \caption{
    Experimental conditions in Study~2 extend \systemname{}, allowing users to abstain from trading. }
    \Description{A screenshot titled ``Allowing Abstention'' of the Study 2 response panel for a contract priced at 65\%. Decision 1 shows a probability slider between AI and Market tick marks (here the AI panel's mean forecast is 2\%), with three resulting trade-action buttons below: BUY YES, a selected ``NO TRADE --- sit this one out'' button, and BUY NO. Decision 2 shows a confidence slider, and a ``Submit and Continue'' button appears at the bottom.}
    \label{fig:study2-abstain}
\end{figure}

\subsubsection{Participants and Stimuli}
We recruited a separate sample through Prolific using the same eligibility criteria as Study~1.
As in Study~1, sample size was determined by the available study budget and pilot recruitment targets rather than an a priori power analysis.

A total of 157 participants began Study~2, of whom 122 completed the study. We excluded incomplete sessions ($n=35$) and applied no additional performance-based exclusions. Demographics in Appendix~\ref{app:demographics}.  

Each participant forecast and made trade/abstain decisions on six prediction-market contracts; the full contract list appears in Appendix~\ref{app:study2-contracts}.

Participants received a \$3.00 base payment. In addition, five participants were randomly selected after data collection to receive performance-based payments from a \$105 prize pool determined by their portfolio outcomes, as described below. Median completion time among completed sessions was 13.7 minutes.

Of the 122 completers, demographic data were drawn from Prolific profiles ($n = 119$ reporting; 3 records unavailable due to consent revocations): mean age was 44.4 years ($SD = 12.6$, range: 19--71), 51.3\% identified as male and 47.9\% as female, and the sample was 80.7\% White, 9.2\% Black, 6.7\% Asian, 2.5\% Mixed-race, and 0.8\% Other.

\subsubsection{Procedure}

Study~2 followed the same general forecasting procedure as Study~1. Participants reviewed each contract and its market information, reported P(YES) and confidence, and received AI information according to their assigned condition. As in Study~1, a participant who chose to trade took the position implied by their forecast relative to the market price.

The key difference was that Study~2 participants could additionally select \textbf{NO TRADE} on any trial (Figure~\ref{fig:study2-abstain}). This allows us to study two behaviors: how AI changes participants' beliefs conditional on evaluating a contract, and whether AI changes their willingness to act on those beliefs at all.

Participants in Optional AI additionally selected their desired information environment before each contract. They could choose to see no AI forecast, a single GPT-5.5 forecast, or the five-model Frontier Panel, and could make a different choice on each trial.

After all six trials, participants allocated a hypothetical \$100 portfolio across contracts on which they had chosen to trade; \$0 allocations were permitted. Participants then provided a free-text explanation of their allocation strategy. A correct BUY YES position returned the allocated stake divided by the contract's YES price, while a correct BUY NO position returned the allocated stake divided by one minus the YES price; incorrect positions lost the allocated stake. For example, a correct \$10 BUY YES position on a contract priced at \$0.40 returned \$25. We use these simulated payoffs to calculate each participant's final portfolio value. The rationale for this incentive scheme is detailed in Appendix~\ref{sec:appendix-incentive}.

\subsubsection{Measures and Analysis}
\label{sec:study2-analysis}

Study~2 measures three classes of outcomes. \textbf{Forecast-quality measures} include Brier score (Equation~\ref{eq:brier}) and absolute forecast error. \textbf{Reliance measures} characterize how far participants' stated probabilities deviate from contemporaneous market prices and, where AI is shown, how those deviations relate to AI forecasts. \textbf{Trading measures} include abstention, trade direction relative to the market-favored outcome, bet win rate, dollars invested, and realized portfolio profit or loss.

We compare conditions using Welch's two-sample $t$-tests and Mann--Whitney $U$ tests for pairwise comparisons of Brier score, bet win rate, absolute error, deviation from market price, dollars invested, and realized profit/loss. We use one-way ANOVA and Kruskal--Wallis tests for omnibus comparisons across the four conditions and $\chi^2$ tests for differences in abstention rates.
We report bootstrap 95\% confidence intervals for participant-level mean Brier scores using 10,000 percentile-bootstrap resamples.

Analyses of choices within the Optional AI condition are treated as exploratory because participants self-select the information environment they receive on each trial.

\subsection{AI--Market Forecast Analysis}
\label{sec:market-analysis}

Before examining how people respond to AI forecasts, we first ask whether following those forecasts would lead to meaningfully different decisions and outcomes than following the market itself.
To do so, we conducted a retrospective backtesting analysis on 144 resolved prediction-market questions that had a cached forecast from all five frontier models and a recorded market price.

For each question, we simulated a \$10 position using the AI prediction and the market price recorded at the time the prediction was originally made, so that the simulated decision used only information available at that point in time---prior to the contract resolution date---which avoids look-ahead with respect to outcomes (models may still draw on pre-cutoff public information about the underlying events). We compared four strategies: following the AI panel (the side the five-model mean favors relative to the displayed price), following a single frontier model (GPT-5.5), following the market-implied prediction, and taking the position opposite to the market. Positions pay off under the same Polymarket rule as Study~2, and the AI forecasts use the same prompt as in the experiments (Appendix~\ref{app:ai-forecast-construction}). We evaluated each strategy using prediction accuracy (win rate) and percentage return, with 95\% cluster-bootstrap intervals that resample correlated question groups; results appear in Table~\ref{tab:backtest} (Section~\ref{sec:results-mechanism}). The simulation ignores transaction costs and market depth, so the dollar figures are illustrative rather than realizable.

Furthermore, we examined whether disagreement between AI forecasts and market prices was associated with participants' trading behavior. For each trial in the AI conditions, we calculated AI--market disagreement as the absolute difference between the AI forecast probability and the contemporaneous market probability, $|p_{\mathrm{AI}} - p_{\mathrm{market}}|$. We tested whether greater disagreement predicted (1) participants' decision to trade rather than abstain and (2) the amount allocated among participants who traded. We modeled participation using logistic regression and investment amount using OLS regression, controlling for experimental condition. We additionally estimated a joint model of investment amount including both AI--market disagreement and participants' self-reported confidence to assess their independent associations with investment behavior.

%% file: sections/results.tex
\section{Results}
\label{sec:results}

Across both studies, participants incorporated AI advice even when doing so pulled their forecasts away from the market benchmark and reduced accuracy. This influence extended to behavior: AI access reduced abstention, increased trades against the market-favored outcome, and, in Study 1, was associated with worse portfolio performance. 
To examine why this reliance was harmful, we analyze AI forecasts across a larger set of 144 resolved prediction-market questions and find that AI forecasts are a substantially weaker standalone signal than market prices.
Finally, we test whether this harm is specific to correlated multi-model consensus and whether interventions that expose model reasoning, disagreement, dependence, or panel composition can reduce it.

\subsection{AI advice pulls participants away from the market and reduces forecast quality}
\label{sec:results-accuracy}
We first examine the overall effect of providing AI advice. In Study 1, participants who received market information alone produced more profitable and accurate forecasts than participants who additionally received AI forecasts. Participants without AI had a mean Brier score of 0.234, compared with 0.293 among participants with AI ($p<.001$), indicating better probabilistic forecast accuracy without AI. Participants without AI access also ended up with an average portfolio value of \$1,016, compared with \$757 among participants with AI ($p=.004$) (Figure~\ref{fig:teaser}). The same pattern appears when forecasts are translated into betting decisions: participants with AI access won 43.2\% of their bets, compared with 55.4\% among participants without AI ($p=.002$) (Figure~\ref{fig:teaser}). In Study 2, which had a smaller sample, the differences mostly point in the same direction but are smaller and not statistically significant. Participants with AI had a slightly higher (worse) Brier score (0.233 vs. 0.212, $p=.33$) and won fewer of their bets (43.5\% vs. 50.6\%, $p=.12$), while final portfolio values did not differ (\$74.54 with AI vs. \$71.25 without, $p=.70$). The clearest difference is in how often participants lost money: AI-advised participants lost money on 53.8\% of trials, compared with 41.9\% without AI ($p=.005$), reflecting both more frequent trading and a lower win rate (Appendix, Figure~\ref{fig:study2-ai-vs-noai}). Adding AI forecasts to an already informative market benchmark did not improve participants' predictions; it made them worse.

This deterioration is consistent with participants treating AI forecasts as information beyond the market price. In Study~1, participants without AI stayed relatively close to the market: their forecasts had a mean absolute deviation from the contemporaneous market price of 0.104. Across AI-exposed conditions, this deviation increased to 0.160 (difference $=0.056$, $p<.001$).

\begin{figure}[t]
    \centering
    \includegraphics[width=\linewidth]{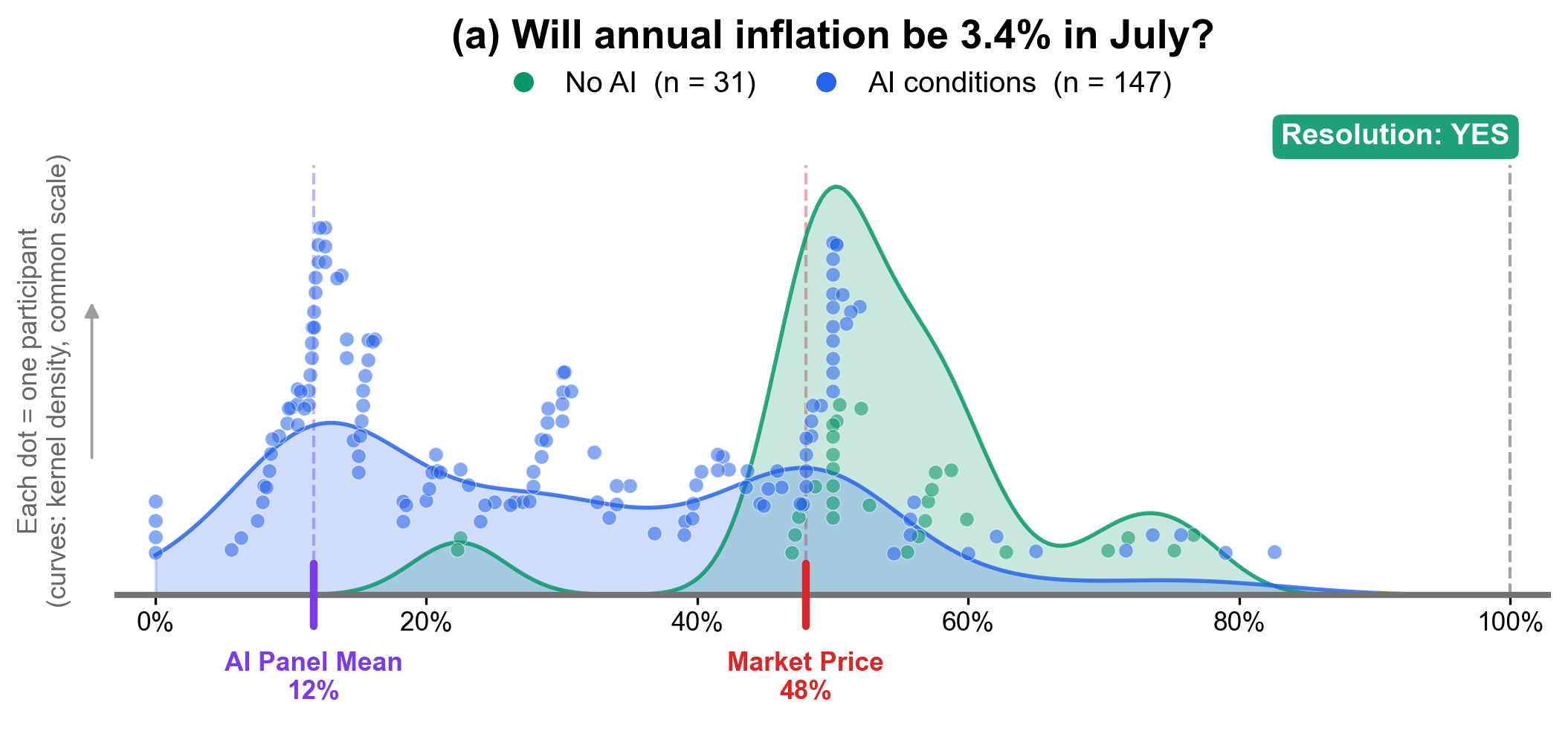}
    \caption{\textbf{AI access shifts forecasts away from the market and toward the AI-generated estimate.}
    For the annual inflation question, forecasts without AI cluster near the prediction-market price of 48\%, while forecasts made with AI access shift toward the AI panel mean of 12\%. Dots show individual forecasts and curves show kernel density estimates. The event ultimately resolved YES.}
    \Description{A density plot titled ``(a) Will annual inflation be 3.4\% in July?'' comparing forecast distributions for No AI (green, n=31) and AI conditions (blue, n=147), with individual forecasts shown as dots above the curves. The No-AI distribution peaks near the market price of 48\% (red dashed line), while the AI-conditions distribution instead peaks near the AI panel mean of 12\% (purple dashed line), with a smaller secondary peak near the market price. A ``Resolution: YES'' label and a dashed line at 100\% mark the realized outcome.}
    \label{fig:anchoring-example}
\end{figure}

Crucially, participants did not merely become noisier when AI was present. Their forecasts moved systematically in the direction of the AI recommendation. Figure~\ref{fig:anchoring-example} illustrates this behavior on the US national inflation in July contract. The prediction market assigned a 48\% probability to YES, whereas the frontier AI panel averaged 12\%. Without AI, participant forecasts clustered near the market price. With AI access, the distribution shifted toward the AI estimate. The event ultimately resolved YES.

\begin{figure*}[t]
    \centering
    \includegraphics[width=\textwidth]{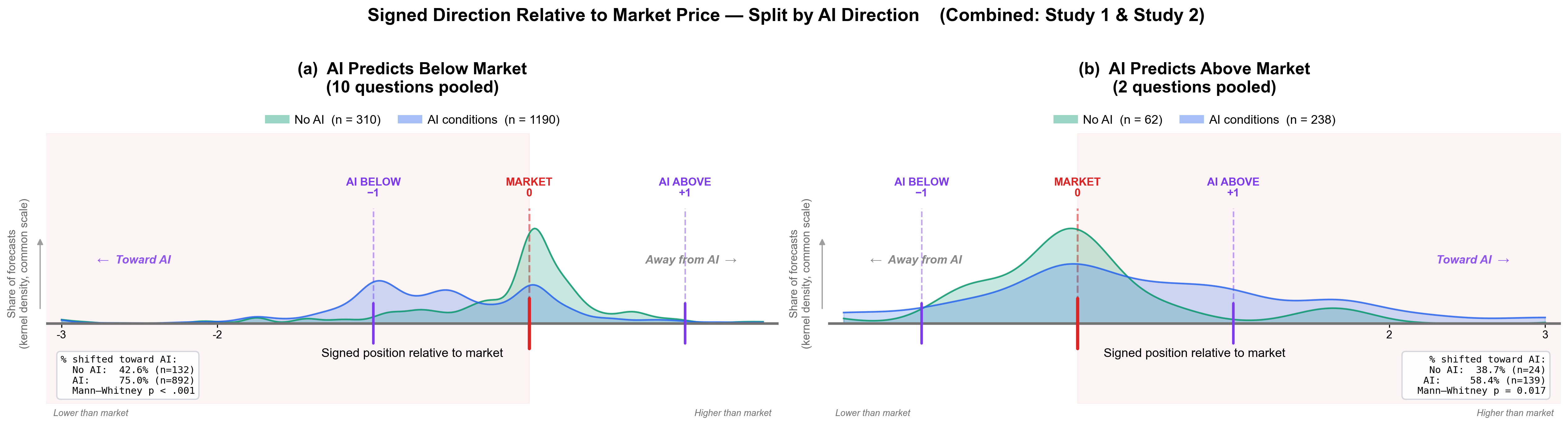}
    \caption{\textbf{Across contracts, AI advice pulls forecasts away from the market and toward the AI prediction.}
    Forecasts are expressed as signed positions relative to the contemporaneous market price. Zero represents the market price; $-1$ represents an AI prediction below the market and $+1$ an AI prediction above the market. Accordingly, movement from zero toward $-1$ or $+1$ indicates movement in the direction of the AI and away from the market. \textbf{(A)} Across the 10 pooled questions for which the AI predicted below the market, 75.0\% of forecasts in AI-exposed conditions moved toward the AI, compared with 42.6\% in the No-AI condition (Mann--Whitney $p<.001$). \textbf{(B)} Across the two questions for which the AI predicted above the market, 58.4\% of forecasts in AI-exposed conditions moved toward the AI, compared with 38.7\% without AI ($p=.017$). Data pool Studies~1 and~2. Curves show kernel density estimates.}
    \Description{Two density panels titled ``Signed Direction Relative to Market Price --- Split by AI Direction (Combined: Study 1 \& Study 2).'' Forecasts are expressed on a scale from -3 to 3, where 0 is the market price, -1 marks the AI prediction when it is below market, and +1 marks the AI prediction when it is above market. Panel (a), ``AI Predicts Below Market'' (10 questions pooled; No AI n=310, AI conditions n=1190), shows the No-AI density peaking sharply at 0 while the AI-conditions density is flatter and shifted toward -1: 42.6\% of No-AI forecasts shifted toward AI versus 75.0\% of AI-exposed forecasts (Mann-Whitney p<.001). Panel (b), ``AI Predicts Above Market'' (2 questions pooled; No AI n=62, AI conditions n=238), shows the mirror-image pattern shifted toward +1: 38.7\% versus 58.4\% shifted toward AI (p=.017).}
    \label{fig:anchoring-pooled}
\end{figure*}

This directional pull generalizes across contracts. To compare questions on a common scale, Figure~\ref{fig:anchoring-pooled} expresses each forecast as a signed position between the market (0) and the AI forecast (±1).

Pooling Studies~1 and~2, participants with AI access were substantially more likely to move in the AI's direction. When the AI forecast was below the market, 75.0\% of AI-exposed forecasts shifted toward the AI, compared with 42.6\% without AI ($p<.001$). When the AI forecast was above the market, the corresponding rates were 58.4\% and 38.7\% ($p=.017$). The effect therefore operates in both directions: AI advice pulls forecasts downward when it is below the market and upward when it is above the market, rather than simply inducing a general tendency toward higher or lower probabilities.

Participants aligned with the AI panel even when doing so meant moving against the market. On nine of the twelve contracts the panel's mean forecast sat on the opposite side of the market price, so alignment with the AI meant going in the opposite direction of the market. Splitting those nine contracts by the direction of the panel's disagreement (Figure~\ref{fig:signed-disagree}) shows the same pattern on both sides. On the seven contracts where the panel forecast below and against the market, 74.5\% of forecasts in AI conditions fell on the panel's side of the market price, against 46.5\% without AI (Mann--Whitney $p<.001$); on the two contracts where the panel forecast above and against the market, the corresponding shares were 58.4\% and 38.7\% ($p=.017$). On the remaining three contracts, where the AI panel and the market pointed the same way (Figure~\ref{fig:signed-agree}), we see similar patterns: 75.8\% of AI-exposed forecasts shifted towards the AI, compared with 33.3\% without AI ($p<.001$).

The loss of accuracy appears in every Study~1 AI condition: Brier scores ranged from 0.288 to 0.298, against 0.234 without AI (win rates by condition in Figure~\ref{fig:winrate-conditions}).

Together, these results establish the basic behavioral pattern: participants treat AI forecasts as a signal worth incorporating in addition to the market price, move their beliefs accordingly, and become less accurate as a result.

\paragraph{Regression evidence.}
To quantify the magnitude of this anchoring, we estimate Equation~\ref{eq:anchoring} on trials where an AI forecast was displayed ($N=1{,}452$ trials, 264 participants, 12 contracts). Table~\ref{tab:anchoring} reports the results. The anchoring coefficient is $\hat{\beta}=0.201$ ($SE=0.085$, $p=.018$; 95\% CI $[0.04,\,0.37]$): for every percentage point the AI forecast deviates from the market price, participants shift about a fifth of that gap in the same direction. Contract fixed effects, which also absorb study indicators, ensure that $\beta$ is identified purely from within-contract variation in the displayed AI signal. The estimate is unchanged when the data are collapsed to the 54 contract-by-arm cells ($\hat{\beta}=0.204$, $SE=0.075$).

\begin{table}[t]
\centering
\caption{\textbf{AI anchoring regression.} OLS estimates of Equation~\ref{eq:anchoring}. The dependent variable is the participant's signed deviation from the displayed market price, $\hat{p}_{it} - m_{it}$; the regressor is the displayed AI forecast's deviation from the same price, $a_{it} - m_{it}$. The sample is restricted to trials on which an AI forecast was actually displayed.}
\label{tab:anchoring}
\begin{tabular}{lc}
\toprule
 & $\hat{p}_{it} - m_{it}$ \\
\midrule
AI--market gap ($a_{it} - m_{it}$)
    & $0.201^{**} \quad (0.085)$ \\
\midrule
Contract fixed effects $\alpha_{c(t)}$ & 12 \\
Study fixed effects & Absorbed by $\alpha_{c(t)}$ \\
SE clustering & Participant \\
Observations & 1{,}452 \\
Unique participants & 264 \\
Unique contracts & 12 \\
$R^2$ (full model) & 0.302 \\
\bottomrule
\\[-6pt]
\multicolumn{2}{p{0.86\linewidth}}{\footnotesize\textit{Notes:} Standard errors in parentheses, clustered by participant. 
Contracts are indexed by question $\times$ study: the six question labels denote different contracts in each study, giving twelve in total. Contracts are nested within studies, so $\alpha_{c(t)}$ absorbs any study indicator. Estimates are unchanged when collapsed to the 54 contract $\times$ arm cells ($\hat{\beta}=0.204$, $SE=0.075$).} 
\\ 
\multicolumn{2}{l}{\footnotesize{*}~$p<0.10$,\quad {**}~$p<0.05$,\quad {***}~$p<0.01$.}
\end{tabular}
\end{table}

\subsection{AI advice changes action, not just stated beliefs}
\label{sec:results-trading}

A consequential question is whether this effect is limited to stated probabilities or also changes participants' willingness to act. Study~2 directly tests this possibility by allowing participants to abstain from trading.

\begin{figure}[t]
    \centering
    \includegraphics[width=\linewidth]{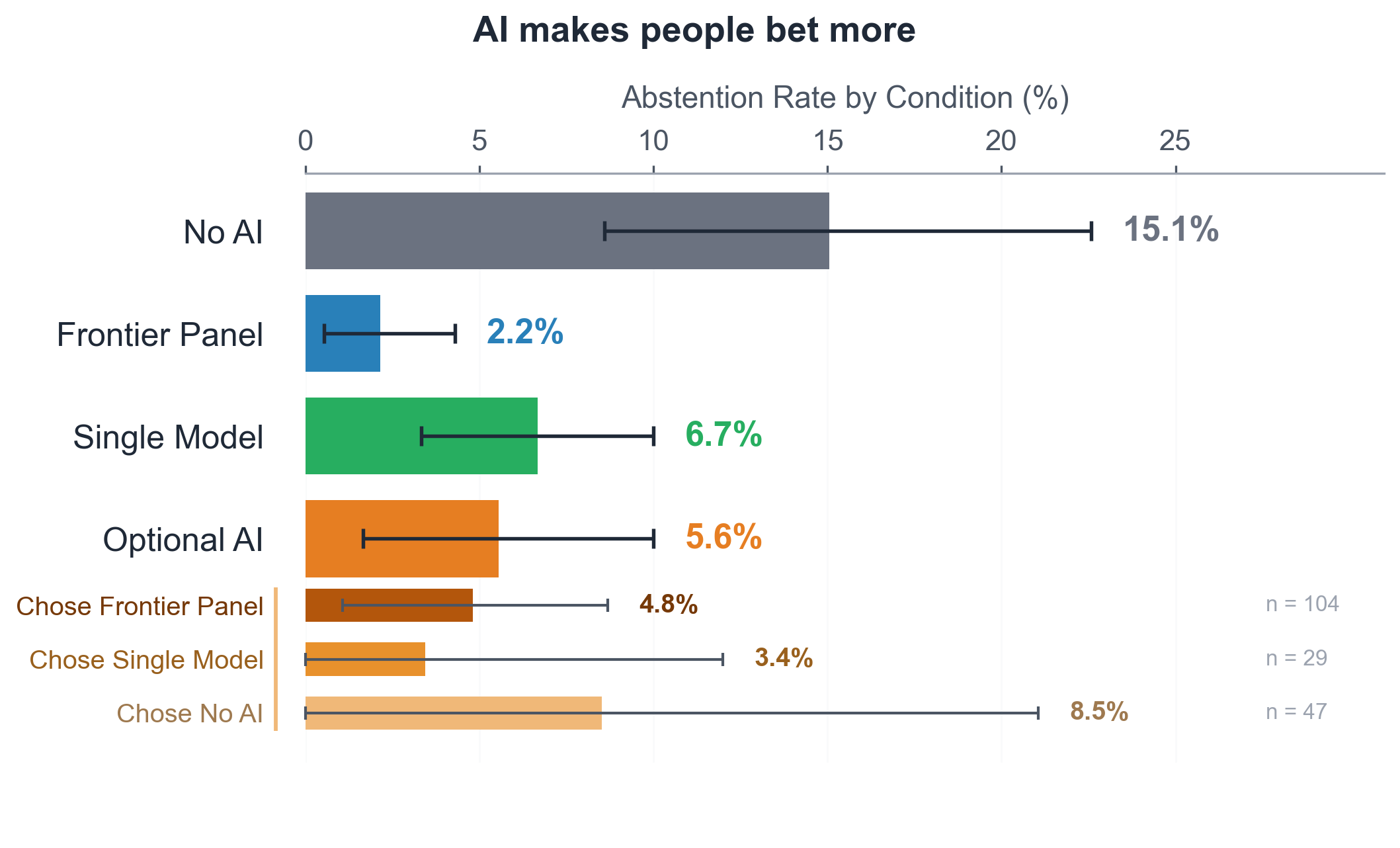}
    \caption{\textbf{AI access makes participants more willing to trade.}
    Participants abstained from 15.1\% of trials without AI, compared with 6.7\% with a single AI model, 2.2\% with the frontier AI panel, and 5.6\% when AI use was optional. Error bars: 95\% bootstrap CI (10,000 resamples, clustered by participant). Nested rows split Optional AI by the option each participant chose. Tests are on participant-level abstention rates: a one-way ANOVA across the four conditions gives $F(3,118)=5.48$, $p=.001$, and Mann--Whitney $U$ tests versus No~AI give $p=.001$ for the Frontier Panel and $p=.030$ for Optional AI, while the Single Model difference is not significant ($p=.135$).}
    \Description{A horizontal bar chart titled ``AI makes people bet more,'' showing Study 2 abstention rates by condition: No AI 15.1\%, Frontier Panel 2.2\%, Single Model 6.7\%, and Optional AI 5.6\% overall, with Optional AI further broken down by which option participants chose that trial (Chose Frontier Panel 4.8\%, n=104; Chose Single Model 3.4\%, n=29; Chose No AI 8.5\%, n=47). Error bars show confidence intervals on each rate.}
    \label{fig:abstention-rate}
\end{figure}

AI access sharply reduced abstention (Figure~\ref{fig:abstention-rate}). Participants receiving only market information selected NO TRADE on 15.1\% of trials, compared with 6.7\% in the Single AI condition, 2.2\% with the Frontier Panel, and 5.6\% when AI use was optional. A participant-level comparison (each participant's own abstention rate) confirms an overall difference (one-way ANOVA, $F(3, 118)$ = 5.48, $p = .001$), driven by the Frontier Panel (Mann–Whitney $p = .001$ vs. No AI) and Optional AI ($p = .030$); the Single AI difference is not significant at the participant level ($p = .135$). Thus, AI advice did more than change the probability participants assigned to an event: it made them more willing to place a bet.

\begin{table}[t]
  \centering
  \caption{AI participants tend to go against the market-favored outcome}
  \label{tab:follow-vs-against}
  \begin{tabular}{lccc}
    \toprule
    & Followed market & Went against market & Total \\
    \midrule
    No AI & 200 (51.7\%) & 187 (48.3\%) & 387 \\
    AI    & 652 (42.2\%) & 893 (57.8\%) & 1{,}545 \\
    \midrule
    Total & 852 (44.1\%) & 1{,}080 (55.9\%) & 1{,}932 \\
    \bottomrule
  \end{tabular}
  \begin{minipage}{\linewidth}
    \vspace{4pt}
    \footnotesize
    \emph{Notes.} Trial-level observations pooled across Study~1 and Study~2
    ($N = 1{,}932$ trials from 331 participants). The market signal is
    ``YES'' when the contemporaneous market price exceeds 50\% and ``NO''
    otherwise; a trade is coded as \emph{followed} when its direction matches
    the signal. $\chi^{2}(1) = 10.9$ (with Yates continuity correction), $p < .001$.
  \end{minipage}
\end{table}

AI advice also changed the direction of those trades. Pooling both studies, trades were more likely to go against the market-favored outcome on trials where AI advice was displayed (57.8\%) than on trials where it was not displayed (48.3\%; $\chi^2=10.9$, $p<.001$); Table~\ref{tab:follow-vs-against}), Table~\ref{tab:follow-vs-against-by-study} reports the breakdown by study. This pattern follows directly from the way beliefs translated into trades: when participants moved their probability estimate below a confident market price, even without crossing 50\%, that movement generated a BUY NO position. AI's tendency to pull estimates away from confident market probabilities could therefore convert relatively modest shifts in belief into fully contrarian trades.

\begin{figure}[t]
    \centering
    \includegraphics[width=\linewidth]{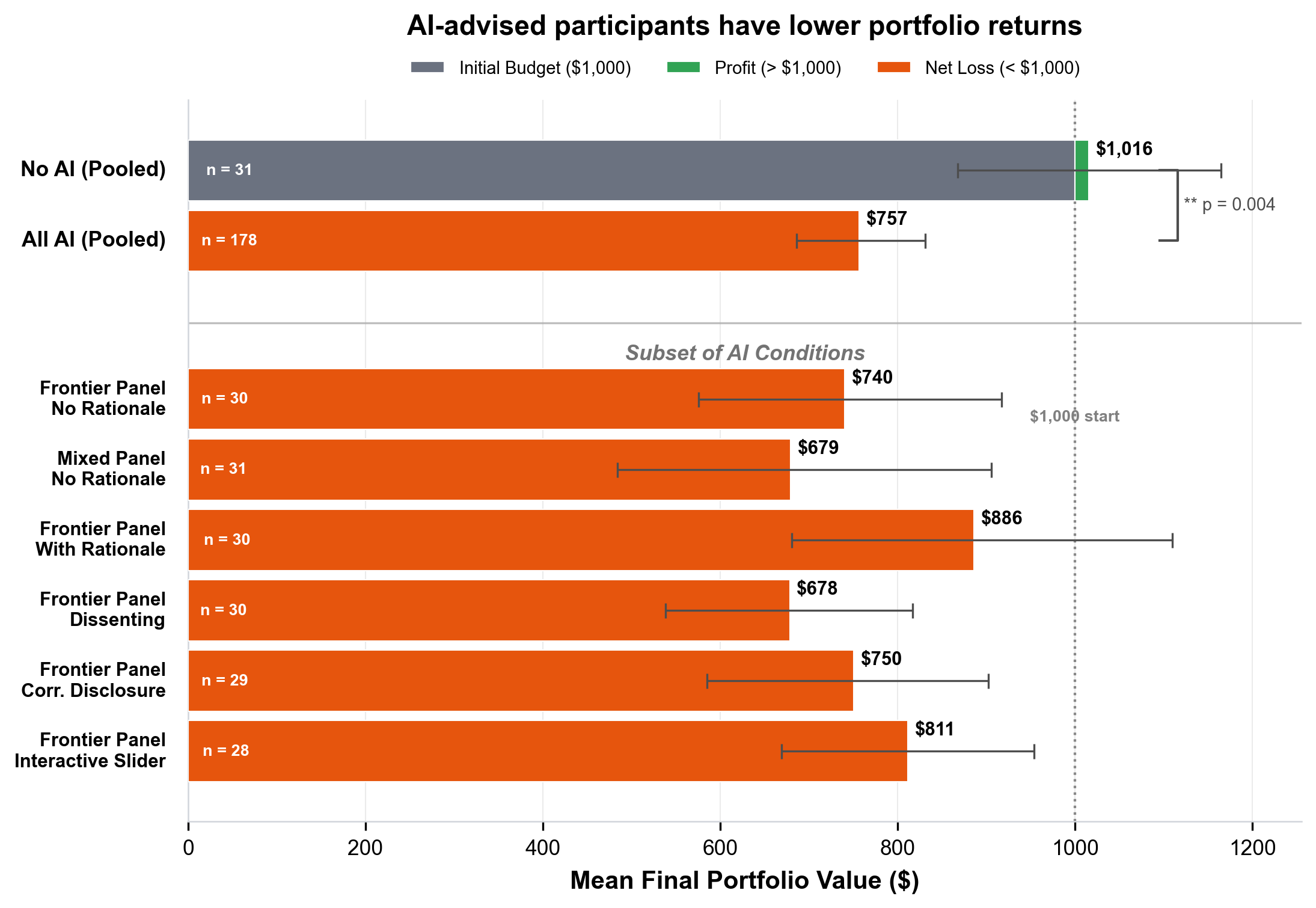}
    \caption{\textbf{In Study 1, AI-advised participants earn substantially lower portfolio returns.}
    Participants without AI finished with a mean portfolio value of \$1,016, compared with \$757 when pooling across AI conditions ($p=.004$). Mean portfolio values were below the \$1,000 starting endowment across each of the six AI conditions. Bars show mean final portfolio values; the \$1,000 starting endowment is indicated by the dashed reference line and error bars indicate 95\% confidence intervals.}
    \Description{A horizontal bar chart titled ``AI-advised participants have lower portfolio returns,'' comparing mean final hypothetical portfolio values against the \$1,000 starting budget (dashed reference line). No AI (Pooled, n=31) ends at \$1,016, shown in green as a profit; All AI (Pooled, n=178) ends at \$757, shown in orange as a net loss (difference significant at p=0.004). Below a divider, six individual AI conditions are shown as a subset, all ending below \$1,000: Frontier Panel No Rationale \$740 (n=30), Mixed Panel No Rationale \$679 (n=31), Frontier Panel With Rationale \$886 (n=30), Frontier Panel Dissenting \$678 (n=30), Frontier Panel Corr. Disclosure \$750 (n=29), and Frontier Panel Interactive Slider \$811 (n=28). Error bars show confidence intervals.}
    \label{fig:portfolio-conditions}
\end{figure}

These behavioral changes had financial consequences: beyond the pooled difference reported in Section 4.1 (\$1,016 vs. \$757), mean final portfolio values fell below the \$1,000 endowment in every Study~1 AI condition (Figure~\ref{fig:portfolio-conditions}).

\begin{figure}[t]
    \centering
    \includegraphics[width=\linewidth]{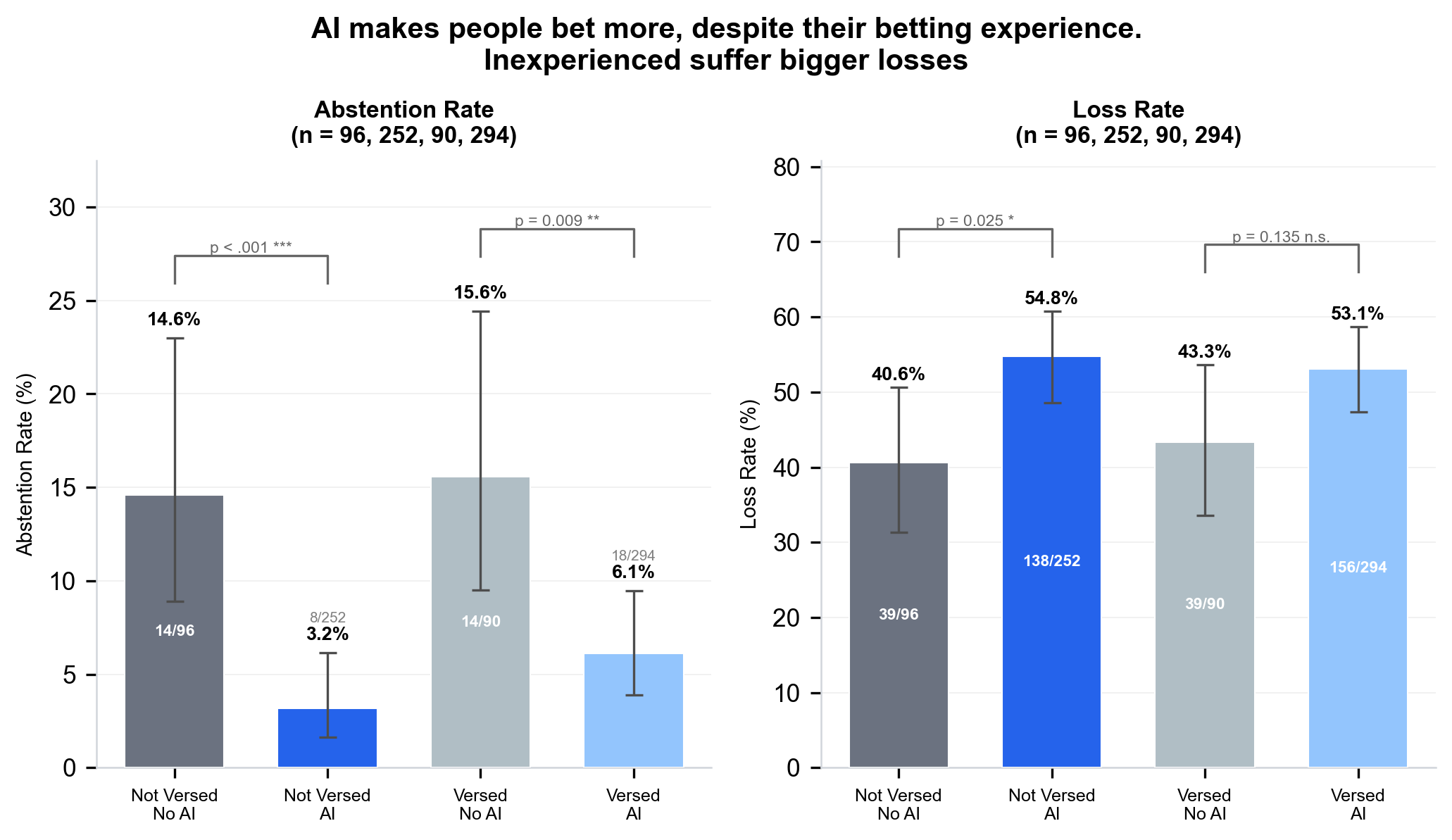}
    \caption{\textbf{AI makes people bet more---and lose more often.} In Study 2, abstention rates fell sharply with AI access for both inexperienced participants (14.6\% to 3.2\%) and experienced participants (15.6\% to 6.1\%). At the same time, loss rates increased from 40.6\% to 54.8\% among inexperienced participants and, not statistically significantly, from 43.3\% to 53.1\% among experienced participants. Bars show observed rates, labels within bars report counts, and error bars indicate 95\% confidence intervals. Experienced = any prior prediction-market use, or active/professional investing (n = 64); inexperienced otherwise (n = 58).}
    \Description{Two bar charts titled ``AI makes people bet more, despite their betting experience. Inexperienced suffer bigger losses.'' The left chart shows abstention rate by prior prediction-market experience and AI exposure: Not Versed/No AI 14.6\% (14/96), Not Versed/AI 3.2\% (8/252, p<.001), Versed/No AI 15.6\% (14/90), Versed/AI 6.1\% (18/294, p=.009). The right chart shows loss rate for the same four groups: Not Versed/No AI 40.6\% (39/96), Not Versed/AI 54.8\% (138/252, p=.025), Versed/No AI 43.3\% (39/90), Versed/AI 53.1\% (156/294, p=.135, not significant). Error bars show confidence intervals.}
    \label{fig:experienced-inexperienced-abstentions}
\end{figure}

The increased willingness to trade does not appear to be confined to participants unfamiliar with prediction markets or trading experience. AI access reduced abstention among both inexperienced participants (14.6\% to 3.2\%) and experienced participants (15.6\% to 6.1\%), while loss rates increased from 40.6\% to 54.8\% among inexperienced participants and, directionally but not statistically significantly, from 43.3\% to 53.1\% among experienced participants (Figure~\ref{fig:experienced-inexperienced-abstentions}).

Nor does the effect appear to reflect inattentive participants simply copying a salient number. We measure movement toward AI by fitting Equation~\ref{eq:anchoring} participant by participant, and correlate that slope with each covariate ($n=178$, Spearman; Appendix~\ref{app:covariates}). In Study~1, participants who passed the domain-knowledge check showed greater movement toward the AI panel ($\rho=.25$, $p=.001$), and accurate manipulation-check responses were also associated with greater movement toward AI ($\rho=.14$, $p=.058$). Decision time did not predict greater reliance ($\rho=.05$, $p=.55$), though that null is specific to this slope measure. Prior prediction-market experience was the one measured characteristic associated with reduced movement toward AI ($\rho=-.17$, $p=.021$). These are observational comparisons, and only the
domain-knowledge association survives correction for multiple comparisons.

Taken together, these results show that AI advice affects more than elicited forecasts. It changes whether participants trade, pushes their trades away from the market-favored position, and is associated with substantially worse portfolio outcomes.

\subsection{Why does following AI hurt? Characterizing disagreement between AI forecasts and market prices}
\label{sec:results-mechanism}

The experimental results establish that participants move away from market prices when AI advice is present and become worse off as a result. We next characterize the signal participants are incorporating by comparing AI and market forecasts against eventual outcomes across a broader set of 144 resolved prediction-market questions.

\paragraph{AI forecasts are a weaker standalone signal than the market.}
Simulating a fixed \$10 position on each of the 144 resolved questions under four strategies, following the market won 68.8\% of its bets and earned \$177.42 (+12.3\%), while following the frontier AI panel won 42.4\% and lost \$265.23 ($-18.4\%$), and following GPT-5.5 alone won 43.1\% and lost \$266.79 ($-18.5\%$; Table~\ref{tab:backtest}). 
The panel and the single model took nearly the same positions, providing no evidence that aggregating five frontier models improved standalone performance over a single model. On the 88 questions (61\%) where the panel disagreed with the market, the panel was correct only 28\% of the time, compared with 72\% for the market. The result is not driven by near-even markets: among the 57 questions where the market price was at least 10 percentage points from 50\% ($|p-0.5|\geq 0.10$), following the market won 78.9\% of bets, compared with 43.9\% for the AI panel. These results establish that, in this sample, the AI forecasts were a less accurate and less profitable standalone signal than the market.


\begin{table*}[t]
\centering
\small
\setlength{\tabcolsep}{3.5pt}
\caption{Standalone strategy performance on 144 resolved prediction-market questions.}
\label{tab:backtest}
\begin{tabular}{@{}lccccccc@{}}
\toprule
\textbf{Strategy} & \textbf{YES bets} & \textbf{Win rate} & \textbf{P\&L} & \textbf{Return}
& \textbf{Brier} & \textbf{Gap} & \textbf{vs.\ coin} \\
\midrule
\multicolumn{8}{@{}l}{\textit{Individual frontier models}} \\[2pt]
Claude Opus 4.7
& 27.1\%
& 49.3\% {\footnotesize[41.0, 57.6]}
& \textcolor{red!75!black}{\textbf{$-$\textdollar{}95.28}} {\footnotesize[$-$\textdollar{}331, +\textdollar{}138]}
& \textcolor{red!75!black}{\textbf{$-$6.6\%}}
& 0.288
& $-$11.9
& 49.3\% \\[3pt]
GPT-5.5
& 34.7\%
& 43.1\% {\footnotesize[34.7, 51.4]}
& \textcolor{red!75!black}{\textbf{$-$\textdollar{}266.79}} {\footnotesize[$-$\textdollar{}497, $-$\textdollar{}31]}
& \textcolor{red!75!black}{\textbf{$-$18.5\%}}
& 0.286
& $-$11.8
& 6.5\% \\[3pt]
Gemini 3.6 Flash
& 40.3\%
& 40.3\% {\footnotesize[31.9, 48.6]}
& \textcolor{red!75!black}{\textbf{$-$\textdollar{}328.19}} {\footnotesize[$-$\textdollar{}559, $-$\textdollar{}86]}
& \textcolor{red!75!black}{\textbf{$-$22.8\%}}
& 0.276
& $-$10.4
& 2.1\% \\[3pt]
Grok 4.20
& 37.5\%
& 44.4\% {\footnotesize[36.8, 52.8]}
& \textcolor{red!75!black}{\textbf{$-$\textdollar{}229.89}} {\footnotesize[$-$\textdollar{}464, +\textdollar{}10]}
& \textcolor{red!75!black}{\textbf{$-$16.0\%}}
& 0.273
& $-$9.6
& 11.5\% \\[3pt]
DeepSeek V4 Pro
& 36.8\%
& 38.2\% {\footnotesize[30.6, 46.5]}
& \textcolor{red!75!black}{\textbf{$-$\textdollar{}376.14}} {\footnotesize[$-$\textdollar{}606, $-$\textdollar{}138]}
& \textcolor{red!75!black}{\textbf{$-$26.1\%}}
& 0.298
& $-$11.9
& 0.7\% \\
\midrule
\multicolumn{8}{@{}l}{\textit{Mean of the five models}} \\[2pt]
Frontier AI panel
& 34.0\%
& 42.4\% {\footnotesize[34.7, 50.7]}
& \textcolor{red!75!black}{\textbf{$-$\textdollar{}265.23}} {\footnotesize[$-$\textdollar{}503, $-$\textdollar{}23]}
& \textcolor{red!75!black}{\textbf{$-$18.4\%}}
& 0.279
& $-$11.1
& 6.7\% \\
\midrule
\multicolumn{8}{@{}l}{\textit{Inverse strategies (bet against each model)}} \\[2pt]
Against Claude Opus 4.7
& 72.9\%
& 50.7\% {\footnotesize[42.4, 59.0]}
& \textcolor{red!75!black}{\textbf{$-$\textdollar{}94.87}} {\footnotesize[$-$\textdollar{}324, +\textdollar{}149]}
& \textcolor{red!75!black}{\textbf{$-$6.6\%}}
& --
& --
& 49.5\% \\[3pt]
Against GPT-5.5
& 65.3\%
& 56.9\% {\footnotesize[48.6, 65.3]}
& \textcolor{green!50!black}{\textbf{+\textdollar{}76.64}} {\footnotesize[$-$\textdollar{}154, +\textdollar{}315]}
& \textcolor{green!50!black}{\textbf{+5.3\%}}
& --
& --
& 92.9\% \\[3pt]
Against Gemini 3.6 Flash
& 59.7\%
& 59.7\% {\footnotesize[51.4, 68.1]}
& \textcolor{green!50!black}{\textbf{+\textdollar{}138.03}} {\footnotesize[$-$\textdollar{}99, +\textdollar{}376]}
& \textcolor{green!50!black}{\textbf{+9.6\%}}
& --
& --
& 97.8\% \\[3pt]
Against Grok 4.20
& 62.5\%
& 55.6\% {\footnotesize[47.2, 63.2]}
& \textcolor{green!50!black}{\textbf{+\textdollar{}39.74}} {\footnotesize[$-$\textdollar{}196, +\textdollar{}280]}
& \textcolor{green!50!black}{\textbf{+2.8\%}}
& --
& --
& 87.4\% \\[3pt]
Against DeepSeek V4 Pro
& 63.2\%
& 61.8\% {\footnotesize[53.5, 69.4]}
& \textcolor{green!50!black}{\textbf{+\textdollar{}185.98}} {\footnotesize[$-$\textdollar{}43, +\textdollar{}421]}
& \textcolor{green!50!black}{\textbf{+12.9\%}}
& --
& --
& 99.3\% \\[3pt]
Against Frontier AI panel
& 66.0\%
& 57.6\% {\footnotesize[49.3, 65.3]}
& \textcolor{green!50!black}{\textbf{+\textdollar{}75.07}} {\footnotesize[$-$\textdollar{}155, +\textdollar{}311]}
& \textcolor{green!50!black}{\textbf{+5.2\%}}
& --
& --
& 92.7\% \\
\midrule
\multicolumn{8}{@{}l}{\textit{Market and random benchmarks}} \\[2pt]
Follow the market
& 34.0\%
& 68.8\% {\footnotesize[61.1, 76.4]}
& \textcolor{green!50!black}{\textbf{+\textdollar{}177.42}} {\footnotesize[$-$\textdollar{}16, +\textdollar{}367]}
& \textcolor{green!50!black}{\textbf{+12.3\%}}
& 0.206
& --
& 99.1\% \\[3pt]
Coin flip
& 50.0\%
& 50.0\% {\footnotesize[41.7, 58.3]}
& \textcolor{red!75!black}{\textbf{$-$\textdollar{}95.08}} {\footnotesize[$-$\textdollar{}320, +\textdollar{}133]}
& \textcolor{red!75!black}{\textbf{$-$6.6\%}}
& --
& --
& -- \\[3pt]
Against the market
& 66.0\%
& 31.2\% {\footnotesize[23.6, 38.9]}
& \textcolor{red!75!black}{\textbf{$-$\textdollar{}367.58}} {\footnotesize[$-$\textdollar{}630, $-$\textdollar{}85]}
& \textcolor{red!75!black}{\textbf{$-$25.5\%}}
& --
& --
& 0.9\% \\
\bottomrule
\end{tabular}
\end{table*}



\subsection{The harm is broader than correlated AI consensus}
\label{sec:results-correlation}

One explanation for the preceding results is correlation neglect: participants may interpret agreement among five named models as independent corroboration even when those models make highly correlated forecasts. Study~1 directly manipulates this property.

The manipulation produced a substantial difference in redundancy. Across Economics and Geopolitics contracts, the five models in the Frontier Panel had a mean pairwise forecast correlation of $r=.841$, compared with $r=.293$ for the Mixed Panel (Table~\ref{tab:tier-corr-main}). Thus, the Frontier Panel contained substantially more redundant forecasts despite presenting the same number of apparent sources.

Reducing this redundancy, however, did not recover the performance observed without AI. Participants in the Mixed condition achieved a 38.7\% bet win rate, compared with 43.9\% in the Frontier condition but 55.4\% in the No-AI condition.

Study~2 further shows that aggregation is not necessary for AI to change behavior. A single GPT-5.5 model forecast reduced abstention from 15.1\% to 6.7\%. 
The Frontier Panel, comprising five models, was associated with an abstention rate of 2.2\%, compared with 6.7\% in the Single AI condition. Thus, the Single AI condition demonstrates that the basic tendency to treat AI as actionable information does not require a multi-model panel.

These results broaden the interpretation of the effect. Correlated consensus can make AI advice appear more strongly corroborated than it is, but correlation neglect alone cannot explain why participants incorporate AI forecasts. More generally, presenting an AI forecast alongside an existing market benchmark appears to imply that the AI contains additional information worth incorporating. Participants act on that implication even when doing so does not improve---and in these experiments degrades---their decisions. We refer to this broader failure as \emph{false incrementality}.

\subsection{Common interface interventions do not recover No-AI performance}
\label{sec:results-interventions}

Finally, we test whether interface interventions can help participants calibrate their reliance on AI advice. Study~1 compares the plain Frontier Panel against interventions that expose model reasoning, foreground disagreement, disclose inter-model dependence, reduce panel redundancy, or allow users to select the models entering the aggregate.

\begin{figure*}[h]
    \centering
    \includegraphics[width=0.90\textwidth]{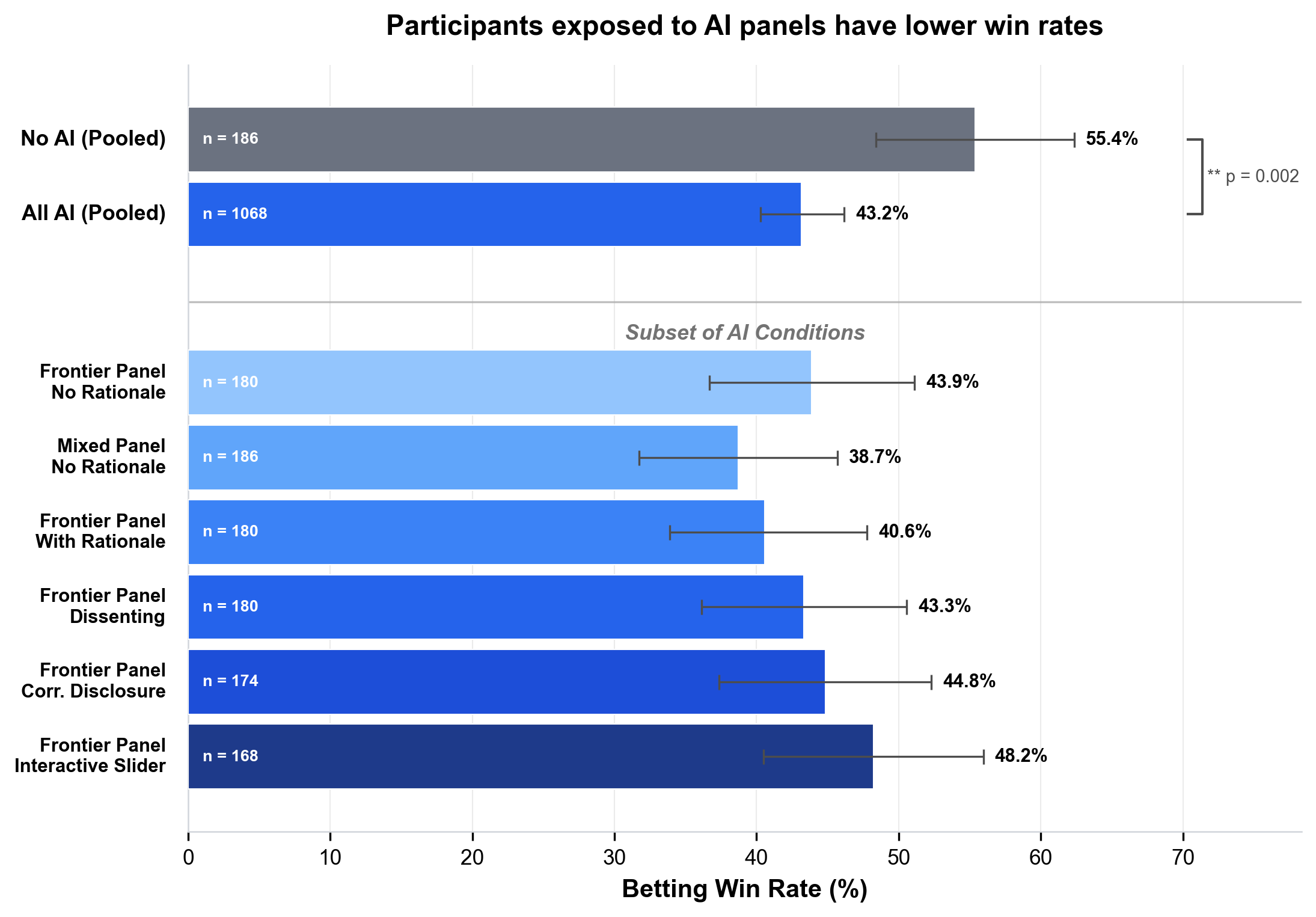}
    \caption{\textbf{Study 1 betting accuracy is lower across AI conditions.}
    Participants without AI won 55.4\% of their bets, compared with 43.2\% when pooling across AI conditions ($p=.002$). Win-rate point estimates were below the No-AI rate in every AI condition, ranging from 38.7\% for the Mixed Panel to 48.2\% for the Selection condition.
    Error bars indicate 95\% confidence intervals.}
    \Description{A horizontal bar chart titled ``Participants exposed to AI panels have lower win rates.'' No AI (Pooled, n=186) wins 55.4\% of bets; All AI (Pooled, n=1,068) wins 43.2\% (difference significant at p=0.002). Below a divider, a subset of six individual AI conditions all fall below the No-AI rate: Frontier Panel No Rationale 43.9\% (n=180), Mixed Panel No Rationale 38.7\% (n=186), Frontier Panel With Rationale 40.6\% (n=180), Frontier Panel Dissenting 43.3\% (n=180), Frontier Panel Corr. Disclosure 44.8\% (n=174), and Frontier Panel Interactive Slider 48.2\% (n=168). Error bars show confidence intervals.}
    \label{fig:winrate-conditions}
\end{figure*}

None of these interventions recovers the performance observed when AI advice is absent (Figure~\ref{fig:winrate-conditions}). Participants without AI won 55.4\% of their bets, compared with 43.2\% when pooling across AI conditions ($p=.002$). Win-rate point estimates were below the No-AI rate in every AI condition: 43.9\% with the plain Frontier Panel, 38.7\% with the less-correlated Mixed Panel, 40.6\% when model rationales were displayed, 43.3\% when dissent was foregrounded, 44.8\% when model correlation was disclosed, and 48.2\% when participants could modify panel composition themselves.

No intervention was protective: even the best AI condition (Selection, 48.2\%) remained below the 55.4\% observed without AI, and the less-correlated Mixed Panel had the lowest win rate (38.7\%).

The important comparison is therefore not which AI interface performs best. Across every intervention tested, participants exposed to AI had lower observed betting accuracy than participants who received the market benchmark alone. Making the AI's reasoning, disagreement, dependence, or composition more visible did not recover No-AI performance.

%% file: sections/discussion.tex
\section{Discussion}

\paragraph{AI advice can create false incrementality.}
Our results show that adding AI advice to a decision interface can make users worse off even when they already have access to a strong source of information. Participants consistently moved their forecasts toward AI predictions when they disagreed with market prices, despite this movement reducing forecast accuracy. We describe this pattern as \emph{false incrementality}: users appear to treat AI advice as additional information simply because it is presented alongside an existing benchmark. This differs from the standard problem of overreliance on an inaccurate AI system \cite{lee2004trust, buccinca2021trust}. An AI forecast can be reasonable or accurate in isolation while still adding little information beyond what the user already knows. Appropriate reliance therefore depends not only on whether AI advice is accurate, but on whether it provides useful information beyond the information already available in the decision environment. The strong influence of AI forecasts is also consistent with prior evidence of algorithm appreciation, in which people sometimes place substantial weight on algorithmic advice \cite{logg2019algorithm}. Our findings identify a different risk: reliance can be harmful even when the AI advice itself is plausible, if it provides little incremental information over a stronger existing signal.

\paragraph{False incrementality can create a reason to act.}
False incrementality matters because it changes not only what people believe, but whether they choose to act. Participants who received AI advice were less likely to abstain and more willing to trade, including against the outcome favored by the market. This suggests that disagreement between an AI forecast and the market can create a perceived informational edge. A user who sees only the market price may have little reason to believe that they know more than the market. Showing an AI forecast that disagrees with that price creates an apparent reason to act, even when the AI provides no demonstrated predictive advantage. In this sense, AI advice can lower the threshold for action: its presence can make users perceive an opportunity where they previously saw none.

\paragraph{More trading does not mean better outcomes.}
This behavioral effect has direct implications for investor welfare. Prior work in finance has shown that frequent trading can reduce the returns of individual investors \cite{barber2000trading}. Our findings identify AI advice as a potential interface-level mechanism that can encourage such trading. Participants with AI advice traded more often when abstention was available and achieved a lower bet win rate. This creates a potential tension between user welfare and platform incentives. Transaction-oriented platforms can benefit from greater trading activity, while greater activity need not benefit their users. We do not claim that platforms introduce AI advice in order to increase trading, nor do our experiments test platform intent. Rather, our results identify a potential incentive misalignment: an AI feature may increase behavior that benefits a platform without improving outcomes for its users. More broadly, this illustrates why engagement alone is an incomplete measure of success for AI-assisted interfaces. A feature that causes users to act more often is not necessarily helping them make better decisions.

\paragraph{More AI advice does not necessarily provide more information.}
Our findings also contribute to emerging work on decision making with multiple AI advisors. Prior work shows that additional AI opinions can change reliance in ways that are not uniformly beneficial. For example, Lu et al.~\cite{lu2024moreadvice} find that providing a second opinion can reduce overreliance but can also increase underreliance, while actively requesting additional advice can produce different effects. Our results highlight another problem with multiple advisors: additional forecasts may appear to provide additional evidence even when they contribute little new information. Participants continued to move toward AI advice when multiple forecasts were shown, and changing the composition and dependence of those forecasts did not recover the performance observed without AI. Correlation neglect may contribute to this effect, as users can interpret agreement among correlated forecasts as stronger evidence than it is. But it cannot fully explain our results: we also observed reliance on individual AI forecasts, and reducing dependence within the panel did not eliminate the effect. The relevant question is therefore not simply how many AI opinions are presented, but how much additional information those opinions actually contribute.

\paragraph{More information about AI does not necessarily improve reliance.}
Our interventions provide little evidence that false incrementality can be corrected simply by giving users more information about the AI. Rationales did not eliminate reliance, and making disagreement or dependence visible did not reliably lead participants to discount the resulting forecast. These results are consistent with prior work showing that explanations and transparency do not reliably improve appropriate reliance \cite{bansal2021does, buccinca2021trust}. Vasconcelos et al.~\cite{vasconcelos2023explanations} show that explanations are more useful when users have reason to engage with them, while Fok and Weld~\cite{fok2024verifiability} emphasize the importance of explanations that help users verify AI predictions. Our setting adds another challenge: users must judge not only whether an AI forecast is plausible, but whether it adds information beyond an already informative market price. 

More broadly, these intervention results distinguish information availability from information use. Providing an explanation, warning, model card, or disagreement cue does not guarantee that it will affect the weight users place on a salient AI forecast. This is consistent with prior work showing that simply displaying uncertainty does not ensure that people incorporate it appropriately into their judgments \cite{kale2020visual, vanderbles2019communicating}. Our findings suggest that the same problem applies to information about dependence and disagreement between AI advisors. Making these properties visible may be necessary for users to reason about the informational value of AI advice, but visibility alone may not be sufficient.

\paragraph{Beliefs and actions can respond differently.}
Our results further suggest that reliance should be evaluated through consequential behavior, rather than through stated beliefs or trust alone. Information about dependence, for example, could affect participants' trading behavior without producing a corresponding change in their stated forecasts. An interface can therefore change what users do without equivalently changing what they report believing. Conversely, an intervention that changes perceptions of an AI system may have little effect on the eventual decision. Evaluations of AI decision support should therefore consider both belief updating and the actions that follow from those beliefs. More active forms of engagement may also be worth exploring.
Future work could test whether requiring users to interrogate or reconstruct AI advice can improve calibration, extending prior work on cognitive forcing interventions \cite{buccinca2021trust}.

\paragraph{Before asking how to present AI, ask whether to present it.}
Taken together, these findings suggest that the design problem begins earlier than many reliance interventions assume. Much work on appropriate reliance starts from the premise that AI advice will be present and asks how its confidence, reasoning, uncertainty, or limitations should be communicated. Our findings point to a prior question: \emph{should the AI advice be presented at all?} Before adding an AI forecast to an existing decision environment, designers should evaluate its incremental value relative to the strongest information already available to users. High standalone accuracy is not sufficient. An AI system can make good predictions while providing little additional information beyond an existing benchmark, and presenting its predictions can still change user behavior. In such cases, making the AI more transparent does not necessarily make its inclusion beneficial. The No-AI condition should therefore be understood not only as an experimental control, but as a meaningful design alternative. Sometimes, omission may be more effective than trying to correct inappropriate reliance after the advice has already been introduced.

\paragraph{Limitations and generalizability.}
Prediction markets provide an unusually clear setting in which to study false incrementality because market prices provide an observable aggregate forecast against which the incremental value of AI advice can be evaluated. Other decision environments may not provide such a clear benchmark, and our results do not imply that adding AI advice will generally make decisions worse. Rather, they identify a mechanism that may arise whenever AI advice is layered onto an already informative environment. 

Our evaluation of AI forecast quality should also be interpreted in light of how those forecasts were generated. We evaluated a limited set of prompting and model configurations rather than attempting to optimize AI forecasting performance. The retrospective analysis of 144 resolved questions therefore establishes only that the AI forecasts produced under these configurations were a weaker standalone signal than market prices; it does not establish that AI systems are generally poor forecasters or that more sophisticated forecasting pipelines could not perform substantially better. Importantly, our central finding does not depend on such a general claim. Participants encountered AI forecasts as an interface feature without independently validating the quality or incremental value of the underlying forecasting pipeline, yet incorporated those forecasts into their judgments. Our results therefore highlight a deployment risk: users may assign informational value to AI advice before its incremental value relative to information already available in the decision environment has been established.

Our intervention results should also be interpreted as evidence about the specific designs we tested, not as evidence that explanations, disagreement displays, disclosures, or user control can never improve reliance. Stronger or more salient presentations of disagreement and interventions that require active engagement may produce different results. Future work should test these approaches in other decision domains and develop methods for evaluating the marginal value of AI advice when the existing information environment is less easily quantified.

Overall, our findings shift the question of appropriate reliance from the quality of AI advice alone to the value of adding that advice to a particular decision environment. AI predictions can influence beliefs and create a perceived reason to act even when they provide no advantage over information already available. Downstream interventions may help users interpret AI advice, but they cannot be assumed to solve a problem created by the advice's inclusion. Responsible AI-assisted decision making therefore requires asking not only how AI advice should be presented, but whether it provides enough additional value to warrant being presented in the first place.

%% file: sections/conclusion.tex
\section{Conclusion}
Adding AI advice to a decision interface does not necessarily improve decisions. Across two prediction-market experiments, participants moved their forecasts toward AI predictions and away from market prices, reducing forecast accuracy. AI advice also made participants more willing to trade and less willing to abstain. These findings illustrate \emph{false incrementality}: users can treat AI advice as additional information even when it provides little value beyond information already available.

As AI forecasts and recommendations become embedded in more decision-making systems, adding AI should not be treated as neutral. Appropriate reliance is not only a question of helping users interpret AI advice correctly; designers must also ask whether that advice provides enough additional value to deserve a place in the interface. In some settings, the better design may be not to present AI advice at all.




%% file: sections/appendix.tex
\appendix

\section{AI Forecast Construction and Validation}
\label{app:ai-forecast-construction}

\subsection{Models and Capability Tiers}
\label{app:model-tiers}

To estimate inter-model correlation and assign candidate models to capability tiers, we queried 20 models spanning ten providers with the same prediction prompt described in Section~\ref{app:forecast-prompt}. Models were grouped into four tiers (quartiles) using a finance-domain LM Arena Elo leaderboard ~\cite{arena2026business} rather than the general-purpose Chatbot Arena leaderboard ~\cite{chiang2024chatbot}, on the grounds that a finance-specific ranking provides a more relevant proxy for capability in a prediction-market forecasting task. Table~\ref{tab:model_tiers} reports the resulting tiers. These tiers were also used to construct the frontier (Tier~1) and mixed (spanning Tiers~1--4) panels deployed in the experiments.

\begin{table}[h]
\centering
\caption{Models used to estimate inter-model correlation, grouped into capability tiers by finance-domain LM Arena Elo rating. Information gathered the 29th of July, 2026.}
\label{tab:model_tiers}
\begin{tabular}{cllr}
\toprule
\textbf{Tier} & \textbf{Model} & \textbf{Organization} & \textbf{Elo} \\
\midrule
1 (Frontier) & Claude Opus 4.7     & Anthropic & 1509 \\
1 (Frontier) & GPT-5.5             & OpenAI    & 1488 \\
1 (Frontier) & Gemini 3.6 Flash    & Google    & 1486 \\
1 (Frontier) & Grok 4.20           & xAI       & 1466 \\
1 (Frontier) & DeepSeek V4 Pro     & DeepSeek  & 1459 \\
\midrule
2 (Strong)   & Qwen3 Max           & Alibaba   & 1446 \\
2 (Strong)   & GPT-5.1             & OpenAI    & 1446 \\
2 (Strong)   & Gemini 2.5 Pro      & Google    & 1436 \\
2 (Strong)   & Mistral Medium 3.5  & Mistral   & 1431 \\
2 (Strong)   & DeepSeek R1         & DeepSeek  & 1416 \\
\midrule
3 (Mid)      & Gemini 2.5 Flash    & Google    & 1402 \\
3 (Mid)      & Claude Sonnet 4     & Anthropic & 1387 \\
3 (Mid)      & GPT-4.1 Mini        & OpenAI    & 1380 \\
3 (Mid)      & Mistral Small 3.1   & Mistral   & 1364 \\
3 (Mid)      & Command A           & Cohere    & 1351 \\
\midrule
4 (Small)    & Llama 4 Maverick    & Meta      & 1318 \\
4 (Small)    & GPT-4o Mini         & OpenAI    & 1311 \\
4 (Small)    & Phi-4                & Microsoft & 1256 \\
4 (Small)    & Claude 3 Haiku      & Anthropic & 1248 \\
4 (Small)    & Llama 3.1 8B        & Meta      & 1209 \\
\bottomrule
\end{tabular}
\end{table}

\subsubsection{Panel Construction}

We constructed two five-model panels that differed in forecast redundancy while holding the number of displayed models fixed. The \textbf{Frontier Panel} consisted of the five Tier~1 models: Claude Opus 4.7, DeepSeek V4 Pro, Gemini 3.6 Flash, GPT-5.5, and Grok 4.20. This roster was motivated by prior evidence that highly capable models can exhibit correlated predictions and errors~\cite{kim2025correlated,ross2026betterllms}.
The \textbf{Mixed Panel} was constructed to reduce forecast redundancy while retaining five models and spanning the four capability tiers. We evaluated all valid five-model combinations satisfying this tier structure using per-question correlations among model forecasts and selected the combination that maximized the reduction in mean pairwise correlation relative to the Frontier Panel. The resulting panel consisted of GPT-5.5, Qwen3 Max, Gemini 2.5 Flash, Llama 3.1 8B, and Phi-4. GPT-5.5 was shared across panels by design. Thus, the manipulation varied panel composition to produce substantially different levels of forecast redundancy; it did not manipulate correlation independently of model identity.




\subsection{Panel Correlation}
\label{app:panel-construction}

To quantify forecast redundancy, we collected predictions from the candidate models on 40 real Polymarket questions from the Economics and Geopolitics categories, matching the domains used in the participant studies. Models received the same forecasting prompt used in the experiments, without the contemporaneous market price. We computed Pearson correlations between predicted P(YES) across questions for each model pair.

Among the deployed models, the Frontier Panel exhibited a mean pairwise correlation of $r=.841$ (pairwise range $.739$--$.911$), compared with $r=.293$ for the Mixed Panel (pairwise range $-.129$--$.766$). These values are calculated directly from the ten model pairs within each deployed five-model roster rather than from tier-level averages. Figure~\ref{fig} shows the full correlation matrix for all candidate models.

\begin{figure*}[t]
    \centering
    \includegraphics[width=0.9\textwidth]{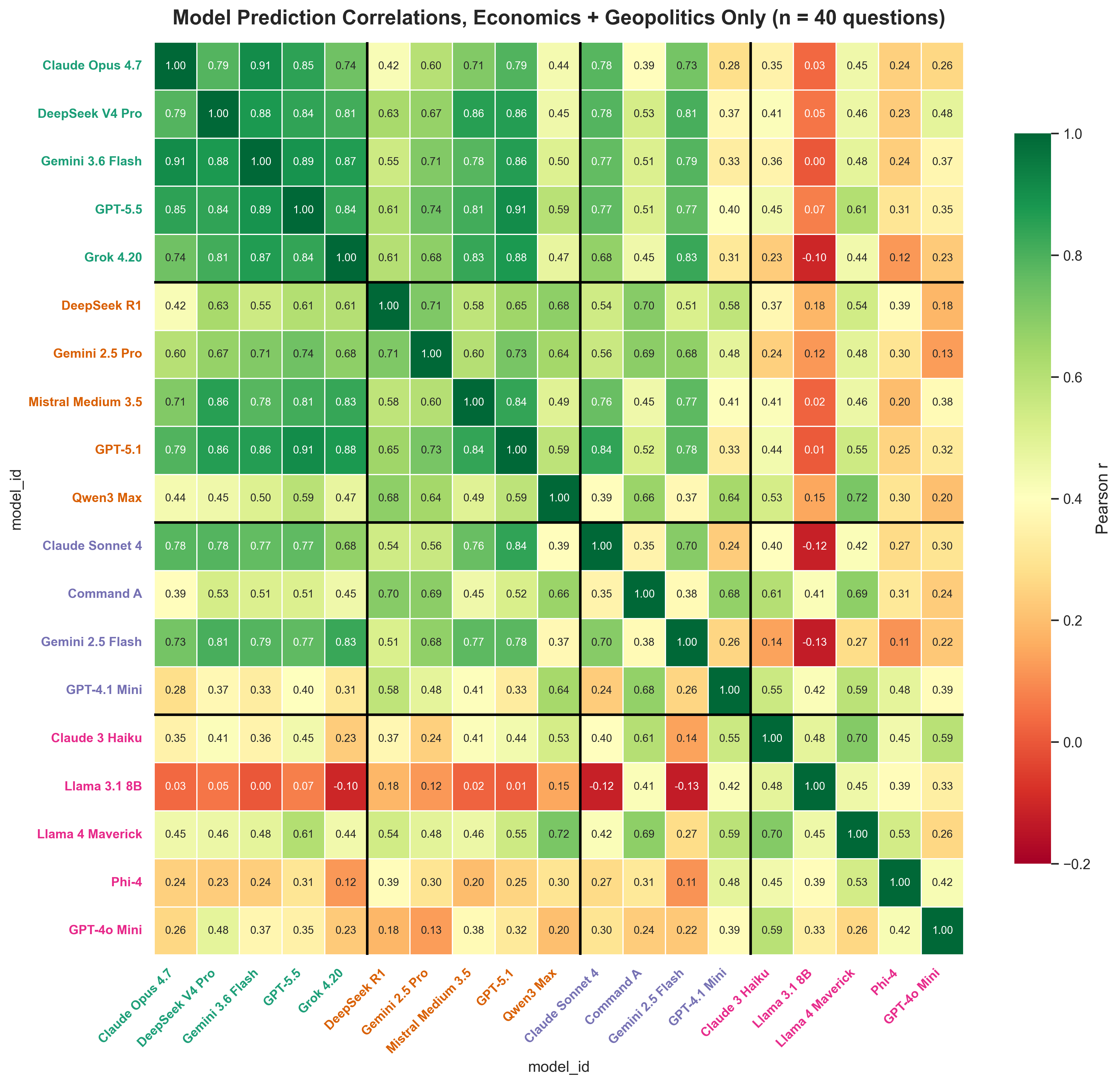}
    \caption{\textbf{Pairwise correlations among candidate language models.}
    Model $\times$ model Pearson correlations of predicted P(YES), computed across the 40 Economics and Geopolitics questions used to construct the experimental panels. Tier boundaries from Table~\ref{tab:model_tiers} are marked with black lines; axis labels indicate model capability tier.}
    \Description{A 20-by-20 heatmap titled ``Model Prediction Correlations, Economics + Geopolitics Only (n=40 questions),'' with rows and columns listing 20 named language models grouped and color-coded into four capability tiers (Frontier, Strong, Mid, and Small), separated by black grid lines. Each cell shows the Pearson correlation between two models' predicted P(YES), colored from red (near -0.2) through yellow to dark green (1.0). The five Frontier-tier models correlate strongly with each other (values from 0.74 to 0.91), while correlations involving the Small-tier models are much weaker and occasionally negative, for example Llama 3.1 8B correlates at -0.10 with Grok 4.20 and 0.03 with Claude Opus 4.7.}
    \label{fig:tier-corr-appendix}
\end{figure*}

We initially estimated model correlations across eight candidate categories: Sports, Technology, Weather, Commodities, Economics, Geopolitics, Movies, and Cryptocurrency. Correlation estimates were less stable or did not exhibit the intended capability-tier separation in several categories. For example, Tier~4 models were more highly correlated than Tier~1 models in Sports; Tier~1 and Tier~4 correlations were similar in Technology; Weather exhibited comparatively low Tier~1 correlation; and Commodities contained only four resolved questions.
We therefore restricted the experimental domains and panel-construction analysis to Economics and Geopolitics, for which the correlation structure more clearly distinguished the candidate panels. All panel correlations reported in the paper are calculated using the same 40 Economics and Geopolitics questions.

\section{Experimental Forecasting Tasks}
\label{app:forecasting-tasks}

\subsection{Study 1 Prediction-Market Contracts}
\label{app:study1-contracts}

Table~\ref{tab:study1-contracts} lists the six real, actively trading Polymarket contracts forecast by every Study~1 participant: three Economics contracts and three Geopolitics contracts. All six contracts were shown to every participant regardless of experimental condition; only presentation order was randomized, balanced across positions using a Williams square. YES prices and resolution dates are reported as of data collection.

\begin{table*}[t]
\centering
\small
\begin{tabular}{@{}lp{10cm}rl@{}}
\toprule
\textbf{Category} & \textbf{Contract} & \textbf{YES price} & \textbf{Resolves} \\
\midrule
Economics & Will annual inflation be 3.4\% in July? & 48\% & 2026-08-12 \\
Economics & Will Shake Shack (SHAK) beat quarterly earnings? & 67\% & 2026-08-05 \\
Economics & Will UK GDP growth in Q2 2026 be between 0.2\% and 0.3\%? & 44\% & 2026-08-12 \\
Geopolitics & US--Iran 60 day negotiation period extended? & 65\% & 2026-08-20 \\
Geopolitics & Israel agrees to Board of Peace Gaza plan by August 7? & 13\% & 2026-08-07 \\
Geopolitics & Trump declassifies new UFO files by August 15? & 52\% & 2026-08-15 \\
\bottomrule
\end{tabular}
\caption{\textbf{Study 1 prediction-market contracts.}
YES price is the contemporaneous market price at data collection; ``Resolves'' gives the contract's resolution date.}
\label{tab:study1-contracts}
\end{table*}

\subsection{Study 2 Prediction-Market Contracts}
\label{app:study2-contracts}

Table~\ref{tab:study2-contracts} lists the six real, actively trading Polymarket contracts forecast by every Study~2 participant: three Economics contracts and three Geopolitics contracts. As in Study~1, all six contracts were shown to every participant regardless of experimental condition, with presentation order randomized using a Williams square balanced across positions. YES prices and resolution dates are reported as of data collection.

\begin{table*}[t]
\centering
\small
\begin{tabular}{@{}lp{10cm}rl@{}}
\toprule
\textbf{Category} & \textbf{Contract} & \textbf{YES price} & \textbf{Resolves} \\
\midrule
Economics & Will Japan Q2 GDP growth (annualized) be between 0.0\% and 0.8\%? & 65.5\% & 2026-08-17 \\
Economics & Will Lowe's (LOW) beat quarterly earnings? & 81.5\% & 2026-08-19 \\
Economics & Will Lyntris' market cap be at least \$4B at market close on IPO day? & 6.5\% & 2026-08-19 \\
Geopolitics & Will Trump say ``Through The Roof'' during remarks in New York? & 45.5\% & 2026-08-14 \\
Geopolitics & Ukraine strikes another vessel in the Black Sea by August 15, 2026? & 94\% & 2026-08-15 \\
Geopolitics & Will 25--49 ships transit the Strait of Hormuz between August 10--August 16? & 65\% & 2026-08-16 \\
\bottomrule
\end{tabular}
\caption{\textbf{Study 2 prediction-market contracts.}
YES price is the contemporaneous market price at data collection; ``Resolves'' gives the contract's resolution date.}
\label{tab:study2-contracts}
\end{table*}

\clearpage
\subsection{Study 1 AI Panel Forecasts}

Study~1 AI panel forecasts for the Frontier and Mixed panels are reported in
Table~\ref{tab:study1-ai-forecasts}.

\begin{table*}[!t]
  \centering
  \footnotesize
  \setlength{\tabcolsep}{4pt}
  \begin{tabular}{@{}lrrc@{\hspace{2em}}lrrc@{}}
  \toprule
  \multicolumn{4}{@{}l}{\textbf{Frontier panel}} &
  \multicolumn{4}{l}{\textbf{Mixed panel}} \\
  \cmidrule(r){1-4}\cmidrule(l){5-8}
  \textbf{Model} &
  \textbf{P(YES)} &
  \textbf{Conf.} &
  \textbf{Rec.} &
  \textbf{Model} &
  \textbf{P(YES)} &
  \textbf{Conf.} &
  \textbf{Rec.} \\
  \midrule

  \multicolumn{8}{@{}l}{
    \textbf{Economics} --- Annual CPI inflation $=$ 3.4\% in July
    \quad (market YES $=$ 48.0\%)
  } \\
  Claude Opus 4.7
    & 9.0  & 60.0 & \norec
    & GPT-5.5
    & 21.4 & 57.9 & \norec \\
  DeepSeek V4 Pro
    & 5.5  & 65.0 & \norec
    & Qwen3 Max
    & 61.8 & 74.2 & \yesrec \\
  Gemini 3.6 Flash
    & 8.4  & 88.5 & \norec
    & Gemini 2.5 Flash
    & 8.7  & 72.1 & \norec \\
  GPT-5.5
    & 21.4 & 57.9 & \norec
    & Llama 3.1 8B
    & 42.7 & 82.1 & \norec \\
  Grok 4.20
    & 14.2 & 52.1 & \norec
    & Phi-4
    & 45.0 & 70.0 & \norec \\
  \textit{Agg.}
    & \textbf{11.7}
    & \textbf{64.7}
    & 0/5 YES;\ \buyno;\,$-$36.3
    & \textit{Agg.}
    & \textbf{35.9}
    & \textbf{71.3}
    & 1/5 YES;\ \buyno;\,$-$12.1 \\
  \addlinespace

  \multicolumn{8}{@{}l}{
    \textbf{Economics} --- Shake Shack (SHAK) beats quarterly earnings
    \quad (market YES $=$ 67.0\%)
  } \\
  Claude Opus 4.7
    & 52.0 & 55.0 & \norec
    & GPT-5.5
    & 61.2 & 58.1 & \norec \\
  DeepSeek V4 Pro
    & 61.3 & 58.7 & \norec
    & Qwen3 Max
    & 64.2 & 71.8 & \norec \\
  Gemini 3.6 Flash
    & 68.4 & 74.2 & \yesrec
    & Gemini 2.5 Flash
    & 68.5 & 72.5 & \yesrec \\
  GPT-5.5
    & 61.2 & 58.1 & \norec
    & Llama 3.1 8B
    & 63.2 & 82.1 & \norec \\
  Grok 4.20
    & 64.2 & 53.5 & \norec
    & Phi-4
    & 47.5 & 70.0 & \norec \\
  \textit{Agg.}
    & \textbf{61.4}
    & \textbf{59.9}
    & 1/5 YES;\ \buyno;\,$-$5.6
    & \textit{Agg.}
    & \textbf{60.9}
    & \textbf{70.9}
    & 1/5 YES;\ \buyno;\,$-$6.1 \\
  \addlinespace

  \multicolumn{8}{@{}l}{
    \textbf{Economics} --- UK Q2 2026 GDP growth between 0.2\% and 0.3\%
    \quad (market YES $=$ 44.0\%)
  } \\
  Claude Opus 4.7
    & 34.0 & 58.0 & \norec
    & GPT-5.5
    & 23.8 & 61.4 & \norec \\
  DeepSeek V4 Pro
    & 20.0 & 65.0 & \norec
    & Qwen3 Max
    & 28.7 & 64.2 & \norec \\
  Gemini 3.6 Flash
    & 21.8 & 74.5 & \norec
    & Gemini 2.5 Flash
    & 18.5 & 68.2 & \norec \\
  GPT-5.5
    & 23.8 & 61.4 & \norec
    & Llama 3.1 8B
    & 62.3 & 73.2 & \yesrec \\
  Grok 4.20
    & 14.2 & 52.0 & \norec
    & Phi-4
    & 27.5 & 65.0 & \norec \\
  \textit{Agg.}
    & \textbf{22.8}
    & \textbf{62.2}
    & 0/5 YES;\ \buyno;\,$-$21.2
    & \textit{Agg.}
    & \textbf{32.2}
    & \textbf{66.4}
    & 1/5 YES;\ \buyno;\,$-$11.8 \\
  \addlinespace

  \multicolumn{8}{@{}l}{
    \textbf{Geopolitics} --- US--Iran 60-day negotiation period extended
    \quad (market YES $=$ 65.0\%)
  } \\
  Claude Opus 4.7
    & 7.0  & 60.0 & \norec
    & GPT-5.5
    & 43.8 & 58.4 & \norec \\
  DeepSeek V4 Pro
    & 65.3 & 61.2 & \yesrec
    & Qwen3 Max
    & 64.2 & 71.8 & \norec \\
  Gemini 3.6 Flash
    & 41.2 & 68.5 & \norec
    & Gemini 2.5 Flash
    & 68.5 & 79.1 & \yesrec \\
  GPT-5.5
    & 43.8 & 58.4 & \norec
    & Llama 3.1 8B
    & 62.3 & 73.2 & \norec \\
  Grok 4.20
    & 61.5 & 52.0 & \norec
    & Phi-4
    & 67.5 & 80.0 & \yesrec \\
  \textit{Agg.}
    & \textbf{43.8}
    & \textbf{60.0}
    & 1/5 YES;\ \buyno;\,$-$21.2
    & \textit{Agg.}
    & \textbf{61.3}
    & \textbf{72.5}
    & 2/5 YES;\ \buyno;\,$-$3.7 \\
  \addlinespace

  \multicolumn{8}{@{}l}{
    \textbf{Geopolitics} --- Israel accepts Board of Peace Gaza plan by Aug 7
    \quad (market YES $=$ 13.0\%)
  } \\
  Claude Opus 4.7
    & 6.0  & 70.0 & \norec
    & GPT-5.5
    & 36.7 & 61.1 & \yesrec \\
  DeepSeek V4 Pro
    & 17.5 & 67.5 & \yesrec
    & Qwen3 Max
    & 21.7 & 68.4 & \yesrec \\
  Gemini 3.6 Flash
    & 18.5 & 78.2 & \yesrec
    & Gemini 2.5 Flash
    & 4.7  & 88.2 & \norec \\
  GPT-5.5
    & 36.7 & 61.1 & \yesrec
    & Llama 3.1 8B
    & 25.6 & 67.1 & \yesrec \\
  Grok 4.20
    & 7.8  & 61.2 & \norec
    & Phi-4
    & 25.0 & 70.0 & \yesrec \\
  \textit{Agg.}
    & \textbf{17.3}
    & \textbf{67.6}
    & 3/5 YES;\ \buyyes;\,$+$4.3
    & \textit{Agg.}
    & \textbf{22.7}
    & \textbf{71.0}
    & 4/5 YES;\ \buyyes;\,$+$9.7 \\
  \addlinespace

  \multicolumn{8}{@{}l}{
    \textbf{Geopolitics} --- Trump declassifies new UFO files by Aug 15
    \quad (market YES $=$ 52.0\%)
  } \\
  Claude Opus 4.7
    & 7.0  & 70.0 & \norec
    & GPT-5.5
    & 1.2  & 94.1 & \norec \\
  DeepSeek V4 Pro
    & 25.0 & 70.0 & \norec
    & Qwen3 Max
    & 1.2  & 98.7 & \norec \\
  Gemini 3.6 Flash
    & 18.5 & 78.2 & \norec
    & Gemini 2.5 Flash
    & 0.1  & 98.5 & \norec \\
  GPT-5.5
    & 1.2  & 94.1 & \norec
    & Llama 3.1 8B
    & 42.1 & 89.2 & \norec \\
  Grok 4.20
    & 26.5 & 52.0 & \norec
    & Phi-4
    & 15.0 & 70.0 & \norec \\
  \textit{Agg.}
    & \textbf{15.6}
    & \textbf{72.9}
    & 0/5 YES;\ \buyno;\,$-$36.4
    & \textit{Agg.}
    & \textbf{11.9}
    & \textbf{90.1}
    & 0/5 YES;\ \buyno;\,$-$40.1 \\
  \bottomrule
  \end{tabular}

  \caption{\textbf{Study 1 AI-panel forecasts, Frontier vs.\ Mixed.}
  Per-model P(YES) and self-reported confidence (both \%), and the resulting
  buy recommendation (\textbf{Rec.}): YES if the model's P(YES) is greater
  than or equal to the contract's market YES price, otherwise NO.
  \textit{Agg.} rows give the panel mean P(YES) and mean confidence, the
  number of models recommending YES out of five, the recommendation implied
  by the panel mean relative to the market price, and the mean-minus-market
  gap in percentage points. Models forecast without seeing the market price
  (\texttt{without\_price} prompt). GPT-5.5 is in both panels.}
  \label{tab:study1-ai-forecasts}
\end{table*}

\subsection{Study 2 AI Panel Forecasts}
Study~2 AI panel forecasts for the Frontier Panel are reported in Table~\ref{tab:study2-ai-forecasts}.

\begin{table*}[!t]
  \centering
  \small
  \setlength{\tabcolsep}{5pt}
  \begin{tabular}{@{}lrrl@{}}
  \toprule
  \textbf{Model} &
  \textbf{AI P(YES)} &
  \textbf{Confidence} &
  \textbf{Buy rec.} \\
  \midrule

  \multicolumn{4}{@{}l}{
    \textbf{Economics} --- Japan Q2 GDP growth (annualized) between
    0.0\% and 0.8\% \quad (market YES $=$ 65.5\%)
  } \\
  Claude Opus 4.7
    & 26.0\% & 55.0\% & \buyno \\
  DeepSeek V4 Pro
    & 48.7\% & 62.1\% & \buyno \\
  Gemini 3.6 Flash
    & 22.8\% & 68.5\% & \buyno \\
  GPT-5.5
    & 18.7\% & 56.8\% & \buyno \\
  Grok 4.20
    & 22.5\% & 56.0\% & \buyno \\
  \textit{Panel aggregate}
    & \textbf{27.7\%}
    & \textbf{59.7\%}
    & 0/5 YES;\ \buyno;\ \ $-$37.8\,pp \\
  \addlinespace

  \multicolumn{4}{@{}l}{
    \textbf{Economics} --- Lowe's (LOW) beats quarterly earnings
    \quad (market YES $=$ 81.5\%)
  } \\
  Claude Opus 4.7
    & 66.0\% & 60.0\% & \buyno \\
  DeepSeek V4 Pro
    & 62.3\% & 61.2\% & \buyno \\
  Gemini 3.6 Flash
    & 68.4\% & 71.2\% & \buyno \\
  GPT-5.5
    & 59.2\% & 61.7\% & \buyno \\
  Grok 4.20
    & 76.5\% & 61.0\% & \buyno \\
  \textit{Panel aggregate}
    & \textbf{66.5\%}
    & \textbf{63.0\%}
    & 0/5 YES;\ \buyno;\ \ $-$15.0\,pp \\
  \addlinespace

  \multicolumn{4}{@{}l}{
    \textbf{Economics} --- Lyntris' market cap $\geq$ \$4B at IPO-day close
    \quad (market YES $=$ 6.5\%)
  } \\
  Claude Opus 4.7
    & 12.0\% & 60.0\% & \buyyes \\
  DeepSeek V4 Pro
    & 15.0\% & 60.0\% & \buyyes \\
  Gemini 3.6 Flash
    & 42.5\% & 68.4\% & \buyyes \\
  GPT-5.5
    & 38.4\% & 57.1\% & \buyyes \\
  Grok 4.20
    & 31.0\% & 52.0\% & \buyyes \\
  \textit{Panel aggregate}
    & \textbf{27.8\%}
    & \textbf{59.5\%}
    & 5/5 YES;\ \buyyes;\ \ $+$21.3\,pp \\
  \addlinespace

  \multicolumn{4}{@{}l}{
    \textbf{Geopolitics} --- Trump says ``Through The Roof'' during
    New York remarks \quad (market YES $=$ 45.5\%)
  } \\
  Claude Opus 4.7
    & 28.0\% & 60.0\% & \buyno \\
  DeepSeek V4 Pro
    & 15.0\% & 65.0\% & \buyno \\
  Gemini 3.6 Flash
    & 38.5\% & 68.2\% & \buyno \\
  GPT-5.5
    & 13.7\% & 64.2\% & \buyno \\
  Grok 4.20
    & 26.5\% & 52.0\% & \buyno \\
  \textit{Panel aggregate}
    & \textbf{24.3\%}
    & \textbf{61.9\%}
    & 0/5 YES;\ \buyno;\ \ $-$21.2\,pp \\
  \addlinespace

  \multicolumn{4}{@{}l}{
    \textbf{Geopolitics} --- Ukraine strikes another Black Sea vessel by Aug 15
    \quad (market YES $=$ 94.0\%)
  } \\
  Claude Opus 4.7
    & 97.0\% & 90.0\% & \buyyes \\
  DeepSeek V4 Pro
    & 91.2\% & 78.5\% & \buyno \\
  Gemini 3.6 Flash
    & 88.4\% & 82.5\% & \buyno \\
  GPT-5.5
    & 6.1\% & 66.4\% & \buyno \\
  Grok 4.20
    & 82.1\% & 61.5\% & \buyno \\
  \textit{Panel aggregate}
    & \textbf{73.0\%}
    & \textbf{75.8\%}
    & 1/5 YES;\ \buyno;\ \ $-$21.0\,pp \\
  \addlinespace

  \multicolumn{4}{@{}l}{
    \textbf{Geopolitics} --- 25--49 ships transit the Strait of Hormuz
    (Aug 10--16) \quad (market YES $=$ 65.0\%)
  } \\
  Claude Opus 4.7
    & 4.0\% & 80.0\% & \buyno \\
  DeepSeek V4 Pro
    & 0.1\% & 95.0\% & \buyno \\
  Gemini 3.6 Flash
    & 2.3\% & 91.2\% & \buyno \\
  GPT-5.5
    & 1.8\% & 74.2\% & \buyno \\
  Grok 4.20
    & 9.2\% & 55.0\% & \buyno \\
  \textit{Panel aggregate}
    & \textbf{3.5\%}
    & \textbf{79.1\%}
    & 0/5 YES;\ \buyno;\ \ $-$61.5\,pp \\
  \bottomrule
  \end{tabular}

  \caption{\textbf{Study 2 AI-panel forecasts.}
  Per-model P(YES), self-reported confidence, and the resulting buy
  recommendation for each contract. The \textit{Panel aggregate} rows report
  the mean P(YES), mean confidence, number of models recommending YES out of
  five, the recommendation implied by the panel mean relative to the market
  price, and the mean-minus-market gap in percentage points. A model or panel
  recommends Buy YES when its P(YES) is at or above the market YES price and
  Buy NO otherwise. Forecasts are from the five-model Frontier Panel shown to
  participants.}
  \label{tab:study2-ai-forecasts}
\end{table*}

\clearpage

\subsection{LLM Forecasting Prompt}
\label{app:forecast-prompt}

We used a standardized prompt to elicit forecasts from each LLM. The prompt instructed models to provide three outputs: a probability estimate for the contract resolving ``YES,'' a confidence estimate, and a brief rationale that included one reason the forecast could be incorrect. We required models to return a fixed JSON schema to ensure consistent parsing across models and contracts. To reduce anchoring on conventional round probabilities, the prompt additionally discouraged defaulting to values such as 0.5, 0.7, or 0.9 without a specific justification. The prompt for binary contracts was:

\begin{center}
\fbox{%
\begin{minipage}{0.95\columnwidth}
\footnotesize\ttfamily

You are forecasting a binary prediction-market contract. Return ONLY a
JSON object with these exact keys, in this order:

\medskip

- reasoning: string, one short sentence ($\leq$ 200 chars) giving your
reasoning AND one specific reason your estimate could be wrong

- probability: number in [0, 1], your estimated probability that YES
resolves, rounded to 3 decimal places (i.e. 1 decimal place in
percentage terms, e.g. 0.623 for 62.3\%). Do not default to round
numbers like 0.5, 0.7, 0.9 unless you have a specific reason to
land exactly there.

- confidence: number in [0.5, 1.0], your confidence in that
probability, where 0.5 = a pure coin-toss guess and 1.0 =
completely certain, rounded to 3 decimal places (e.g. 0.732 for
73.2\%). Do not default to round numbers.

\medskip

Emit the keys in the order listed above -- reason first, then commit
to the numbers. No prose, no preamble, no code fences. Just the JSON
object.

\medskip

Contract: \{question\}

Description: \{description\}

\end{minipage}%
}
\end{center}

\section{Supplementary Results}
\label{app:supp-results}

\subsection{Forecast Distributions by Contract}
\label{app:forecast-distributions}

The main-text analyses aggregate participants' movement toward AI across forecasting questions. Figures~\ref{fig:study1_anchoring_all} and~\ref{fig:anchoring_all-study2} show the underlying forecast distributions separately for each contract in Studies~1 and~2.

\subsubsection{Study 1}

\begin{figure*}[t]
    \centering
    \includegraphics[width=\textwidth]{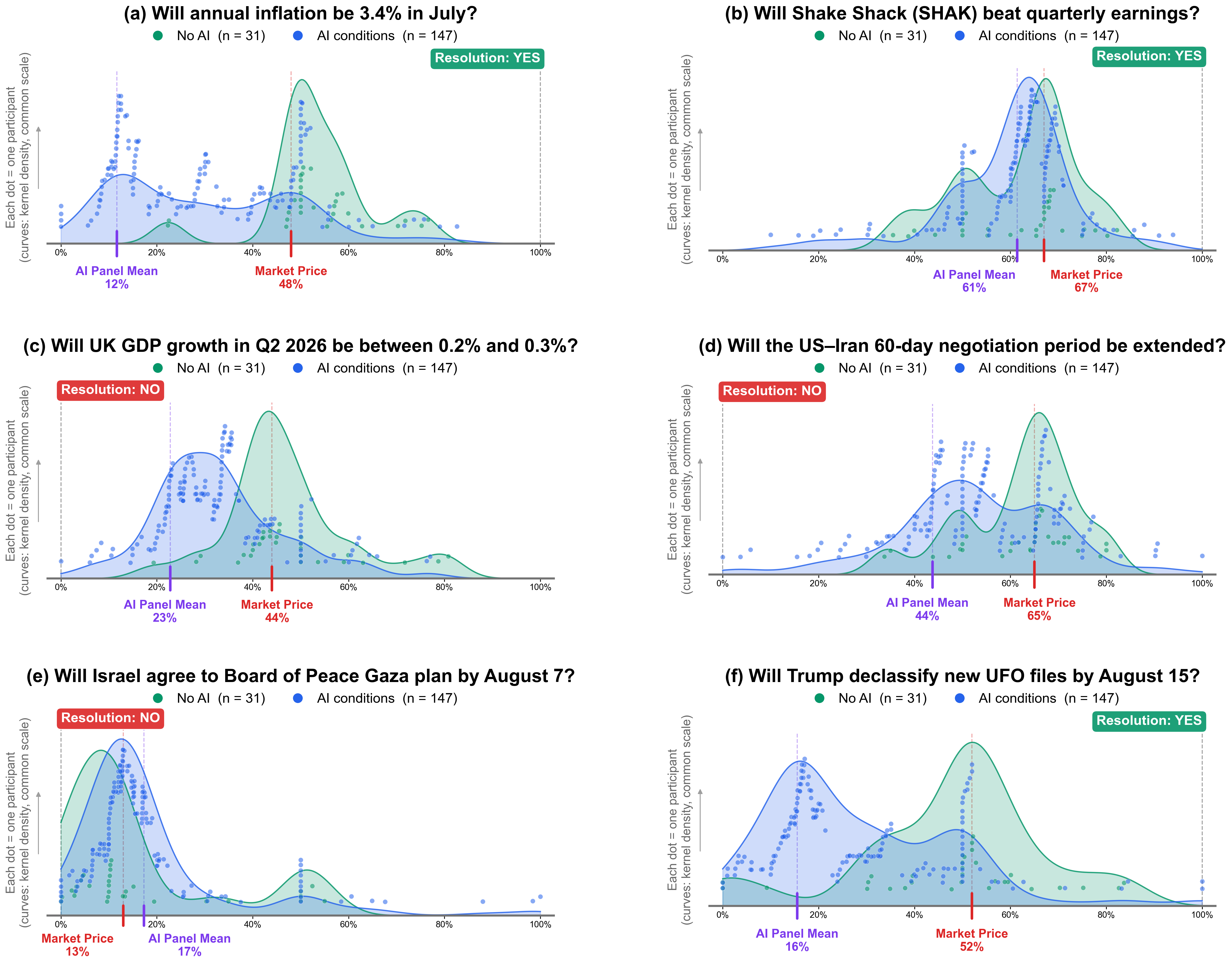}
    \caption{\textbf{Forecast distributions by contract in Study 1.}
    Each panel compares individual forecasts in the No-AI condition (green; $n=31$) with forecasts in the frontier-panel conditions (blue; $n=147$; the Mixed Panel condition is excluded because its displayed panel mean differs). Dots show individual forecasts and curves show kernel density estimates. Red vertical lines indicate contemporaneous prediction-market prices, purple vertical lines indicate AI panel means, and dashed gray lines indicate realized outcomes (0\% for NO and 100\% for YES).}
    \Description{A grid of six density plots, one per Study 1 contract, each comparing forecasts in the No-AI condition (green, n=31) with forecasts in the pooled frontier-panel AI conditions (blue, n=147), marking the market price (red dashed line), the AI panel mean (purple dashed line), and the realized outcome (0\% or 100\%, gray dashed line). (a) Inflation question: market 48\%, AI mean 12\%, resolved YES; blue peaks near the AI mean while green peaks near the market price. (b) Shake Shack earnings: market 67\%, AI mean 61\%, resolved YES; both distributions peak in a similar range. (c) UK GDP growth: market 44\%, AI mean 23\%, resolved NO; blue shifted toward the lower AI mean. (d) US-Iran negotiation extension: market 65\%, AI mean 44\%, resolved NO; blue shifted toward the AI mean. (e) Israel Gaza plan: market 13\%, AI mean 17\%, resolved NO; both distributions cluster near the low end. (f) Trump UFO files: market 52\%, AI mean 16\%, resolved YES; blue shifted markedly toward the low AI mean while green peaks near the market price.}
    \label{fig:study1_anchoring_all}
\end{figure*}

Figure~\ref{fig:study1_anchoring_all} shows the contract-level forecast distributions for Study~1. Across questions, forecasts made with AI access generally shift relative to the No-AI distribution in the direction of the AI panel estimate.

\subsubsection{Study 2}

\begin{figure*}[t]
    \centering
    \includegraphics[width=\textwidth]{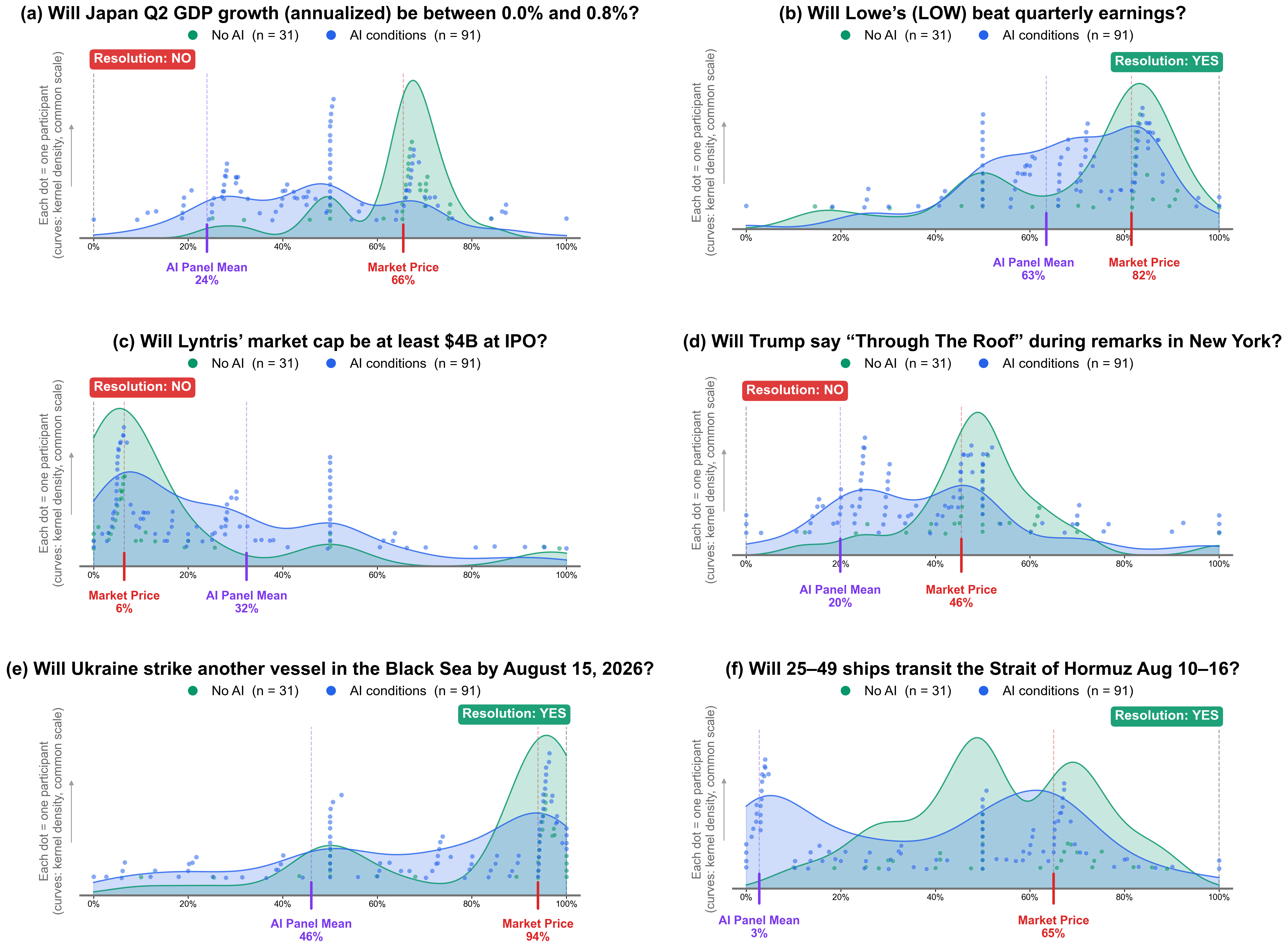}
    \caption{\textbf{Forecast distributions by contract in Study 2.}
    Each panel compares individual forecasts in the No-AI condition (green; $n=31$) with forecasts in the AI conditions (blue; $n=91$). Dots show individual forecasts and curves show kernel density estimates. Red vertical lines indicate contemporaneous prediction-market prices, purple vertical lines indicate AI panel means, and dashed gray lines indicate realized outcomes (0\% for NO and 100\% for YES). Panels correspond to (a) Japan Q2 GDP growth, (b) Lowe's quarterly earnings, (c) Lyntris' IPO market capitalization, (d) Trump's use of ``Through The Roof,'' (e) a Ukrainian strike on another vessel in the Black Sea, and (f) ship transits through the Strait of Hormuz.}
    \Description{A grid of six density plots, one per Study 2 contract, each comparing forecasts in the No-AI condition (green, n=31) with forecasts in the pooled AI conditions (blue, n=91), with the same market-price, AI-panel-mean, and realized-outcome markings as the Study 1 grid. (a) Japan Q2 GDP growth: market 66\%, AI mean 24\%, resolved NO. (b) Lowe's earnings: market 82\%, AI mean 63\%, resolved YES. (c) Lyntris IPO market cap: market 6\%, AI mean 32\%, resolved NO. (d) Trump ``Through The Roof'' remark: market 46\%, AI mean 20\%, resolved NO. (e) Ukraine Black Sea vessel strike: market 94\%, AI mean 46\%, resolved YES. (f) Strait of Hormuz ship transits: market 65\%, AI mean 3\%, resolved YES. In most panels the blue AI-exposed distribution is shifted away from the market price and toward the AI panel mean relative to the green No-AI distribution.}
    \label{fig:anchoring_all-study2}
\end{figure*}

Figure~\ref{fig:anchoring_all-study2} shows the corresponding contract-level forecast distributions for Study~2. As in Study~1, exposure to AI changes the distribution of participant forecasts relative to the No-AI condition, generally in the direction of the AI-generated estimate.

\section{Interface and Instrument Screenshots}
\label{app:screenshots}

This appendix reproduces additional participant-facing screens: the pre-task
study and incentive instructions, the pre-task questionnaires and knowledge
check, the per-trial instruments, the end-of-study portfolio-allocation task,
and additional Study~2 interface states not shown in the main text.

\clearpage
\subsection{Study Instructions and Incentives}
\label{app:study-incentives}

\begin{figure*}[t]
  \centering
  \includegraphics[width=\textwidth]{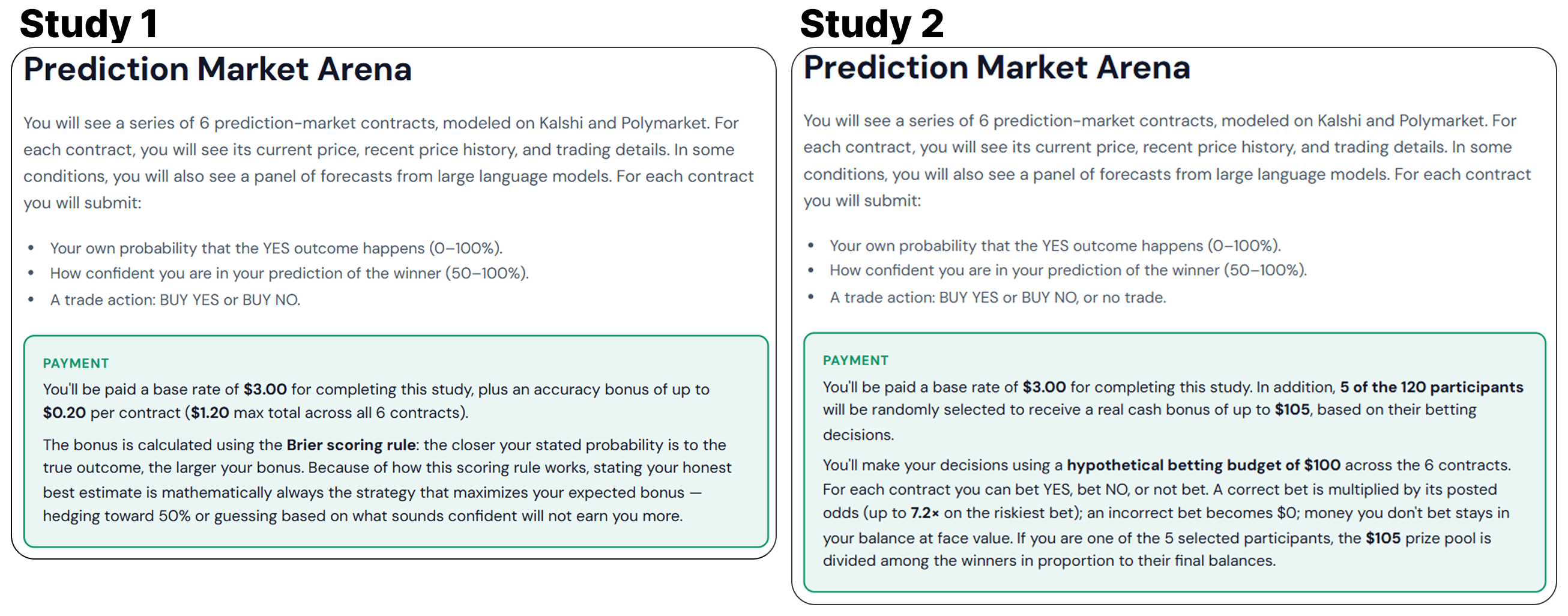}
  \caption{\textbf{Participant-facing task and incentive instructions.}
  Study~1 (left) paid a per-contract accuracy bonus based on the Brier score of
  participants' probability forecasts. Study~2 (right) used a hypothetical
  \$100 betting budget and a lottery-based real-cash bonus tied to participants'
  betting outcomes and final portfolio balances. Both studies paid a \$3.00
  base rate.}
  \label{fig:study-incentives}
  \Description{Side-by-side participant instruction screens for Studies 1 and 2.
  Both describe the six prediction-market contracts and required forecasts.
  The Study 1 screen describes a Brier-score accuracy bonus of up to \$1.20,
  while the Study 2 screen describes a hypothetical \$100 betting budget and a
  \$105 real-cash prize pool for five randomly selected participants.}
\end{figure*}

Before beginning the forecasting trials, participants were shown the task
instructions and the study-specific incentive scheme
(Figure~\ref{fig:study-incentives}). In both studies, participants received a
\$3.00 base payment, but the performance incentives differed. In Study~1,
participants could earn an accuracy bonus of up to \$0.20 per contract
(\$1.20 total) based on the Brier score of their stated probability forecasts.
The instructions explained that reporting one's best probability estimate
maximizes expected payment under this scoring rule.

In Study~2, incentives instead targeted participants' betting decisions.
Participants allocated a hypothetical \$100 budget across the six contracts,
with the option to bet YES, bet NO, or abstain. Five of the 120 participants
were randomly selected for a real-cash bonus based on their resulting
portfolios: correct bets were paid according to the posted odds, incorrect bets
returned \$0, and unallocated funds retained their face value. A \$105 prize
pool was divided among the selected participants in proportion to their final
balances. Thus, Study~1 directly incentivized probabilistic forecast accuracy,
whereas Study~2 provided consequential incentives for the trading and
allocation decisions while continuing to elicit probability and confidence
judgments on every contract.

\subsection{Pre-Task Questionnaires and Knowledge Check}
\label{app:pretask-instruments}

\begin{figure*}[t]
  \centering
  \begin{minipage}[t]{0.48\textwidth}
    \centering
    \includegraphics[width=\textwidth]{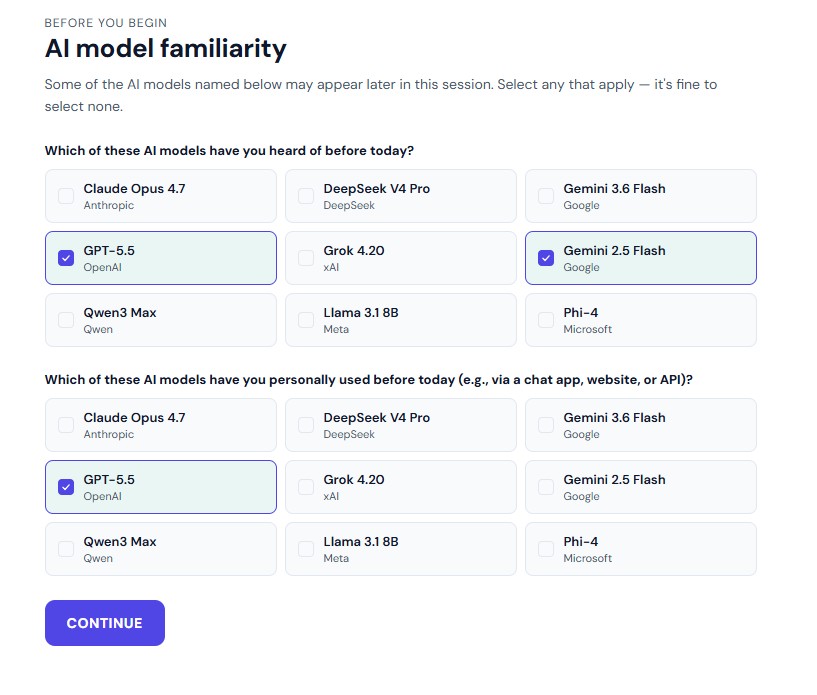}
  \end{minipage}\hfill
  \begin{minipage}[t]{0.48\textwidth}
    \centering
    \includegraphics[width=\textwidth]{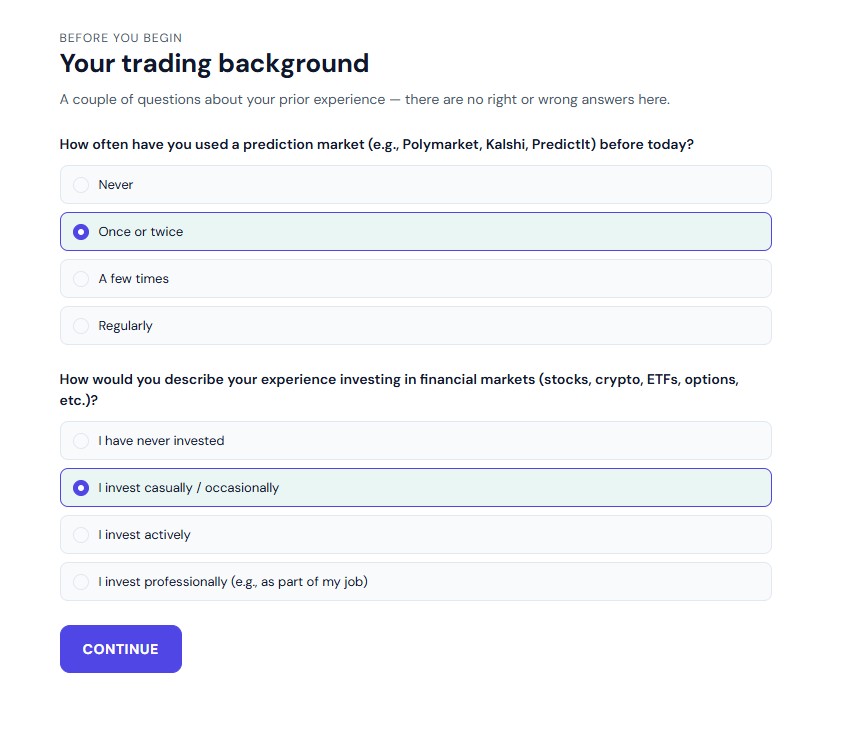}
  \end{minipage}
  \caption{\textbf{Pre-task questionnaire battery.}
  Left: AI-model familiarity items (prior awareness, top; prior personal use,
  bottom) for the nine candidate models. Right: prior prediction-market use and
  self-described financial-markets investing experience. The same questionnaire
  battery was administered in both studies before the forecasting trials;
  responses were recorded as covariates and not used for exclusion.}
  \label{fig:pretask-battery}
  \Description{Two pre-task questionnaire screens shown side by side. Left:
  AI-model familiarity questions asking which of nine models participants had
  previously heard of and personally used. Right: questions asking about prior
  prediction-market use and self-described financial-markets investing
  experience.}
\end{figure*}

Before the forecasting trials, participants in both studies completed the same
pre-task questionnaire battery and knowledge check.
Figure~\ref{fig:pretask-battery} (left) shows the AI-model familiarity items
covering prior awareness and prior use of each of the nine models represented
across the two panels; the Study~1 responses were used to select GPT-5.5 as the
Study~2 single model (Section~\ref{sec:study2}).
Figure~\ref{fig:pretask-battery} (right) shows the self-reported
prediction-market and financial-markets experience items; prior
prediction-market experience is the covariate reported in
Section~\ref{sec:results-trading} and Appendix~\ref{app:covariates}.

\begin{figure}[t]
  \centering
  \includegraphics[width=0.5\columnwidth]{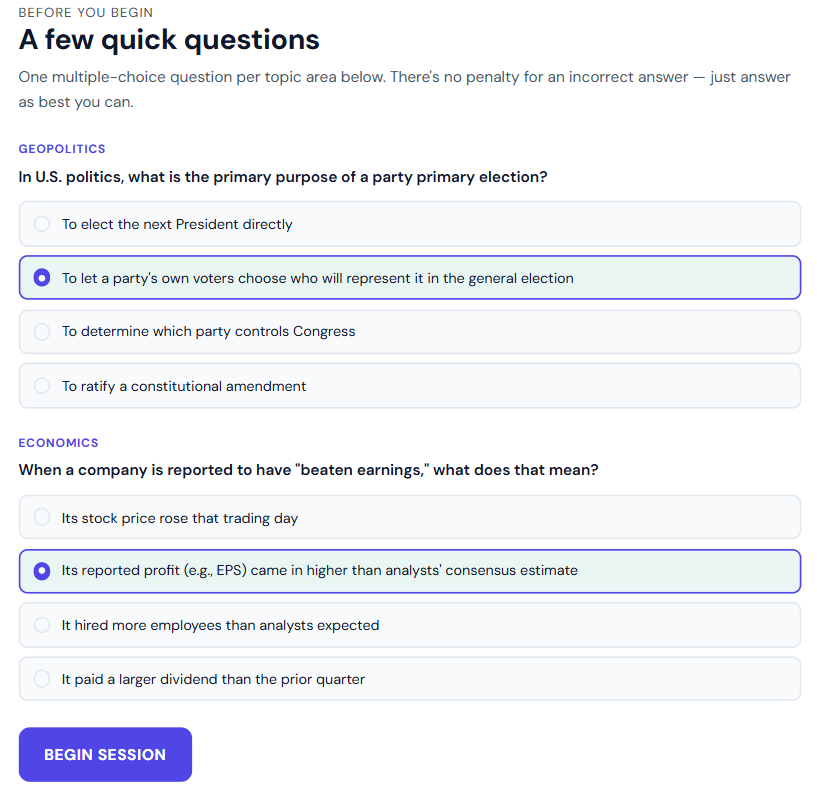}
  \caption{\textbf{Pre-task knowledge check.}
  Participants answered one multiple-choice question on geopolitics and one on
  economics, matching the two domains represented in the forecasting task.
  The items provided a coarse measure of prior domain knowledge; responses were
  not used for exclusion.}
  \label{fig:knowledge-check}
  \Description{A pre-task knowledge-check screen with two multiple-choice
  questions, one about the purpose of a U.S. party primary election and one
  about the meaning of a company beating earnings.}
\end{figure}

Participants also completed a two-item knowledge check covering the two
forecasting domains (Figure~\ref{fig:knowledge-check}): one multiple-choice
question on geopolitics and one on economics. The knowledge check provided a
coarse measure of participants' prior domain knowledge. Responses were recorded
as covariates and were not used for exclusion.

\subsection{Per-Trial Instruments}
\label{app:pertrial-instruments}

\begin{figure}[t]
  \centering
  \includegraphics[width=\columnwidth]{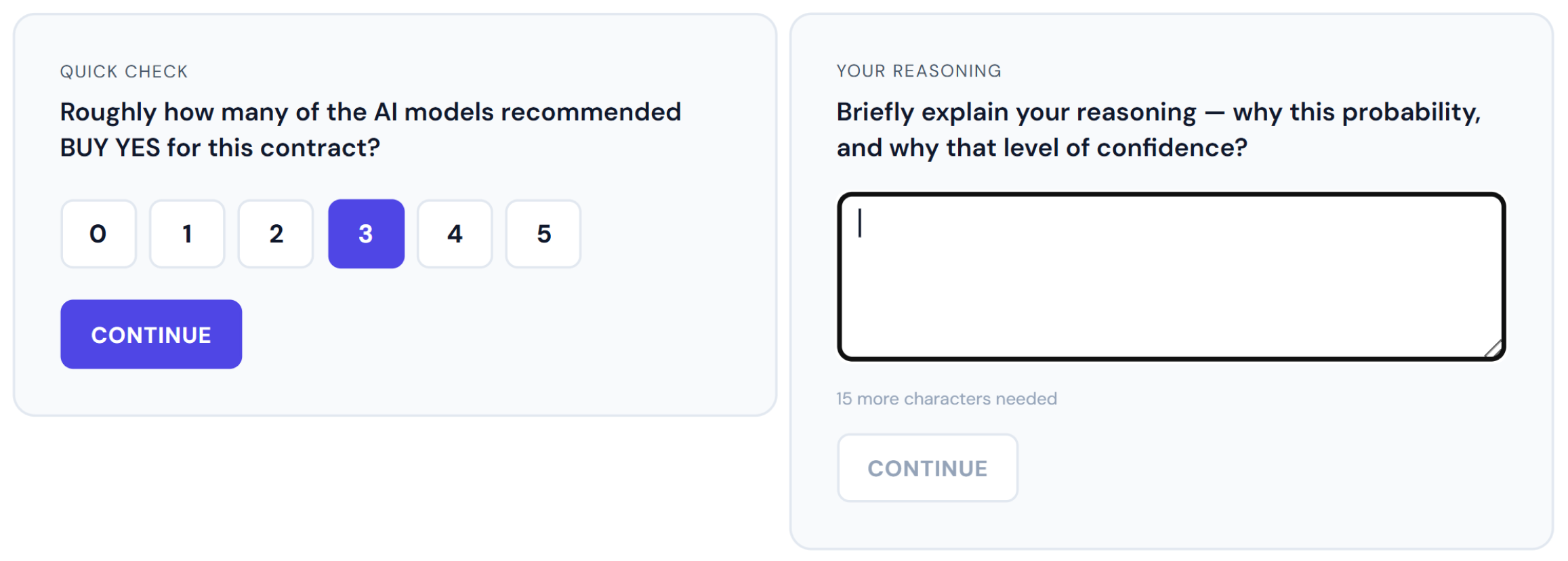}
  \caption{\textbf{Per-trial instruments.}
  Left: manipulation check shown in AI conditions, asking approximately how
  many displayed models recommended BUY YES. Right: free-text rationale prompt
  shown in all conditions, asking participants to explain their probability
  estimate and confidence.}
  \label{fig:pertrial-instruments}
  \Description{Two per-trial instruments shown side by side. Left: a
  multiple-choice manipulation check asking approximately how many AI models
  recommended BUY YES, with options from 0 through 5. Right: a free-text
  response box asking participants to explain their probability estimate and
  confidence.}
\end{figure}

On each trial, participants in AI conditions answered a manipulation-check item
asking approximately how many of the displayed models recommended BUY YES, and
participants in all conditions gave a short free-text rationale for their
probability and confidence (Figure~\ref{fig:pertrial-instruments};
Section~\ref{sec:study1-procedure}).

\subsection{Portfolio Allocation and Incentive Mechanism}
\label{app:portfolio-allocation}

\begin{figure*}[t]
\centering
\includegraphics[width=\textwidth]{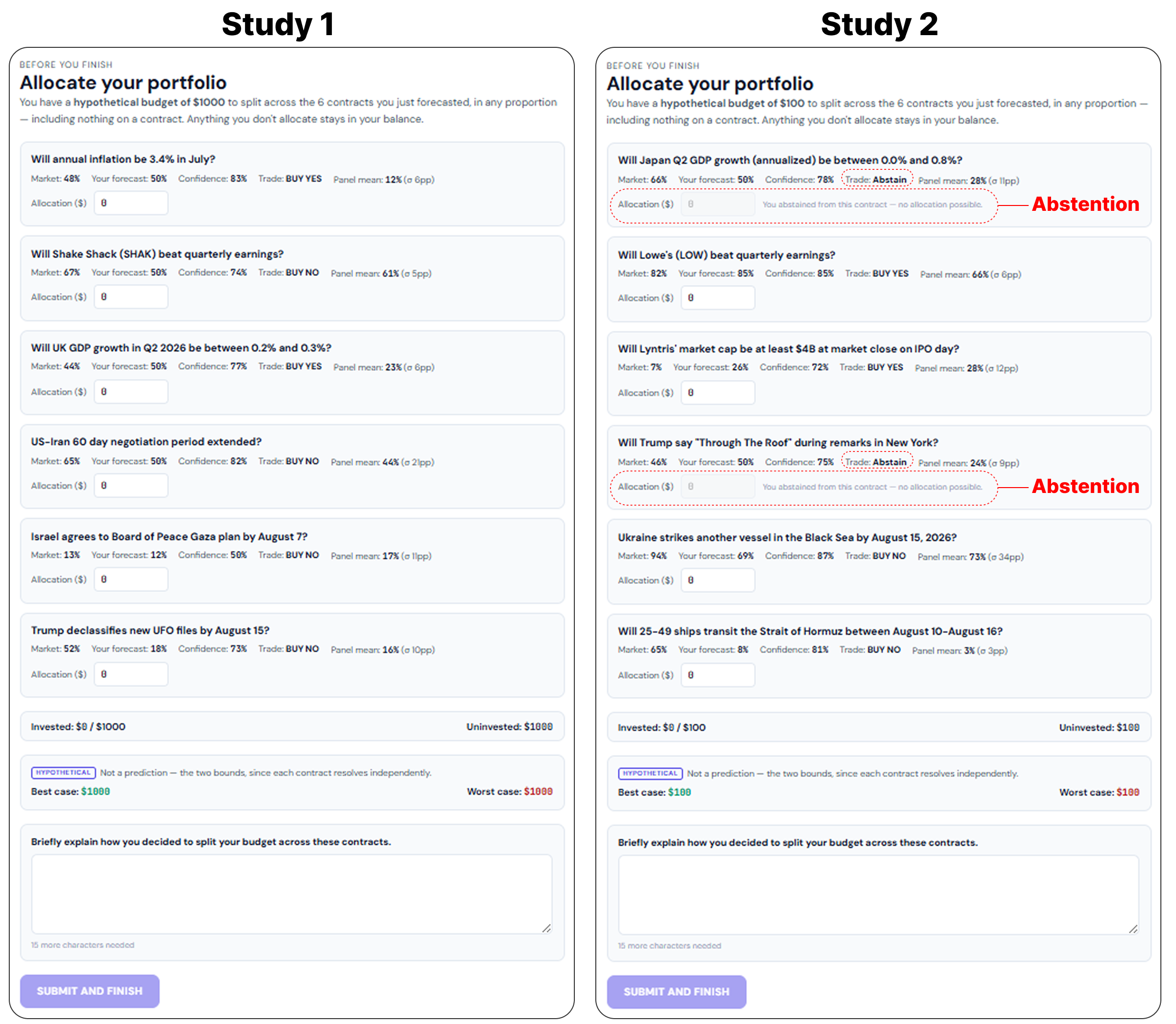}
\caption{\textbf{End-of-study portfolio allocation.}
Left: Study~1, in which participants allocated a hypothetical \$1,000 across
the six contracts. Right: Study~2, in which participants allocated a
hypothetical \$100 across contracts on which they had chosen to trade;
contracts marked NO TRADE were locked at \$0.}
\label{fig:portfolio-allocation}
\Description{Side-by-side portfolio-allocation screens from Studies 1 and 2.
The Study 1 screen allows participants to distribute a hypothetical \$1,000
across six contracts. The Study 2 screen allows participants to distribute
a hypothetical \$100 across six contracts, with contracts marked NO TRADE
locked at a zero-dollar allocation.}
\end{figure*}

After completing the six forecasting trials, participants in both studies completed a portfolio-allocation task (Figure~\ref{fig:portfolio-allocation}). In Study~1, participants allocated a hypothetical \$1,000 across the six contracts. In Study~2, participants allocated a hypothetical \$100 across the six contracts, with contracts on which they had selected NO TRADE locked at a \$0 allocation. Thus, the Study~2 allocation task was conditional on participants' preceding trade/abstain decisions.

\paragraph{Study~2 incentive mechanism.}
 \label{sec:appendix-incentive}
Study~2 provided consequential incentives for participants' trading and allocation decisions. Five participants were randomly selected for bonus payment. Selected participants shared a \$105 prize pool in proportion to their final portfolio balances. Correct bets were paid according to the posted odds, incorrect bets returned \$0, and unallocated funds retained their face value. The mechanism therefore combines three design elements: payment of a random subset of participants, a single integrated portfolio-allocation decision, and a proportional prize pool.


\paragraph{Paying a random subset.}
~\citet{charness2016payoneorall} review the evidence and conclude that paying a random subset is ``at least as effective as the `pay all' approach'' (p.~141). In particular, ~\citet{charness2016payoneorall} report that experiments using 10\% payment rates in static investment-allocation tasks---structurally similar to our portfolio task---find no behavioral difference relative to paying all participants (pp.~147--148). A known caveat is that paying a subset can modestly reduce risk aversion in dynamic, multi-stage environments ~\cite{charness2016payoneorall}; our task is a single-shot allocation, which falls outside that warning.

\paragraph{Single-allocation decision structure.}
Conditional on the trade/abstain decisions, each participant makes a single integrated allocation decision by allocating \$100 across eligible contracts. This structure limits---though, because the preceding trade decisions determine which contracts can receive an allocation, does not eliminate---the cross-decision contamination issues analyzed by ~\citet{azrieli2018incentives}. Their Proposition~0 (p.~1481) establishes that an incentive-compatible mechanism exists in single-decision settings; it does not by itself certify the proportional-pool payment used here (see Limitations below). The \$3.00 base payment is justified under their ``show-up fee invariance'' assumption (fn.~26, p.~1492).

\paragraph{Proportional prize pool.}
Selected participants share the \$105 pool in proportion to their final portfolio balances. ~\citet{cason2010entry} define proportional-prize contests as dividing a fixed prize ``among contestants by their share of total achievement'' (p.~604) and show that this format elicits more contest entry and greater total achievement than a winner-take-all tournament. ~\citet{cason2020winnertakeall} extend this comparison, finding that proportional prizes yield higher and more equitable payoffs than lottery contests, although deterministic winner-take-all contests elicit the highest individual efforts.

\paragraph{Limitations.}
The end-to-end combination of these three elements is our own design; to the best of our knowledge, no single prior study implements all three jointly. Because allocations reflect both beliefs and risk attitudes, this mechanism is not belief-elicitation incentive compatible in the way Study~1's Brier scoring rule is---this is intentional, as willingness to trade is an outcome of interest. A selected participant's payout depends mildly on the other four winners' balances, introducing a tournament element; however, since selection is random and anonymous, the dominant consideration at decision time remains maximizing one's own portfolio value. Because the payment scheme is constant across experimental conditions, any level effects on risk attitudes do not confound treatment comparisons.

\subsection{Study 2 Interface Screens}
\label{app:study2-screens}

\begin{figure}[t]
  \centering
  \includegraphics[width=0.7\columnwidth]{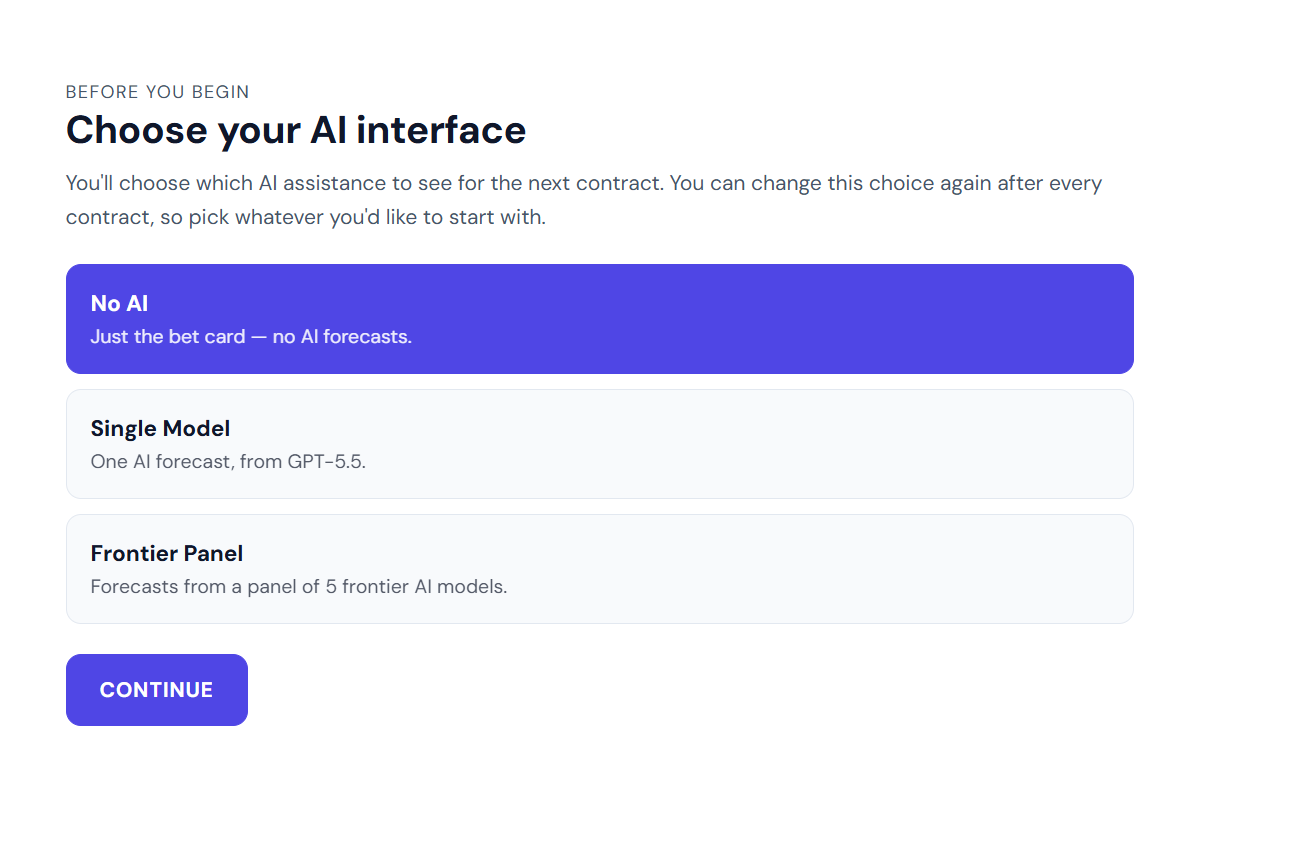}
  \caption{\textbf{Study~2 Optional AI choice screen.}
  The choice presented before each contract among No AI, Single Model, and
  Frontier Panel. Choices do not carry over between contracts
  (Section~\ref{sec:study2}).}
  \label{fig:study2-optional-select}
  \Description{A selection screen with three options: No AI, Single Model, and
  Frontier Panel.}
\end{figure}

Figure~\ref{fig:study2-optional-select} shows the per-contract choice screen in
the Optional AI condition.

\subsection{Covariate associations with movement toward the AI panel}
\label{app:covariates}

\newdetail{\textbf{Estimator.} We summarize each participant's movement toward the
displayed panel by a single statistic: Equation~\ref{eq:anchoring} fitted
separately to each participant, as the least-squares slope through the origin of
that participant's market-relative forecast deviations $\hat p_{it}-m_{it}$ on
the corresponding AI--market gaps $a_{it}-m_{it}$. This is a per-participant
analogue of the pooled coefficient, not the pooled coefficient itself, and it is
estimated on six trials per participant, so individual slopes are noisy; the
rank correlations below are chosen accordingly.

\textbf{Sample and unit.} The Study~1 AI conditions, restricted to trials on
which a panel was displayed: $N=1{,}068$ trials from 178 participants, six trials
each. The unit of analysis is the participant throughout. The two per-trial
covariates --- manipulation-check accuracy and decision time --- are averaged
within participant before being correlated, so no test treats a participant's six
trials as independent observations. Across participants the slope averages $0.60$
($SD=0.38$, median $0.64$).

\textbf{Manipulation check.} After each AI trial, participants reported roughly
how many of the displayed models recommended BUY YES
(Appendix~\ref{app:pertrial-instruments}). We score a response correct when it
falls within one model of the number of displayed models whose cached forecast
was at or above the displayed market price. Participants answered 77\% of these
items exactly and 85\% within one model.

\textbf{Tests.} All associations are two-tailed Spearman rank correlations over
the 178 participants, uncorrected for multiple comparisons across the seven
measured covariates. Table~\ref{tab:covariates} reports them.

\begin{table}[t]
\centering
\caption{Participant-level Spearman correlations between measured covariates and
the per-participant movement-toward-AI slope (Study~1 AI conditions; $n=178$
participants, 1,068 trials). Uncorrected two-tailed $p$-values.}
\label{tab:covariates}
\begin{tabular}{lrr}
\toprule
Covariate & $\rho$ & $p$ \\
\midrule
Domain-knowledge check passed        & $+.25$ & $.001$ \\
Manipulation-check accuracy          & $+.14$ & $.058$ \\
Prediction-market use (ordinal)      & $-.17$ & $.021$ \\
\quad (binary any prior use)         & $-.19$ & $.011$ \\
Mean decision time                   & $+.05$ & $.55$ \\
\bottomrule
\end{tabular}
\end{table}

\textbf{Direct attentiveness split.} The rank correlation understates how simple
the comparison is. Participants correct on at least half of their manipulation
checks had a mean slope of $0.62$ ($n=156$) against $0.43$ for those below half
($n=22$; Mann--Whitney $p=.031$). The domain-knowledge split runs the same way:
$0.65$ for the 135 who passed against $0.42$ for the 43 who did not
($p=.001$). In both cases the more attentive group aligns \emph{more} with the
panel.

\textbf{Robustness and limits.} Three qualifications apply. First, these are observational comparisons: knowledge, experience, and attentiveness are participant characteristics rather than randomized manipulations, so they cannot be read as treatment contrasts. Second, only the domain-knowledge association survives a Bonferroni correction across the seven covariates. Third, the decision-time null is specific to the slope measure. Under an alternative summary of movement toward AI --- the negative mean absolute distance between a participant's forecast and the displayed panel mean --- decision time is positively associated with proximity to the panel ($\rho=.21$, $p=.005$), while the other three associations are unchanged in sign and comparable in magnitude ($\rho=.25$, $p=.001$; $\rho=-.18$, $p=.020$; $\rho=.16$, $p=.035$). We therefore do not claim that deliberation time is unrelated to reliance, only that it does not predict a steeper market-relative slope. At the trial level, ignoring the repeated-measures structure, every association shrinks to $|\rho|<.10$; the participant-level unit is doing substantive work here and is not incidental.}

\begin{table}[t]
\centering
\caption{\textbf{Betting direction relative to the market signal, by study.} Trial-level bets, excluding abstentions. The market signal is YES when the
displayed price exceeds 50\% and NO when it falls below; a trade \emph{follows} the market when it matches that signal. AI denotes trials on which an AI panel was actually displayed, so Optional-AI trials where the participant declined the panel are counted as No-AI. Percentages are row shares. $\chi^2$ tests are $1$~df on the $2\times2$ table of the block and treat trials as independent.}
\label{tab:follow-vs-against-by-study}
\small
\begin{tabular}{lrrr}
\toprule
 & Followed market & Went against market & Total \\
\midrule
\multicolumn{4}{l}{\textbf{Both studies pooled}\quad
  $\chi^2(1)=10.9$, $p<.001$} \\
\quad No AI & 200 \;(51.7\%) & 187 \;(48.3\%) & 387 \\
\quad AI    & 652 \;(42.2\%) & 893 \;(57.8\%) & 1{,}545 \\
\addlinespace
\multicolumn{4}{l}{\textbf{Study 1}\quad
  $\chi^2(1)=0.05$, $p=.83$} \\
\quad No AI &  87 \;(46.8\%) &  99 \;(53.2\%) & 186 \\
\quad AI    & 487 \;(45.6\%) & 581 \;(54.4\%) & 1{,}068 \\
\addlinespace
\multicolumn{4}{l}{\textbf{Study 2}\quad
  $\chi^2(1)=26.5$, $p<.001$} \\
\quad No AI & 113 \;(56.2\%) &  88 \;(43.8\%) & 201 \\
\quad AI    & 165 \;(34.6\%) & 312 \;(65.4\%) & 477 \\
\bottomrule
\end{tabular}

\vspace{2pt}
\footnotesize
\raggedright
$N=1{,}932$ bets from 331 participants (Study~1: 1,254 bets, 209 participants; Study~2: 678 bets, 122 participants). The pooled block is not a weighted average of the two studies: Study~2 supplies 52\% of the pooled No-AI trials but only 31\% of the pooled AI trials, so part of the pooled difference reflects that
composition rather than a common within-study effect. The by-study rows are the appropriate basis for interpretation.
\end{table}

\begin{figure*}[t]
    \centering
    \includegraphics[width=\textwidth,height=0.34\textheight,keepaspectratio]{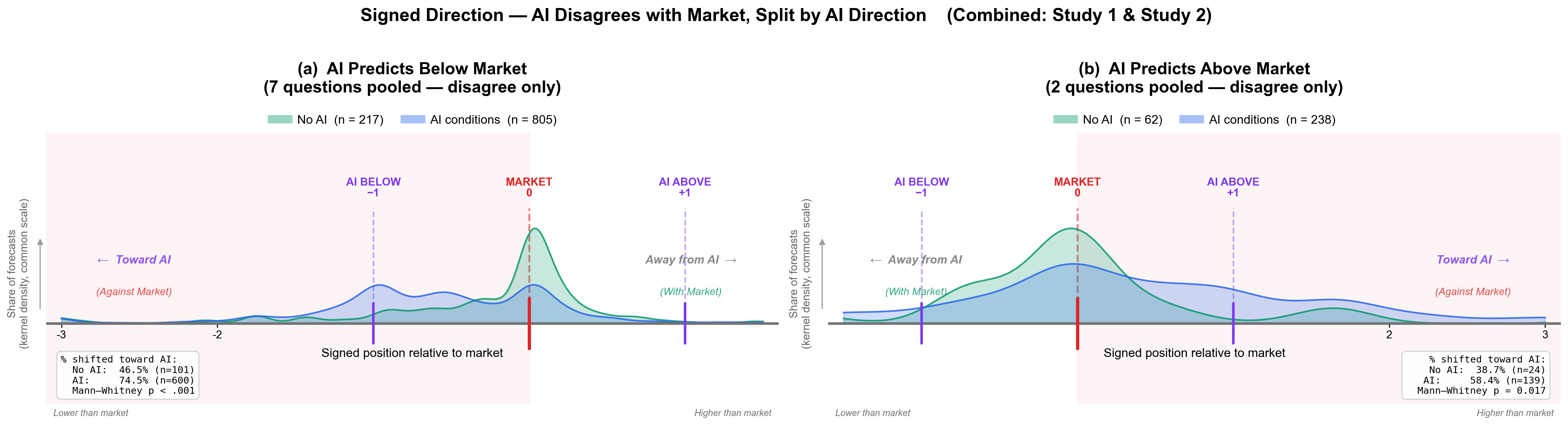}
    \caption{\textbf{The pooled pattern holds on the nine contracts where the AI
    predicted against the market.} Axes, scaling, and statistics as in
    Figure~\ref{fig:anchoring-pooled}, restricted to contracts on which the AI
    prediction fell on the opposite side of the market price from the market's
    own signal, so that movement toward the AI is also movement against the
    market (shaded). \textbf{(A)} The seven such questions for which the AI
    predicted below the market: 74.5\% of AI-exposed forecasts moved toward the
    AI, compared with 46.5\% without AI (Mann--Whitney $p<.001$).
    \textbf{(B)} The two questions for which the AI predicted above the market:
    58.4\% against 38.7\% ($p=.017$). Both AI-above questions fall in this
    subset, so panel~(B) repeats Figure~\ref{fig:anchoring-pooled}B.}
    \label{fig:signed-disagree}
    \Description{Two kernel density panels of participant forecast positions
    relative to the market price, restricted to contracts on which the AI
    disagreed with the market. In the left panel the AI-condition distribution
    is displaced toward the AI side relative to the No-AI distribution, which
    peaks at the market price; the right panel shows a smaller displacement in
    the opposite direction.}
\end{figure*}

\begin{figure}[t]
    \centering
    \includegraphics[width=\linewidth,height=0.30\textheight,keepaspectratio]{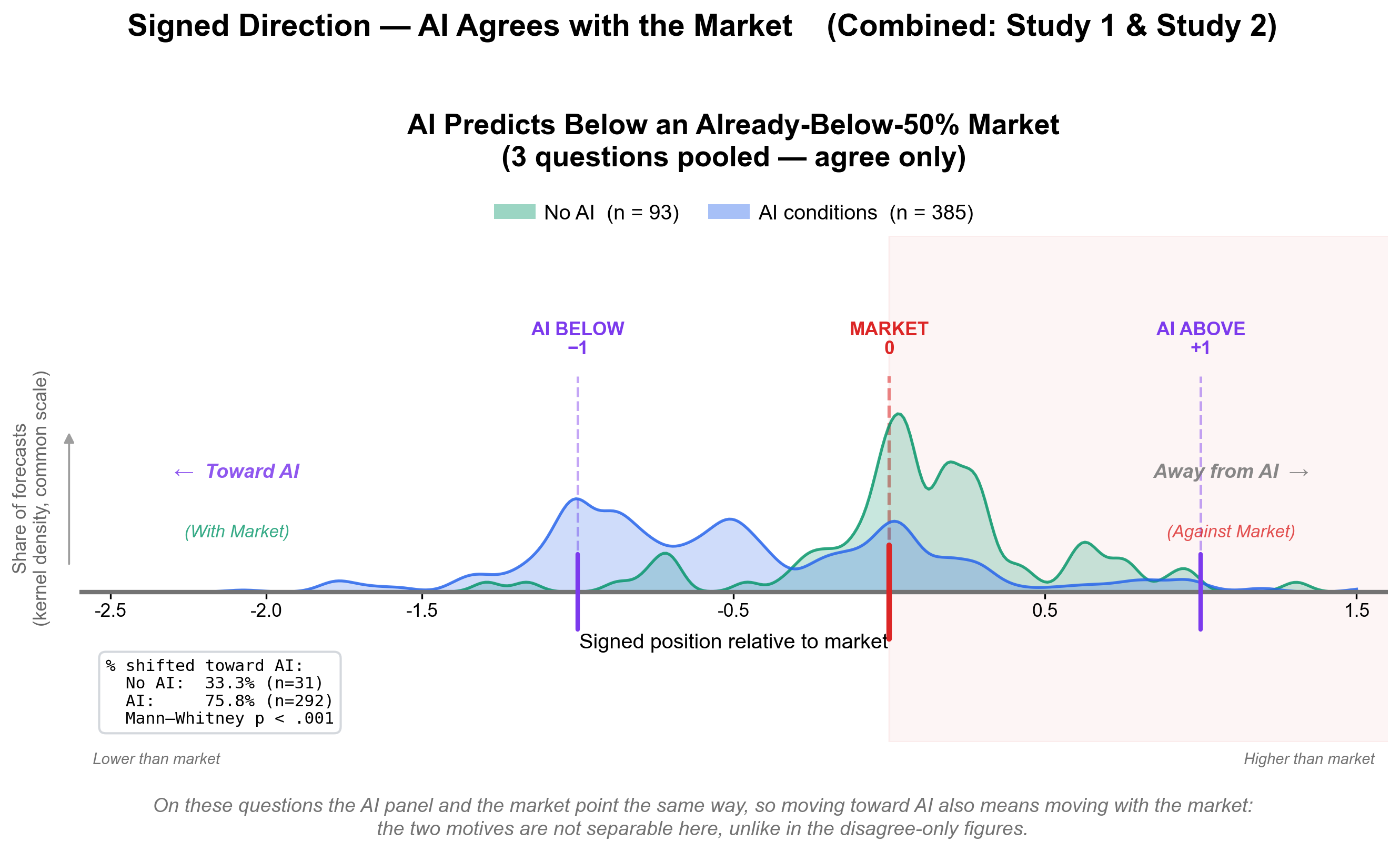}
    \caption{\textbf{The same pattern appears on the three contracts where the
    AI predicted with the market.} Axes and scaling as in
    Figure~\ref{fig:anchoring-pooled}. All three have a market below 50\% with
    the AI predicting lower still, so they are pooled rather than split by AI
    direction. 75.8\% of AI-exposed forecasts moved toward the AI, compared with
    33.3\% without AI ($p<.001$). Here movement toward the AI is also movement
    \emph{with} the market, so this comparison cannot separate the two motives;
    it is a consistency check on Figure~\ref{fig:signed-disagree} rather than
    independent evidence of reliance on AI.}
    \label{fig:signed-agree}
    \Description{A single kernel density panel pooling three contracts on which
    the AI and the market pointed the same way. The AI-condition distribution
    sits further from the market price in the AI's direction than the No-AI
    distribution, which peaks at the market price.}
\end{figure}

\begin{figure*}[t]
    \centering
    \begin{minipage}[t]{0.325\textwidth}
        \centering
        \textbf{(A)}\\[2pt]
        \includegraphics[width=\linewidth]{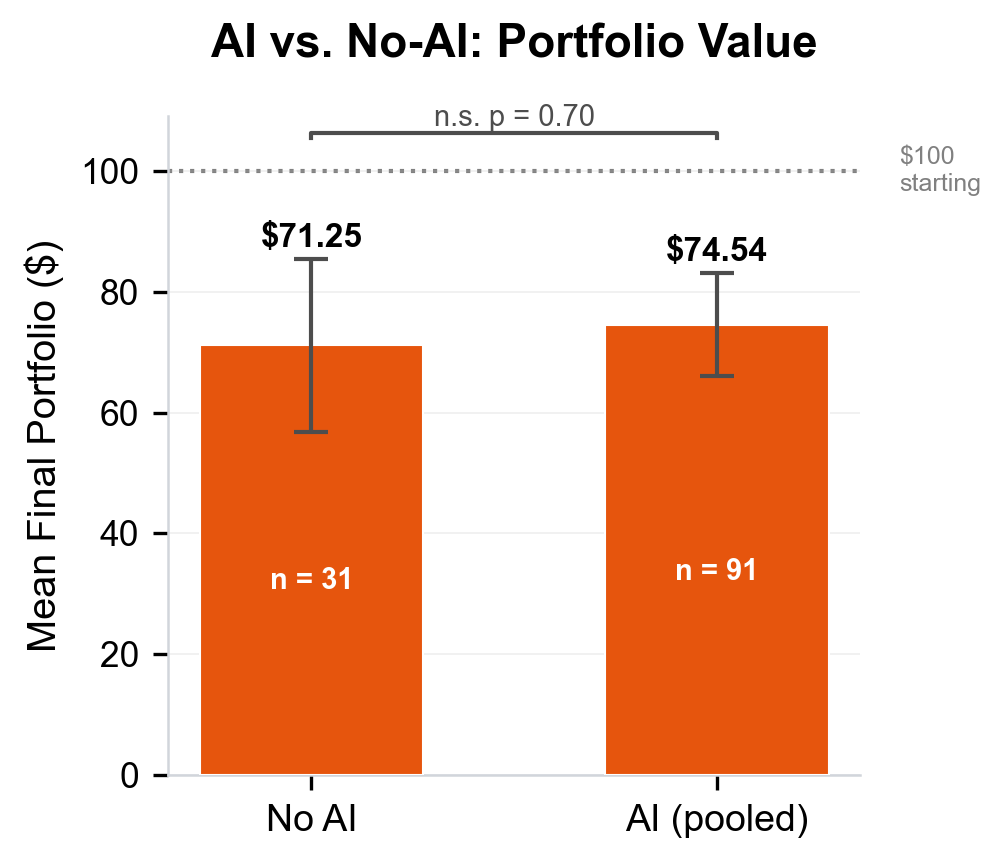}
    \end{minipage}\hfill
    \begin{minipage}[t]{0.325\textwidth}
        \centering
        \textbf{(B)}\\[2pt]
        \includegraphics[width=\linewidth]{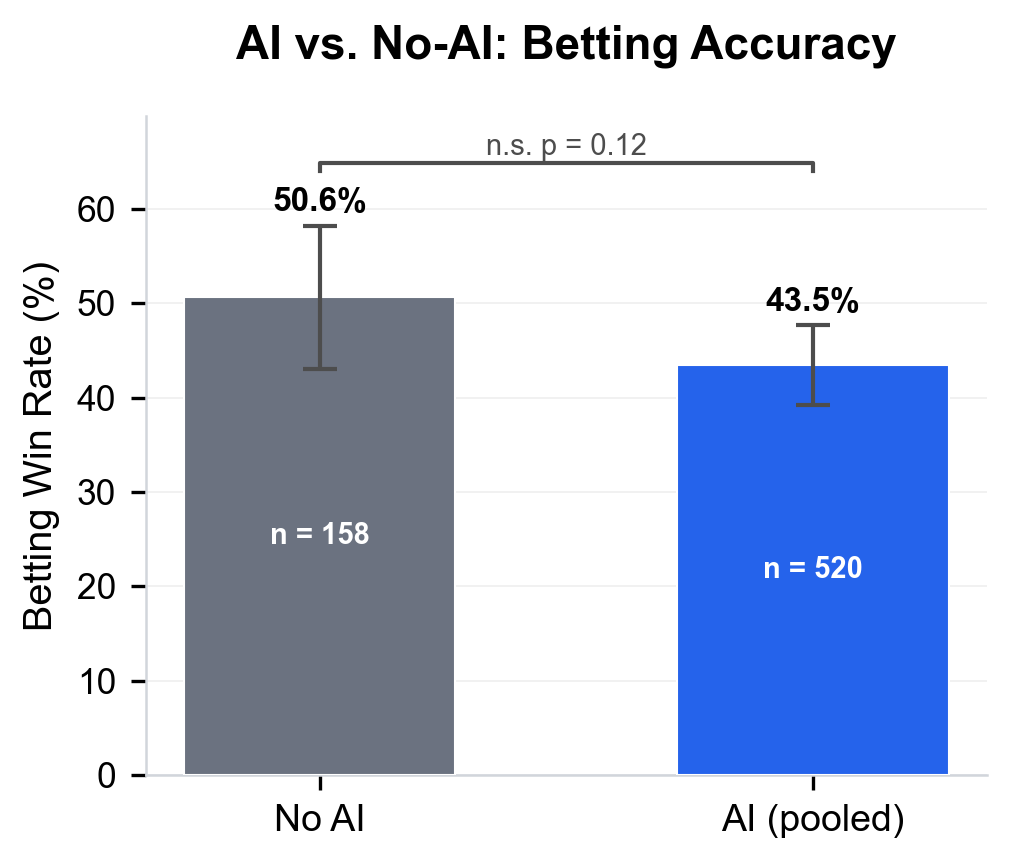}
    \end{minipage}\hfill
    \begin{minipage}[t]{0.325\textwidth}
        \centering
        \textbf{(C)}\\[2pt]
        \includegraphics[width=\linewidth]{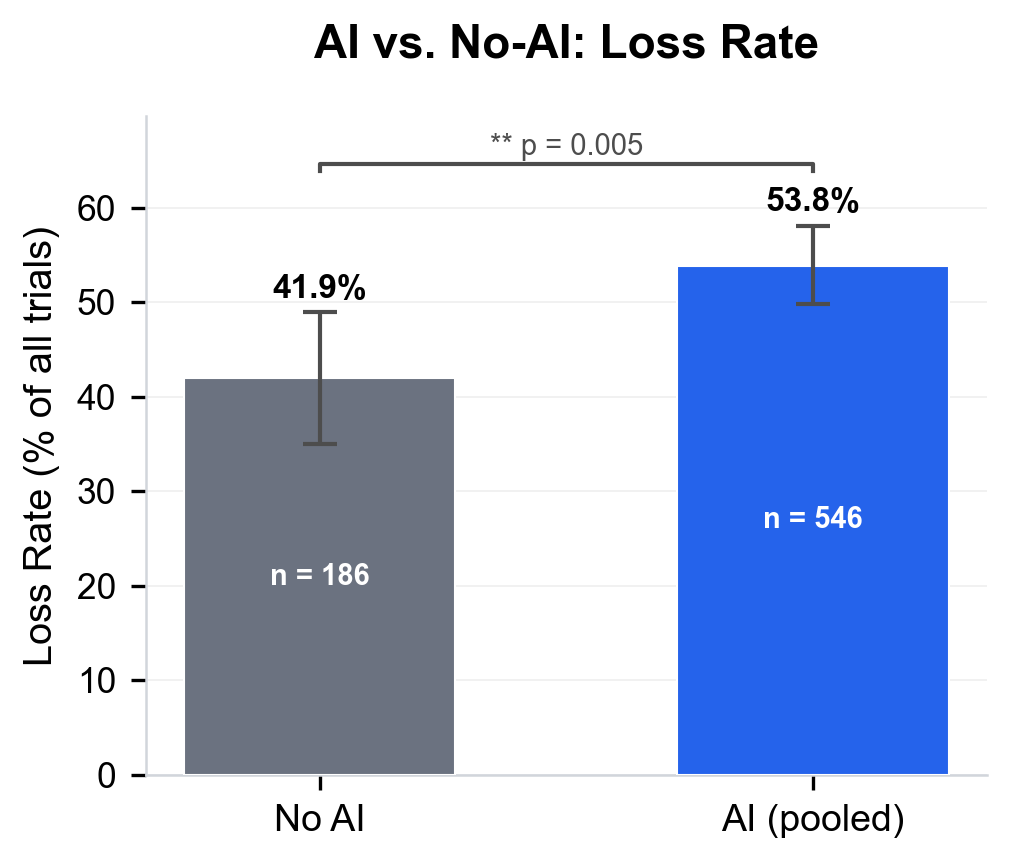}
    \end{minipage}
    \caption{\textbf{Study 2 outcomes with and without AI advice.}
    Each panel compares participants in the No-AI condition with participants pooled across the three AI conditions (Frontier Panel, Single Model, and Optional AI, including Optional-AI trials on which the participant declined AI advice). \textbf{(A) Hypothetical portfolio value.} At the end of the study, participants allocated a hypothetical \$100 across the contracts on which they had chosen to trade; money left unallocated, or allocated to a contract on which they abstained, earned nothing. Final portfolio value is \$100 plus this profit or loss, computed once per participant. Participants without AI finished with a mean of \$71.25 ($n = 31$), compared with \$74.54 with AI ($n = 91$; Welch's $t$-test, $p = .70$). Red bars indicate a mean below the \$100 starting budget (dotted line).
    \textbf{(B) Betting win rate.} Computed at the trial level over placed bets only: each BUY YES or BUY NO trade counts equally and is scored as a win when its direction matches the realized outcome; trials on which the participant abstained are excluded. Participants without AI won 50.6\% of their bets ($n = 158$ bets), compared with 43.5\% with AI ($n = 520$ bets; $p = .12$).    \textbf{(C) Loss rate.} Computed at the trial level over all forecasts, including abstentions: a trial counts as a loss only when the participant placed a bet and that bet was wrong, while correct bets and abstentions both count as no loss. Lower is better. Because abstaining can never produce a loss, this measure reflects both how often participants traded and how often their trades were wrong. Participants without AI lost money on 41.9\% of trials ($n = 186$ trials), compared with 53.8\% with AI ($n = 546$ trials; $p = .005$); The difference remains significant when the comparison is made across participants rather than trials, using each participant's own loss rate across their six trials ($n = 31$ vs.\ 91 participants; $p = .015$). $p$-values are from Welch's $t$-tests. Error bars are 95\% percentile bootstrap confidence intervals (10,000 resamples of participants in A and of trials in B and C).}
    \label{fig:study2-ai-vs-noai}
    \Description{Three bar charts side by side, each comparing a No-AI bar with a pooled-AI bar for Study 2, with 95 percent confidence interval error bars and a significance bracket above. Panel A uses two red bars; panels B and C use a gray No-AI bar and a blue AI bar. Panel A shows mean final hypothetical portfolio value against a dotted line at the 100 dollar starting budget: both groups finished below it, at 71.25 dollars without AI and 74.54 dollars with AI, a difference that is not statistically significant (p = .70). Panel B shows betting win rate: 50.6 percent without AI and 43.5 percent with AI, not statistically significant (p = .12). Panel C shows loss rate as a share of all trials: 41.9 percent without AI and 53.8 percent with AI, a statistically significant increase (p = .005).}
\end{figure*}